\documentclass[final,5p,times,twocolumn]{elsarticle}
\usepackage{placeins}
\usepackage{amsmath,amssymb,amsfonts}
\usepackage{array}
\usepackage{xurl}
\usepackage{xcolor}
\usepackage{booktabs}
\usepackage{dcolumn}
\usepackage{bm}
\usepackage[colorlinks,citecolor=blue,urlcolor=blue,linkcolor=blue]{hyperref}
\biboptions{sort&compress}
\usepackage{needspace}
\newcommand{\rmB}{{\rm B}}
\newcommand{\dd}{\mathrm{d}}
\renewcommand{\epsilon}{\varepsilon}
\newcommand{\botrule}{\bottomrule}
\newtheorem{proposition}{Proposition}

\journal{Nuclear Physics B}

\begin{document}

\begin{frontmatter}

\title{Spatial curvature, charge, and thermodynamics in McVittie spacetimes}

\author{T. G\"okalp Ela\c{c}maz}
\ead{gokalp.elacmaz@bilkent.edu.tr}

\author[]{Yaghoub Heydarzade\corref{cor1}}
\ead{yheydarzade@bilkent.edu.tr}

\cortext[cor1]{Corresponding author}

\affiliation{
    organization={Department of Mathematics, Bilkent University},
    postcode={06800},
    city={Ankara},
    country={T\"urkiye}
}

\begin{abstract}
We present a comprehensive investigation of marginal spheres in the spatially curved McVittie spacetime and its charged generalization, the Vaidya--Shah spacetime. For spherically symmetric metrics diagonal in $(t,r)$ with no radial energy flux, Hayward's identity gives $\kappa_A=\kappa_\Lambda+2\pi R_A(\rho+p_r)_{\rm tot}$ for a marginal sphere of areal radius $R_A$, with $\kappa_\Lambda$ that of a static horizon of equal radius and total density. On a constant-time surface with $\partial_rR\neq0$, two marginal spheres can coincide only where $\kappa_\Lambda=0$; this is slicing-dependent and degenerate only if the second term vanishes. It fixes the Weyl mass and gives the critical $M$ in closed parametric form; uniqueness of the charged double root and the two-sphere count (primary expanding branch, regular chart region) are proved for $0\leq|Q|\leq M$ (at fixed $Q/M$) and $\Omega_k<1$. On every marginal sphere, $\kappa_A/(2\pi)$, $R_A$, the charge $q_A$ and $(p-\rho)/2$ obey a geometric identity of charged-AdS equation-of-state form. In the flat constant-$H$ limit, the cavity grand potential of the Reissner--Nordstr\"om--de~Sitter black hole, relative to de~Sitter space, factorizes: one root extends the known $\Lambda=0$ charged-cavity crossing to $\Lambda R_{\rm B}^2<1$, the other gives true crossings only for $\Lambda>0$. For $H>0$, the large black hole branch is locally stable in the reduced ensemble, and for $0\leq\Lambda R_{\rm B}^2<1$, if a crossing exists, the lower branch spans only a bounded wall temperature range. In evolving spacetimes the prescribed cavity Gibbs relation gains residuals, though trapping-horizon energy balance holds. Replacing $\kappa_A$ by $\kappa_\Lambda$ in the wall temperature gives a Gibbs-form identity at fixed $H$ for $k=0$ (for $k\neq0$ a bulk energy term appears), but not a physical wall temperature.
\end{abstract}


\end{frontmatter}

\section{Introduction}
\label{sec:intro}
Equilibrium black hole thermodynamics is most directly formulated in stationary spacetimes. The laws of black hole mechanics then mirror the laws of thermodynamics \cite{Bardeen:1973gs}, and a Killing field supplies the preferred time evolution. Cosmological spacetimes, by contrast, are generally time dependent and lack such a Killing field, motivating a quasilocal characterization of horizons through marginal surfaces \cite{Hayward:1993wb,Ashtekar:2025wnu}. The McVittie spacetime \cite{McVittie:1933zz} provides a natural setting in which to study the influence of cosmological expansion on local gravitational systems and their horizons \cite{Carrera:2008pi,Faraoni:2007es}. It describes a spherical inhomogeneity in a Friedmann--Lema\^itre--Robertson--Walker (FLRW) background with Hubble rate $H$.

Most work on the horizons of the McVittie spacetime concerns the spatially flat
case \cite{Kaloper:2010ec,Lake:2011ni,daSilva:2012nh,Faraoni:2012gz}. We study
McVittie's original spatially curved solution \cite{McVittie:1933zz}, with
curvature parameter $k$, which we call the curved McVittie solution, and its
charged extension, the Vaidya--Shah spacetime
\cite{Vaidya:1966zzc,Vaidya:1968zza,Gurses:2019ilr}. Each relaxes one property of
the flat case. Curvature makes the fluid density inhomogeneous, so $M$ cannot be
read as the mass of a point source in a homogeneous background
\cite{Nolan:1998xs,Nandra:2011ug}. Charge makes the total stress anisotropic and,
for $k\neq0$, makes the enclosed charge depend on radius. In the spatially flat
case with constant $H$ the two solutions reduce to the Schwarzschild--de~Sitter and
Reissner--Nordstr\"om--de~Sitter geometries.

Our first contribution concerns the Hayward--Kodama surface gravity $\kappa_A$ \cite{Hayward:1997jp} of a marginal sphere, on which one of the two radial null expansions vanishes. Whenever the metric is diagonal in a chart $(t,r)$ and no energy flows radially, Hayward's identity splits $\kappa_A$ into two parts (Sect.~\ref{sec:thermo}). The first, $\kappa_\Lambda$, is what $\kappa_A$ becomes when the fluid on the sphere is replaced by a cosmological constant of equal density. The second is proportional to the sum $\rho_{\rm tot}+p_{r,{\rm tot}}$ of the total energy density and radial pressure on the sphere, and vanishes in the flat stationary case. On a marginal sphere at constant $t$ with $\partial_rR\neq0$, the condition $\kappa_\Lambda=0$ is equivalent to a multiple zero of the marginal condition. Only the second part then survives, so the coinciding sphere is degenerate if and only if $\rho_{\rm tot}+p_{r,{\rm tot}}=0$, whereas coincident Killing horizons of a static black hole are degenerate. Whether the coincidence represents a merger as $M$ increases or during cosmological evolution depends on further conditions (Sect.~\ref{sec:merger}). For the neutral solution, $\kappa_\Lambda=0$ yields the critical mass $M_c$ in closed parametric form. With charge, it gives the curve of multiple zeros in closed parametric form, and a proof establishes the uniqueness of $M_c$ for $\Omega_k\leq1$ and the necessity and sufficiency of $M<M_c$ for exactly two marginal spheres on $Y=HR$ across $0\leq|Q|\leq M$ when $\Omega_k<1$ at fixed $Q/M$ (Sect.~\ref{sec:charged-spheres} and \ref{app:charged-uniqueness}).

For both solutions with $M\neq0$ or $Q\neq0$, $\rho+p$ vanishes everywhere at all times only in the flat stationary case, i.e. $k=0$ with constant $H$, where they reduce to the Reissner--Nordstr\"om--de~Sitter black hole and its Killing horizons make an equilibrium ensemble available. Our second contribution uses that ensemble alone. It is the closed form of the wall data at which this black hole in a finite cavity has the same grand potential as empty de~Sitter space, which we call crossings, together with their local stability (Sect.~\ref{sec:cavity}).

Our analysis builds on several established results. The decomposition of $\kappa_A$ follows Hayward's identity \cite{Hayward:1997jp}, applied here to the McVittie and Vaidya--Shah solutions and their known matter sources \cite{McVittie:1933zz,Vaidya:1966zzc,Vaidya:1968zza,Gurses:2019ilr}. Our classification of marginal spheres extends that of Esfandiar \emph{et al.} \cite{Esfandiar:2025yip}. For the thermodynamic analysis, we adopt the equilibrium cavity ensemble, reduced action, and stability criterion of York, Braden \emph{et al.}, and Fernandes and Lemos \cite{York:1986it,Braden:1990hw,Fernandes:2023byx}, incorporating the cosmological constant as in Wang and Huang \cite{Wang:2002nq} and the empty de~Sitter reference of Simovic and Mann \cite{Simovic:2018tdy}.

Beyond the coincidence condition $\kappa_\Lambda=0$ and its consequence for degeneracy, we give $\kappa_A$ in closed form for either sign of $k$ and any expansion history, which determines the outer or inner character of the smaller and cosmological marginal spheres. For the curved solution, the merger sphere has Weyl mass $M_{\rm W}=R_A/3$, recovering the flat results $R_A=3M$ and $M_cH=1/(3\sqrt3)$ at $k=0$ \cite{Faraoni:2012gz}. We give the radii of both marginal spheres perturbatively, with and without charge, and the leading curvature correction to $\kappa_A$ on the smaller one. For the charged solution, we derive the enclosed charge $q(r)$ and find that at constant $H$ the surface gravity at a merger has the sign of $k$, as without charge. On every marginal sphere, $\kappa_A/(2\pi)$, $R_A$, the enclosed charge $q_A$ and the fluid combination $(p-\rho)/2$ obey a geometric identity that generalizes the flat relation of Ref.~\cite{Abdusattar:2022bpg}.

In the cavity, the grand potential factorizes, and its two roots define distinct curves of crossings. The first extends the known charged-cavity crossing at $\Lambda=0$ \cite{Braden:1990hw} to $0<\Lambda R_{\rm B}^2<1$, where $R_{\rm B}$ denotes the cavity-wall radius, while the second reduces to a degenerate collection of extremal black holes at $\Lambda=0$ and gives actual crossings only for $\Lambda>0$. For $\Lambda>0$, local stability in the reduced ensemble holds across the entire large black hole branch, and we determine the wall temperature range attained by each branch before comparing grand potentials with empty de~Sitter space. Whenever a charged cavity with $0\leq\Lambda R_\rmB^2<1$ admits a branch with lower grand potential than empty de~Sitter space, that branch stays below a finite temperature limit as $R_A\to R_\rmB$. Our closed-form results also recover the neutral limit of Lemos and Zaslavskii \cite{Lemos:2024sjs} and differ from the numerical crossings of Simovic and Mann \cite{Simovic:2018tdy,Simovic:2019zgb}, which use different thermodynamic potentials. Beyond the stationary limit, we examine how cosmological evolution and spatial curvature modify the Gibbs relation of the cavity.

The present study aims to answer the question how far the equilibrium thermodynamics of the flat stationary case extends to the evolving solutions. The quantity $2\pi R_A(\rho+p)$ measures, sphere by sphere, how far the fluid is from the cosmological constant of that case. Sections~\ref{sec:geometry}--\ref{sec:charged} show what it decides on the evolving solution. It sets the surface gravity of the merger sphere, the leading curvature correction to the surface gravity of the smaller marginal sphere and the character of the spheres near a merger. Section~\ref{sec:cavity} works out the equilibrium ensemble of the flat stationary case. Section~\ref{sec:bridge} then places the cavity wall of Sect.~\ref{sec:cavity} in the evolving Vaidya--Shah solution and finds that, for the wall quantities of \ref{app:cavity-wall}, the same quantity sets the residuals of the prescribed cavity Gibbs relation. With $\kappa_\Lambda$ in place of $\kappa_A$, varying $(M,Q)$ at fixed $H$ leaves the homogeneous flat fluid density unchanged and gives an identity of Gibbs form for $k=0$ and any $\dot H$, whereas $k\neq0$ retains a bulk matter energy integral. In neither case does this identity establish a physical wall temperature. The split that decides where marginal spheres merge thus also decides how the Gibbs relation of the cavity fails in the evolving solution. Two pairs of roots appear in the paper and should be kept apart. The two zeros of the marginal condition in Sects.~\ref{sec:geometry}--\ref{sec:charged} are two marginal spheres of one solution at one time, which meet at the merger. The two roots of the grand potential in Sect.~\ref{sec:cavity} are two curves of crossings. Section~\ref{sec:conclusion} summarizes the results, and the appendices collect derivations and numerical checks.

\section{Marginal spheres and trapping horizons}
\label{sec:geometry}

\subsection{Metric and source}
\label{sec:metric}
We work in geometrized units $G=c=1$ and also set $\hbar$ and Boltzmann's constant to one.
The charge is measured in Gaussian units. In isotropic coordinates the curved
McVittie metric is \cite{McVittie:1933zz,Esfandiar:2025yip}
\begin{equation}
    ds^2 = - N^2\, dt^2 + B^2\, (dr^2 + r^2d\Omega^2),
    \label{eq:metric}
\end{equation}
where $d\Omega^2$ is the metric of the unit sphere and
\begin{equation}
\begin{gathered}
N=\frac{1-\mu}{1+\mu},
\qquad
B=\frac{a(t)(1+\mu)^2}{1+kr^2},\\
\mu=\frac{M\sqrt{1+kr^2}}{2a(t)r}.
\end{gathered}
\label{eq:mu}
\end{equation}
Here $a(t)$ is the scale factor, $M$ is the constant mass parameter, and $k$ is
the curvature parameter in these isotropic coordinates. It is the curvature parameter of the FLRW background obtained at $M=0$, not the intrinsic curvature of the surfaces of constant $t$, which is inhomogeneous for $M\neq0$. The lapse $N$ converts $dt$ to the
proper time of an observer at fixed $r$, $B$ is the spatial conformal factor, and the dimensionless quantity $\mu$ measures the local compactness. For the neutral solution the lapse vanishes where $\mu=1$. An overdot denotes $\partial_t$ at fixed $r$, a prime denotes $\partial_r$, and $H\equiv\dot a/a$. By contrast, $\dd/\dd t$ below denotes the total derivative along a moving marginal sphere. Setting $M=0$ gives FLRW in isotropic
form. Comparing the spatial factor \(a^2(1+kr^2)^{-2}\) with the standard isotropic FLRW form \(a^2(1+Kr^2/4)^{-2}\) gives the usual FLRW curvature constant \(K=4k\).
\ref{app:GM} verifies this factor of four by transforming the metric to an equivalent FLRW parametrization.

The curved McVittie solution belongs to the Kustaanheimo--Qvist class of shear-free
perfect fluid solutions \cite{Kustaanheimo:1948qvist,Krasinski:1997yxj}.
Related spherically symmetric inhomogeneous perfect fluid geometries were studied in Ref.~\cite{Glass:1976mashhoon} and generalized in Refs.~\cite{Gurses:2019ilr,Gurses:2020ndy} to cosmological solutions involving FLRW regions with different spatial curvatures. Its fluid density depends on radius, Eq.~\eqref{eq:rho-p} below, so it should not be confused with the nonflat McVittie spacetimes defined later by Nolan \cite{Nolan:1998xs,Nolan:2017rtj}, which keep the density homogeneous and satisfy his criteria for a point mass. Nandra, Lasenby and Hobson built open and closed solutions with a point mass in a homogeneous background and noted that McVittie's curved metrics cannot describe a point mass embedded in a homogeneous open or closed cosmological background \cite{Nandra:2011ug}.

Table~\ref{tab:symbols} lists the main symbols.
The following, partly overlapping, special cases recur.
\begin{itemize}
\item The \emph{flat case} has $k=0$. It is the spatially flat McVittie metric
\cite{McVittie:1933zz,Kaloper:2010ec}.
\item The \emph{flat stationary case} has $k=0$ and constant $H>0$, that is, $\dot H=0$. The metric is then
Schwarzschild--de~Sitter \cite{Kaloper:2010ec}, or Reissner--Nordstr\"om--de~Sitter
with charge \cite{Faraoni:2014nba,Gao:2004cr}, written in cosmological
coordinates. For $k\neq0$ a constant nonzero $H$ leaves the geometry
time dependent (Sect.~\ref{sec:const-H}).
\item The case $H\equiv0$ has a constant scale factor, so the metric is static for
every $k$. With $k=0$ it is Schwarzschild, or Reissner--Nordstr\"om with charge, in isotropic coordinates.
\end{itemize}

The chart has two properties that we use. First, $\mu$ in Eq.~\eqref{eq:mu} is real and $B$ is finite only for $1+kr^2>0$, so
$r$ runs over $0<r<\infty$ when $k\geq0$ and over $0<r<1/\sqrt{|k|}$ when $k<0$.
Second, replacing $r\to br$, $a\to a/b$ and $k\to k/b^2$ with a constant $b>0$
leaves the metric, the areal radius $R=Br$, $M$ and $H$ unchanged. Thus the numerical value of $k$ depends on the normalization of $r$, whereas the sign of $k$ and combinations such as $kr^2$ are invariant under the rescaling.

The solution is sourced by a perfect fluid of density $\rho$ and isotropic
pressure $p$ \cite{Gurses:2019ilr},
\begin{align}
8\pi\rho&=3H^2+\frac{12k}{a^2(1+\mu)^5},\nonumber\\
8\pi p&=-\frac{2\dot H}{N}-3H^2-\frac{4k}{a^2N(1+\mu)^6},
\label{eq:rho-p}
\end{align}
where any cosmological constant is included in $\rho$ and $p$. For $M=0$ the
density reduces to the background value
$(3H^2+12k/a^2)/(8\pi)=3H^2(1-\Omega_k)/(8\pi)$, where
$\Omega_k\equiv-4k/(a^2H^2)$ is the curvature density parameter. It has the sign opposite to $k$, so a closed universe has $k>0$ and $\Omega_k<0$. For \(H\neq0\) the
background density is nonnegative if and only if \(\Omega_k\le1\). Since \(\Omega_k\le0\)
for \(k\ge0\), this condition restricts only the case \(k<0\). With $\Omega_k\leq1$ the density of Eq.~\eqref{eq:rho-p} is nonnegative at every radius as well, because $(1+\mu)^5\geq1$.

The density is finite everywhere. The pressure can diverge where the lapse vanishes, a sudden cosmological singularity in the terminology of Ref.~\cite{Gurses:2019ilr}, on the surface $\mu=1$, which lies just inside the smaller marginal sphere defined in Sect.~\ref{sec:marginal} (see Fig.~\ref{fig:schematic}). We
call this the \emph{lapse-zero surface}. Near it the two terms of $8\pi p$
that carry $1/N$ combine into
$-[2\dot H+k/(16a^2)]/N$, so the pressure diverges unless $\dot H=-k/(32a^2)$. We call this equality the cancellation condition. For $k=\dot H=0$ it holds identically and the surface $\mu=1$ is regular. For $k=0$ and $H=0$ (Schwarzschild), the surface $\mu=1$ coincides with the black hole horizon. For $k=0$ and constant $H\neq0$ (the flat stationary case), the surface $\mu=1$ is spacelike and lies inside the black hole horizon \cite{Kaloper:2010ec}. For $k\neq0$ and $H>0$, $\mu=1$ remains a curvature singularity even when the cancellation condition holds and the pressure is finite. The Ricci scalar itself remains finite there, but its gradient diverges (\ref{app:lapse}). We work in the region where the lapse is positive, $N>0$, and call it the regular chart region. For the neutral metric this region is $\mu<1$.

The areal radius $R$ of the sphere at $(t,r)$ is defined so that its area is
$4\pi R^2$,
\begin{equation}
R=Br=\frac{a(t)r}{1+kr^{2}}\left(1+\mu\right)^{2}.
\label{eq:areal}
\end{equation}
The physical meaning of the parameter $M$ can be clarified by comparing it with two quasilocal masses. The first is the Misner--Sharp energy
$E_{\rm MS}=\frac{R}{2}\left(1-\nabla_\alpha R\,\nabla^\alpha R\right)$, the energy enclosed
by the sphere \cite{Misner:1964je,Hernandez:1966zia,Hayward:1994bu}. The second is built from the Weyl curvature, which in spherical symmetry is characterized by a single independent scalar. Using a null tetrad adapted to the spheres of constant $t$ and $r$, we denote this Newman--Penrose scalar by \(\Psi_2\), with \(\Psi_2=-M/R^3\) in Schwarzschild spacetime. We call $M_{\rm W}\equiv-R^3\Psi_2$ the Weyl
mass. It sets the tidal field \cite{Hayward:1994bu}. In components, the Weyl tensor has $\mathcal C^{\theta\phi}{}_{\theta\phi}=2M_{\rm W}/R^3$, while the same component of the Riemann tensor is
$R^{\theta\phi}{}_{\theta\phi}=2E_{\rm MS}/R^3$, so $M_{\rm W}$ and $E_{\rm MS}$ differ only by Ricci terms, that is, by matter terms. To relate the Weyl mass to the matter distribution, let $\rho_{\rm tot}$ be the total energy density and $p_{r,{\rm tot}}$ and
$p_{t,{\rm tot}}$ the total radial and tangential pressures, all measured by
the observers at fixed $r$. Here ``total'' allows for the electromagnetic field added in Sect.~\ref{sec:charged}. The Einstein equations then give
\begin{equation}
\begin{aligned}
M_{\rm W}&=E_{\rm MS}-\frac{4\pi}{3}R^3\left(\rho_{\rm tot}-p_{r,{\rm tot}}+p_{t,{\rm tot}}\right)\\
&=E_{\rm MS}-\frac{4\pi}{3}\rho R^3=\frac{M}{\big(1+kr^2\big)^{5/2}}.
\end{aligned}
\label{eq:weyl}
\end{equation}
The second line holds for the perfect fluid of Eq.~\eqref{eq:rho-p}, for which
$\rho_{\rm tot}=\rho$ and $p_{r,{\rm tot}}=p_{t,{\rm tot}}=p$. Since the metric of Eq.~\eqref{eq:metric} is diagonal in \(t,r\) and has \(T_{tr}=0\), the
Einstein equations \cite{Misner:1964je,Hayward:1994bu} give

\begin{equation}
\partial_rE_{\rm MS}=4\pi R^2\rho_{\rm tot}\,\partial_rR .
\label{eq:dEMS}
\end{equation}
Differentiating the second line of Eq.~\eqref{eq:weyl} with respect to $r$ gives
\begin{equation}
\partial_rM_{\rm W}=\partial_rE_{\rm MS}-4\pi R^2\rho\,\partial_rR-\frac{4\pi}{3}R^3\partial_r\rho .
\label{eq:dMW}
\end{equation}
Moving the sphere outward adds the same shell mass $4\pi R^2\rho\,\dd R$ to $E_{\rm MS}$ and to $(4\pi/3)\rho R^3$, so the first two terms cancel by Eq.~\eqref{eq:dEMS}, leaving $\partial_rM_{\rm W}=-(4\pi/3)R^3\partial_r\rho$.
Thus $M_{\rm W}$ is independent of radius precisely when the fluid density is spatially homogeneous.
For \(k=0\), the density is homogeneous and Eq.~\eqref{eq:weyl}
reduces to $M_{\rm W}=M$.
For $k\neq0$ it differs from sphere to sphere, and the solution does not satisfy Nolan's criterion for interpreting \(M\) as the mass of a central point source
\cite{Nolan:1998xs}. \ref{app:GM} gives an independent derivation of
Eq.~\eqref{eq:weyl}.
For $k>0$ the areal radius $R$ and the Weyl mass $M_{\rm W}$ both tend to zero as $r\to\infty$. The end $r\to\infty$ of the chart is nevertheless a regular center and not a singularity (\ref{app:center}).

\begin{table}[!tp]
\caption{Main symbols. A subscript $A$ marks a quantity on a marginal sphere and a
roman subscript ${\rm B}$ marks a quantity on the cavity wall. The latter is unrelated to
the metric function $B$.}
\label{tab:symbols}
\renewcommand{\arraystretch}{1.15}
\begin{tabular}{@{}p{0.27\linewidth}>{\raggedright\arraybackslash}p{0.67\linewidth}@{}}
\toprule
$\mu$, $N$, $B$ & compactness, lapse and conformal factor, Eq.~\eqref{eq:mu}\\
$Y$, $\chi$ & $R'/B$ and $\nabla_\alpha R\,\nabla^\alpha R$\\
$R_{\rm s}$, $R_{\rm cos}$, $R_{\rm H}$ & areal radii of the smaller, cosmological and FLRW marginal spheres\\
$\epsilon$, $\ell$ & $MH$ and $kM^2/(4a^2)$\\
$E_{\rm MS}$ & Misner--Sharp energy of a sphere\\
$M_{\rm W}$ & Weyl mass of a sphere, $-R^3\Psi_2$\\
$q$ & Gauss charge, the charge enclosed by a sphere\\
$\mathcal P$ & $(p-\rho)/2$, the negative of the fluid work density\\
$\dd$, $\delta$ & change along one trapping horizon and change between solutions nearby in the parameter space $(M,Q,H,\dot H)$\\
$R_{\rm B}$, $T_{\rm B}$, $\Phi_{\rm B}$ & radius, wall temperature and wall potential of the cavity\\
$X$, $\eta$ & $R_A/R_{\rm B}$ and $H^2R_{\rm B}^2$\\
\botrule
\end{tabular}
\end{table}

\subsection{Marginal spheres and their character}
\label{sec:marginal}
The horizon and causal structures of flat McVittie are well studied
\cite{Lake:2011ni,daSilva:2012nh,Faraoni:2012gz}, and Esfandiar \emph{et al.} classified its trapping horizons in Hayward's terms \cite{Esfandiar:2025yip}. The apparent horizons of the curved and charged solutions were obtained in Ref.~\cite{Gurses:2019ilr}, and below we extend the classification of Ref.~\cite{Esfandiar:2025yip} to them. The symmetry spheres are the spheres of constant $t$ and $r$. A symmetry sphere is untrapped, marginal or trapped according to the sign of the squared norm of the gradient of the areal radius \cite{Hayward:1993wb,Hayward:1997jp,Ashtekar:2025wnu,Esfandiar:2025yip},
\begin{equation}
\chi\equiv\nabla_\alpha R\,\nabla^\alpha R=\frac{(R')^2}{B^2}-\frac{\dot R^2}{N^2}.
\label{eq:chi}
\end{equation}
For $\chi>0$ the two future-directed radial null expansions have opposite signs. For $\chi<0$ they have the same sign, negative on a future trapped sphere and positive on a past trapped, or antitrapped, sphere. On a marginal sphere $\chi=0$, and the locus $\chi=0$ is the trapping horizon traced by the marginal spheres.

For the metric Eq.~\eqref{eq:metric} one has, everywhere and not only on a marginal
sphere,
\begin{equation}
    \dot R = HRN.
    \label{eq:Rdot}
\end{equation}
In the proper time $N\,dt$ of an observer at fixed $r$, the areal radius of every sphere
therefore grows at the rate $HR$, as in FLRW. We define $Y$ as the rate of change of the areal radius with proper radial distance,
\begin{equation}
Y\equiv\frac{R'}{B}=\frac{N-kr^2}{1+kr^2}.
\label{eq:Y}
\end{equation}
With Eqs.~\eqref{eq:Rdot} and \eqref{eq:Y}, Eq.~\eqref{eq:chi} becomes $\chi=Y^2-H^2R^2$, so the marginal condition $\chi=0$ reads $Y^2=H^2R^2$. The name compactness for $\mu$ reflects its relation to the dimensionless ratio $M/R$,
\begin{equation}
\frac{M}{R}=\frac{2\mu\sqrt{1+kr^2}}{(1+\mu)^2}.
\label{eq:compactness}
\end{equation}
At fixed \(kr^2\), the ratio \(M/R\) increases with \(\mu\) for \(\mu<1\), and \(\mu=1\) gives $R=2M/\sqrt{1+kr^2}$, the Schwarzschild value $2M$ in the flat case.
In the flat case one also has $Y=N$ and $N^2=1-2M/R$, so the marginal condition reduces to the known equation $1-2M/R-H^2R^2=0$ \cite{Abdusattar:2022bpg,Faraoni:2012gz}.

\begin{figure*}[t]
    \centering
    \includegraphics[width=0.98\textwidth]{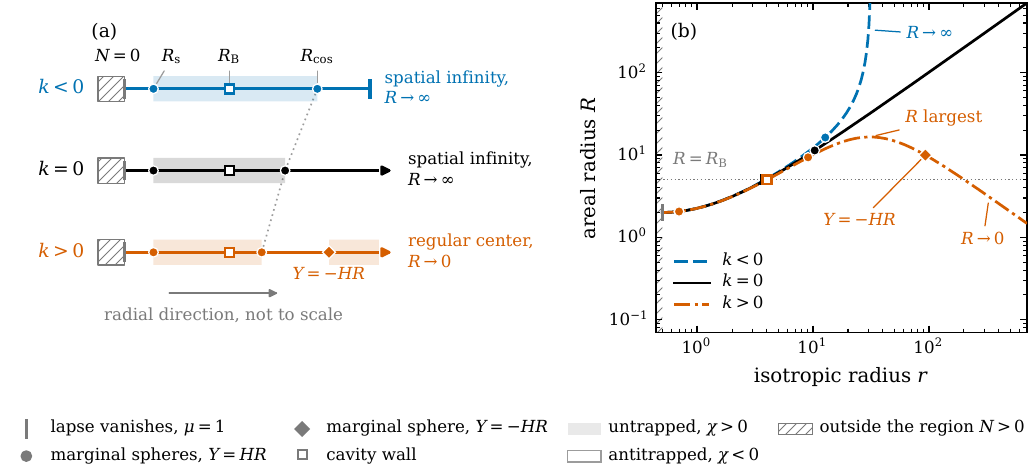}
                \caption{Surfaces used throughout the paper. (a) Radial ordering of the lapse-zero surface, the marginal spheres and the cavity wall for each sign of $k$, not to scale. The hatched strip lies outside the region $N>0$. Spheres between the smaller marginal sphere, of areal radius $R_{\rm s}$, and the cosmological marginal sphere, of areal radius $R_{\rm cos}$, are untrapped, and the cavity wall $R_\rmB$ of Sect.~\ref{sec:cavity} lies among them. For $k>0$ the region between the cosmological marginal sphere and an additional marginal sphere on the branch $Y=-HR$ is antitrapped. The dotted line joins the cosmological marginal spheres at fixed $a$, $H$ and $M$. (b) The areal radius $R$ against the isotropic radius $r$, to scale, for $M=a=1$, $H=0.08$ and $k=0,\pm0.001$, that is $\Omega_k=0,\mp0.625$.}
    \label{fig:schematic}
\end{figure*}

For every $k$ the marginal condition splits into two branches, $Y=\pm HR$. For $H\neq0$ no sphere belongs to both branches. Subtracting $Y=-HR$ from $Y=HR$ gives $2HR=0$, which is impossible for $H\neq0$ and $R>0$. In the regular chart region $N>0$ Eq.~\eqref{eq:Y} gives $Y>0$ for $k\leq0$, so for $H>0$ the factor $Y+HR$ is positive and every marginal sphere belongs to the branch $Y=HR$. For $k=0$ the branch $Y=-HR$ is $N=-HR<0$, hence $\mu>1$, beyond the lapse-zero surface. There it holds the images of the marginal spheres of the branch $Y=HR$ under the inversion $r\to M^2/(4a^2r)$. This inversion is an isometry of each surface of constant $t$, sends $\mu$ to $1/\mu$ and $N$ to $-N$, and keeps the areal radius. For $k>0$ the region $N>0$ itself contains part of the branch $Y=-HR$, since $Y<0$ beyond the sphere of largest area.
At fixed cosmological time, the marginal spheres studied below are the zeros of \(Y-HR\). By Eqs.~\eqref{eq:mu} and~\eqref{eq:Y} this marginal condition reads
\begin{equation}
\frac{1-\mu}{1+\mu}-kr^2=aHr\,(1+\mu)^2,
\label{eq:marginal}
\end{equation}
an algebraic equation for $r$ at given $a$, $H$, $k$ and $M$. When two such zeros exist, we call the one at smaller $r$ the \emph{smaller marginal sphere}, with areal radius $R_{\rm s}$, and the other the \emph{cosmological marginal sphere}, with areal radius $R_{\rm cos}$. For \(k>0\) the branch $Y=-HR$ gives an additional marginal sphere
\cite{Esfandiar:2025yip}, shown in Fig.~\ref{fig:schematic}. It lies beyond the sphere on which $R(r)$ is largest, where increasing $r$ means decreasing $R$. For $H<0$ the two branches exchange their past/future roles. We do not study the contracting case.

We use the future-directed outgoing and ingoing radial null vectors of the region $N>0$, $e_{\rm out}^\alpha=(1/N,1/B,0,0)$ and $e_{\rm in}^\alpha=(1/N,-1/B,0,0)$, normalized so that $e_{\rm out}^\alpha e_{{\rm in}\,\alpha}=-2$ as for static horizons and as in Ref.~\cite{Esfandiar:2025yip}. By Eq.~\eqref{eq:Rdot} their expansions are
\begin{equation}
\theta_{\rm out}=\frac{2}{R}\left(HR+Y\right),
\qquad
\theta_{\rm in}=\frac{2}{R}\left(HR-Y\right),
\label{eq:expansions}
\end{equation}
and $\chi=-R^2\theta_{\rm out}\theta_{\rm in}/4$. A subscript $A$ denotes
evaluation on a marginal sphere. On the branch $Y=HR$ with $H>0$ one has
$\theta_{\rm in}|_A=0$ and $\theta_{\rm out}|_A=4H>0$, and on the branch $Y=-HR$ the two expansions exchange these values. Since the nonvanishing expansion, $4H$, involves neither $k$ nor $\dot H$, every marginal sphere of the expanding chart is past \cite{Hayward:1993wb,Hayward:1997jp}, for either sign of $k$ and any expansion history, and Sect.~\ref{sec:charged} shows that this persists with charge. Reference~\cite{Esfandiar:2025yip} reached this conclusion for the flat case and, by a case analysis in time, for a matter-dominated background with $k>0$ (see also Ref.~\cite{Faraoni:2015ula}). None of these spheres is a future outer trapping horizon, the kind that characterizes a dynamical black hole. We therefore use the term \emph{smaller marginal sphere}, referring to its location on a surface of constant $t$ without assuming that it is a cross section of a black hole event horizon.

For $k=0$ and constant $H>0$, the marginal condition depends on $t$ and $r$ only through $a(t)r$, so the marginal spheres have constant areal radius. In the nondegenerate Schwarzschild--de~Sitter geometry, the smaller marginal spheres foliate the past (white hole) branch of the bifurcate Killing horizon, as follows from the signs of their null expansions. The future branch is the black hole event horizon and lies outside the expanding chart \cite{Lake:2011ni,daSilva:2012nh,Kaloper:2010ec}.

We classify only the spheres on the branch $Y=HR$, which contains the smaller and the cosmological marginal sphere, and leave the outer or inner character of the additional sphere on the branch $Y=-HR$ open. A past marginal sphere with $\theta_{\rm in}=0$ is \emph{outer} or \emph{inner} as $\theta_{\rm in}$ decreases or increases through zero along $e_{\rm out}^\alpha$ \cite{Hayward:1993wb,Hayward:1997jp,Esfandiar:2025yip}. Reference~\cite{Esfandiar:2025yip} classifies the spheres by the sign of this rate of change. We use its normalized value, which is a surface gravity,
\begin{equation}
\begin{aligned}
\kappa_A&\equiv-\frac{R_A}{4}\left.\mathcal L_{e_{\rm out}}\theta_{\rm in}\right|_A\\
&=\frac{1}{2}\left[\frac{\dot Y}{N}+\frac{Y'}{B}
-R\left(\frac{\dot H}{N}+2H^2\right)\right]_A.
\end{aligned}
\label{eq:kappa-def}
\end{equation}
Here $\mathcal L_v$ denotes the Lie derivative along the vector $v^\alpha$, and a bracket
with subscript $A$ is evaluated on the marginal sphere after all derivatives are
taken. The sphere is past outer when $\kappa_A>0$, past inner when
$\kappa_A<0$, and degenerate when $\kappa_A=0$. A rescaling of the null vectors that preserves their normalization leaves $\kappa_A$ unchanged, since the extra term is proportional to $\theta_{\rm in}$. Section~\ref{sec:thermo}
shows that $\kappa_A$ is the Hayward--Kodama surface gravity evaluated on the
marginal sphere, so the same quantity classifies the sphere and, in the flat stationary case, sets its temperature.

Substituting Eq.~\eqref{eq:Y} into the definition Eq.~\eqref{eq:kappa-def} and evaluating on a marginal sphere with \(Y=HR\) gives
\begin{equation}
\begin{aligned}
\kappa_A={}&\frac{2+kr_A^2(5N_A-4kr_A^2-4)-6N_A^2}{4R_A(1+kr_A^2)^2}\\
&-\frac{R_A}{2N_A}\left[\dot H+\frac{k}{2a^2(1+\mu_A)^4}\right].
\end{aligned}
\label{eq:kappa-closed}
\end{equation}
As $\mu_A\to1$ the square bracket in the second line of Eq.~\eqref{eq:kappa-closed}
tends to $\dot H+k/(32a^2)$, the same combination that controls the pressure divergence at $\mu=1$. Equation~\eqref{eq:kappa-closed} gives the outer or inner character of a marginal sphere, for either sign of $k$ and any expansion history, as the sign of an explicit function. Reference~\cite{Esfandiar:2025yip} determined this sign numerically, for a matter-dominated background and one value of the curvature. The split of Sect.~\ref{sec:thermo}, the merger criterion of Sect.~\ref{sec:merger} and the cavity temperature of Sect.~\ref{sec:cavity} all rest on Eq.~\eqref{eq:kappa-closed}.

On the branch $Y=HR$ in the flat stationary case, one has $N_A=HR_A$ and $N_A^2=1-2M/R_A$, and Eq.~\eqref{eq:kappa-closed}
reduces to
\begin{equation}
\kappa_A=\frac{3M-R_A}{R_A^2},
\label{eq:kappa-stationary}
\end{equation}
the Schwarzschild--de~Sitter value. The smaller marginal sphere has $R_A<3M$ and is past
outer, and the cosmological marginal sphere has $R_A>3M$ and is past inner.

Implicit differentiation of the marginal condition in time, with $Y=HR$ imposed after the derivatives are taken, gives the evolution of the areal radius on that branch,
\begin{equation}
\begin{aligned}
\frac{\dd R_A}{\dd t}={}&\frac{HR_A}{6\mu_A-(1+\mu_A)^2(1+kr_A^2)^2}\\
&\times\Big[R_A^2\dot H\,(1+kr_A^2)^2(1+\mu_A)^2\\
&\qquad+2kr_A^2(3\mu_A-2)\Big].
\end{aligned}
\label{eq:dRdt}
\end{equation}
The square bracket contains a term proportional to $\dot H$ and a term proportional to $k$ that does not involve $\dot H$. Curvature also appears in the prefactor and in the first term, but at constant $H$ only the second term remains, so a marginal sphere at constant $H$ moves only because $k\neq0$. For $k=0$ only the term proportional to $\dot H$ remains, which recovers the flat McVittie evolution, and $R_A$ is constant in the flat stationary case. The fluid at fixed $r$ still expands, $\dot R=HRN$, so a marginal sphere of constant areal radius moves inward through the fluid with $B\,\dd r_A/\dd t=-N$ (since $0=\dd R_A/\dd t=\dot R+R'\,\dd r_A/\dd t$ with $R'=BY=BHR$), that is, along a null curve. For the smaller marginal spheres, this null hypersurface is the past branch of the Killing horizon at $R_{\rm s}$, as identified above.
With $\rho$ and $p$ of Eq.~\eqref{eq:rho-p}, the square bracket equals $-4\pi R_A^2(1+kr_A^2)^2(1+\mu_A)^2N_A(\rho_A+p_A)$, so that
\begin{equation}
\frac{\dd R_A}{\dd t}=-\frac{4\pi HR_A^3N_A(1+kr_A^2)^2(1+\mu_A)^2}{6\mu_A-(1+\mu_A)^2(1+kr_A^2)^2}\,(\rho_A+p_A).
\label{eq:dRA-nec}
\end{equation}
On the smaller marginal sphere, the denominator is positive away from a merger, so the area is nonincreasing wherever the null energy condition $\rho_A+p_A\geq0$ holds.

\subsection{Merger of the two marginal spheres}
\label{sec:merger}
We follow the solutions of the marginal condition, Eq.~\eqref{eq:marginal}, as \(M\) varies at a fixed cosmological time, holding \(a\), \(H\) and \(k\) fixed. When the background density is positive ($\Omega_k<1$, with the zero density boundary $\Omega_k=1$ sending the FLRW marginal sphere to infinity), the smaller and cosmological
marginal spheres are both present only
when $M$ lies below a critical value $M_c$. At $M=M_c$ the two spheres
coincide, and for $M>M_c$ the function $Y-HR$ has no zero. We call this coincidence an instantaneous merger and the coincident marginal sphere the merger sphere. The merger is thus defined at fixed $t$ as $M$ varies, and the end of this subsection discusses when it is also an event in the cosmological time of one spacetime. The trapping horizon does not depend on the choice of time coordinate, but the instantaneous merger does, since a different foliation would single out a different sphere. We use the surfaces of constant $t$ because the fluid worldlines are orthogonal to them, as in the flat case \cite{Faraoni:2012gz}.

At a fixed cosmological time, the merger occurs where $Y-HR$ has a double zero in $r$. Since $\chi=(Y-HR)(Y+HR)$ and $Y+HR=2HR\neq0$ on the branch $Y=HR$ with $H>0$ and $R>0$, the conditions $Y-HR=0$ and $\partial_r(Y-HR)=0$ are equivalent to $\chi=0$ and $\partial_r\chi=0$. The consequences of $\chi=0$ and $\partial_r\chi=0$ do not depend on the McVittie form of the
metric, so we state them in general.
\begin{proposition}
\label{prop:merger}
Consider a spherically symmetric solution of the Einstein equations with areal radius $R$, and assume the following:
\begin{itemize}
\item[(i)] There are coordinates $(t,r)$ in which the metric has no $dt\,dr$ term.
\item[(ii)] The total energy--momentum tensor carries no radial energy flux in these coordinates, $T_{tr}=0$.
\item[(iii)] On a surface of constant $t$, both $\chi=\nabla_\alpha R\,\nabla^\alpha R$ and $\partial_r\chi$ vanish at $r=r_A$, with $\partial_rR\neq0$ there.
\end{itemize}
Let $\rho_{\rm tot}$, $p_{r,{\rm tot}}$ and $p_{t,{\rm tot}}$ be the total energy density
and the total radial and tangential pressures in the orthonormal frame of the
timelike observers at fixed $r$, whose worldlines are normal to the surfaces of constant
$t$. Then
$8\pi\rho_{{\rm tot},A}R_A^2=1$, and the Weyl mass on the sphere $r=r_A$ is
\begin{equation}
M_{\rm W}(r_A)=\frac{R_A}{3}
+\frac{4\pi}{3}R_A^3
\left(p_{r,{\rm tot}}-p_{t,{\rm tot}}\right)_A.
\label{eq:prop-weyl}
\end{equation}
If the total matter source is a perfect fluid, this reduces to
$M_{\rm W}(r_A)=R_A/3$.
\end{proposition}

The proof takes three steps. By the definition of the Misner--Sharp energy,
$\chi=1-2E_{\rm MS}/R$, so the conditions $\chi=0$ and $\partial_r\chi=0$ together imply $E_{\rm MS}=R/2$ and
$\partial_rE_{\rm MS}=\tfrac12\partial_rR$ at $r_A$. Under the assumptions $g_{tr}=0$ and $T_{tr}=0$, the relation quoted in Sect.~\ref{sec:metric} gives
$\partial_rE_{\rm MS}=4\pi R^2\rho_{\rm tot}\,\partial_rR$. Equating the expressions for $\partial_rE_{\rm MS}$ and dividing by $\partial_rR\neq0$ leaves
$8\pi\rho_{{\rm tot},A}R_A^2=1$. Substituting $E_{\rm MS}=R_A/2$ and $8\pi\rho_{{\rm tot},A}R_A^2=1$ into the first line of Eq.~\eqref{eq:weyl}
gives
$M_{\rm W}(r_A)=R_A/2-R_A/6+(4\pi/3)R_A^3(p_{r,{\rm tot}}-p_{t,{\rm tot}})_A$,
which is Eq.~\eqref{eq:prop-weyl}. In the comoving chart of Ref.~\cite{Stephani:2003tm} the same result follows from two components of the Einstein equations, $G^t{}_t$ and $G^t{}_r$ (\ref{app:chart}).

The proposition says that a double zero of $\chi$ on a surface of constant $t$ fixes $E_{\rm MS}$ and $\rho_{\rm tot}$ on that sphere. For a given pressure anisotropy it then fixes the Weyl mass, whatever the metric functions are. For the McVittie solution it turns the conditions for a double zero, which contain radial derivatives of the metric functions, into the algebraic conditions of Eqs.~\eqref{eq:merger-condition} and~\eqref{eq:merger-weyl} below. The metric stays regular on the merger sphere. What becomes null there is $\nabla_\alpha R$, as on every marginal sphere, and at a double zero $\chi$ touches zero without changing sign.

For the McVittie metric, the fixed-\(r\) observers appearing in Proposition~\ref{prop:merger} are comoving with the fluid. At a merger on the branch $Y=HR$ with $H>0$, one has $Y=HR>0$ and hence $\partial_rR=BY>0$. The merger sphere therefore satisfies
\begin{equation}
8\pi\rho_AR_A^2=1,
\label{eq:merger-condition}
\end{equation}
which we call the instantaneous merger condition. The fluid is perfect, so for every $k$ the
Weyl mass on the merger sphere is
\begin{equation}
M_{\rm W}(r_A)=\frac{R_A}{3}.
\label{eq:merger-weyl}
\end{equation}
In the flat case $M_{\rm W}=M$, which recovers $R_A=3M$ \cite{Faraoni:2012gz}.
Inserting the density of Eq.~\eqref{eq:rho-p} and $Y=HR$ into
Eq.~\eqref{eq:merger-condition} gives
\begin{equation}
(1+\mu_A)^2(1+kr_A^2)^2=6\mu_A,
\label{eq:turn}
\end{equation}
which makes the denominator of Eq.~\eqref{eq:dRdt} vanish.

\begin{figure*}
    \centering
    \includegraphics[width=0.98\linewidth]{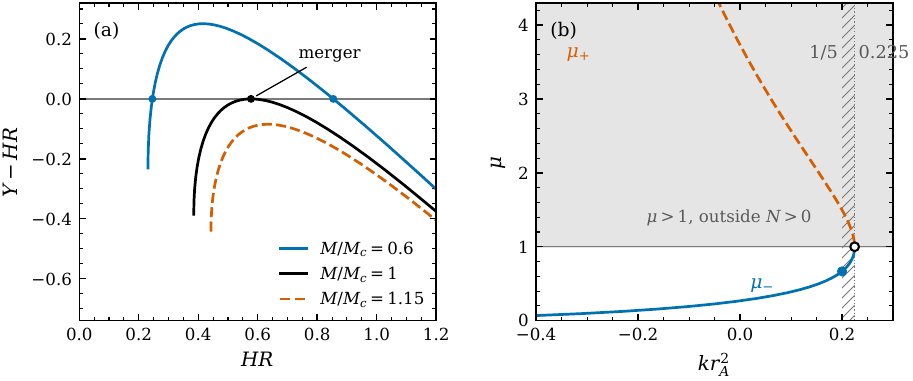}
        \caption{(a) Merger of the marginal spheres in the flat case, $k=0$: $Y-HR$ against $HR$ in the region $N>0$ for $M/M_c=0.6$, $1$ and $1.15$. Filled circles mark the marginal spheres, the zeros of $Y-HR$. The curve for $M=M_c$ touches zero at the merger sphere. Each curve ends on the surface $N=0$ ($\mu=1$). (b) The solutions $\mu_\pm$ of Eq.~\eqref{eq:turn} against $kr_A^2$. The shaded region $\mu>1$ lies outside the regular chart region, which $\mu_-$ leaves at $kr_A^2=(\sqrt6-2)/2\simeq0.225$ (open circle). For $H>0$ the merger ends earlier, at $kr_A^2=1/5$ (filled circle), where $\mu_-=2/3$. In the hatched strip the double zeros have $Y<0$ and belong to the contracting case $H<0$.}
    \label{fig:merger}
\end{figure*}

Viewed as a quadratic in $\mu_A$, Eq.~\eqref{eq:turn} has the solutions
\begin{equation}
\mu_\pm=\frac{2-2kr_A^2-k^2r_A^4\pm\sqrt{3-12kr_A^2-6k^2r_A^4}}{(1+kr_A^2)^2},
\label{eq:mu-roots}
\end{equation}
which are real for $kr_A^2\leq(\sqrt6-2)/2\simeq0.225$. The second zero of the discriminant occurs at \(kr_A^2=(-\sqrt6-2)/2\), outside the coordinate range \(kr^2>-1\). The two solutions satisfy $\mu_+\mu_-=1$. Only $\mu_-$ lies in the regular chart region $\mu<1$. At $k=0$ the solutions are $\mu_\pm=2\pm\sqrt3$, and at
$kr_A^2=(\sqrt6-2)/2$ they meet at $\mu=1$, where the lapse vanishes. Equation~\eqref{eq:turn} thus has exactly one solution in the regular chart region for each $-1<kr_A^2<(\sqrt6-2)/2$.
We may therefore parametrize the merger curve by the dimensionless variable $kr_A^2$. Figure~\ref{fig:merger} shows the solutions
$\mu_\pm$ and, in the flat case, how the smaller and cosmological marginal spheres merge.
\begin{figure*}[t]
    \centering
    \includegraphics[width=0.98\textwidth]{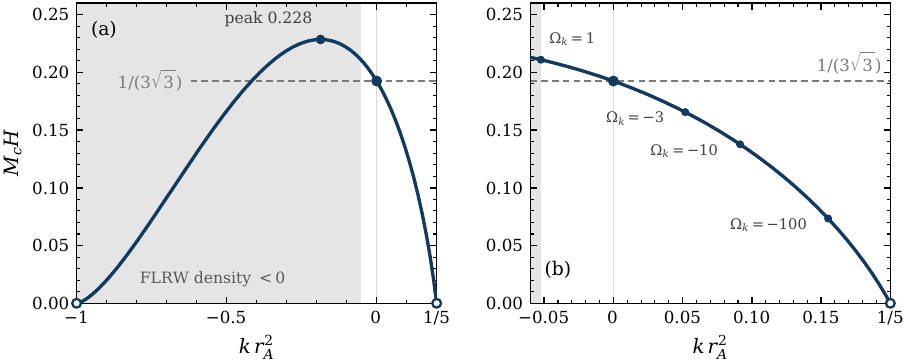}
    \caption{Critical mass $M_cH$ against the merger position $kr_A^2$, Eq.~\eqref{eq:Mc}. (a) The curve of double zeros for $H>0$, which describes a merger only to the right of its maximum, $kr_A^2>-0.187$. Open circles mark the excluded endpoints $kr_A^2=-1$, at the edge of the chart, and $kr_A^2=1/5$, reached only as $H\to0^+$. The filled circle is the flat value $1/(3\sqrt3)$. The shaded region has negative total background density, cosmological constant included. (b) Enlargement of the range with nonnegative background density, bounded by $\Omega_k=1$. The labels give $\Omega_k$ at the merger, Eq.~\eqref{eq:Omega-merger}.}
    \label{fig:critical-mass}
\end{figure*}
Combining Eq.~\eqref{eq:merger-weyl} with $M_{\rm W}=M(1+kr_A^2)^{-5/2}$ from Eq.~\eqref{eq:weyl}, and then using $Y_A=HR_A$, the critical
mass can be written
\begin{equation}
\begin{gathered}
M_c=\frac{R_A}{3}(1+kr_A^2)^{5/2},\\
M_cH=\frac{(1+kr_A^2)^{5/2}}{3}\,Y_A,
\end{gathered}
\label{eq:Mc}
\end{equation}
with
\begin{equation}
Y_A=\frac{1-kr_A^2-(1+kr_A^2)\mu_-}{(1+kr_A^2)(1+\mu_-)}.
\end{equation}
Here $M_c$ is a critical value of the metric parameter, not a quasilocal mass of the merger sphere. Not every double zero belongs to this curve, however. For
$H>0$ the merging spheres lie on $Y=HR$, and the merger therefore requires the
additional condition $Y_A=HR_A>0$. The sign of $Y_A$ divides the range
$-1<kr_A^2<(\sqrt6-2)/2$ of double zeros in the regular chart region into three parts.
\begin{itemize}
\item For $-1<kr_A^2<1/5$ one has $Y_A>0$, and the double zeros form a curve for $H>0$,
which we call the curve of double zeros. Toward negative curvature it extends to the
coordinate boundary $kr_A^2\to-1$ of the chart. Only its part with $kr_A^2>-0.187$ describes a merger of
two marginal spheres, as shown below. We call that part the merger
curve.
\item At $kr_A^2=1/5$, where Eq.~\eqref{eq:turn} gives $\mu_-=2/3$, one has $Y_A=0$ and
hence $M_cH=0$. The merger curve for $H>0$ ends at this point, which is its $H\to0^+$
endpoint.
\item For $1/5<kr_A^2<(\sqrt6-2)/2$ the double zeros have $Y_A<0$ and lie on
$Y=HR$ only when $H<0$. For $H>0$ the same double zeros satisfy $Y=-HR$ and do
not belong to the merger curve.
\end{itemize}

For $k=0$ one has $Y_A=(1-\mu_-)/(1+\mu_-)=1/\sqrt3$. The critical mass then
satisfies $M_cH=1/(3\sqrt3)$, which is the flat McVittie value \cite{Faraoni:2012gz}.
Figure~\ref{fig:critical-mass} shows how $M_cH$ departs from this flat value along
the curve of double zeros. For positive curvature $M_cH$ decreases from the flat value to zero as
$kr_A^2\to1/5$. For negative curvature the behavior is not monotonic. The product $M_cH$ first
rises above the flat value and reaches a maximum $M_cH\simeq0.228$ at
$kr_A^2\simeq-0.187$. Beyond it, along the rest of the curve of
double zeros, $M_cH$ falls to zero as $kr_A^2\to-1$.

The merger position $kr_A^2$ is related to the background through the curvature density parameter. On the merger sphere
$H=Y_A/R_A$, and with $R_A$ from Eq.~\eqref{eq:areal} the definition
$\Omega_k=-4k/(a^2H^2)$ becomes
\begin{equation}
\Omega_k=-\frac{4kr_A^2\,(1+\mu_-)^4}{(1+kr_A^2)^2\,Y_A^2}.
\label{eq:Omega-merger}
\end{equation}
Since $\Omega_k\equiv-4k/(a^2H^2)$ is a spatially uniform property of the background at the merger time rather than a local quantity on the sphere, Eq.~\eqref{eq:Omega-merger} simply rewrites that definition by substituting the merger sphere relation $H=Y_A/R_A$.
Equations~\eqref{eq:Mc} and~\eqref{eq:Omega-merger} give the curve of double zeros, and with it
the merger curve, in closed parametric form, as the pair $(\Omega_k,M_cH)$ with $kr_A^2$ as the parameter. They do not give $M_c$ as an explicit function of $a$, $H$ and $k$.

Not every point of the negative curvature part of the curve of double zeros has a
nonnegative background density. Over most of the range $-1<kr_A^2<0$ one has
$\Omega_k>1$, and the FLRW background density is then negative. Such a background
requires a sufficiently negative contribution to the total energy density, for
example from a negative cosmological constant or matter of negative density. For $kr_A^2<0$ the condition $\Omega_k\leq1$ holds only in the narrow interval
$-0.052\lesssim kr_A^2<0$. Since $\Omega_k\leq0$ whenever $k\geq0$, the background
density is nonnegative on the full range $-0.052\lesssim kr_A^2<1/5$. On this range
$\Omega_k$ decreases monotonically with $kr_A^2$. With $u\equiv(1+kr_A^2)(1+\mu_-)=\sqrt{6\mu_-}$ by Eq.~\eqref{eq:turn}, one has $kr_A^2=-(u^2-6u+6)/(u^2+6)$, which increases with $u$ for $u<\sqrt6$, and Eq.~\eqref{eq:Omega-merger} becomes $\Omega_k=(u^2+6)^5(u^2-6u+6)/[11664\,(u-2)^2]$. Its derivative has the sign of $(u-3)(5u^2-24u+18)/(u-2)^3$, which is negative for $1<u<2$. As $u$ runs from $u_1\simeq1.1604$, the only root of $\Omega_k=1$ in this interval, to $2$, $kr_A^2$ runs from $-0.0523$ to $1/5$ and $\Omega_k$ falls from $1$ to $-\infty$. Each value $\Omega_k\leq1$ thus
determines a unique merger position, and hence a unique value of $M_cH$. For a prescribed
background with $\Omega_k\leq1$ one therefore solves Eq.~\eqref{eq:Omega-merger}, an
algebraic equation for $kr_A^2$, and then evaluates Eq.~\eqref{eq:Mc}.

For $\Omega_k<1$ the condition $M<M_c$ is not only necessary but also sufficient for both marginal spheres to lie in the regular chart region, by the following counting argument. At any fixed cosmological time
$Y-HR$ is negative on the lapse-zero surface (Sect.~\ref{sec:smaller}) and at the far end of
the chart. There it tends to $-1$ for $k>0$ and to $-\infty$ for $k=0$. For $k<0$ it tends
to $-\infty$ as well, because $Y$ and $HR$ both diverge with $HR/Y\to1/\sqrt{\Omega_k}>1$.
As $M$ varies, zeros of $Y-HR$ in the regular chart region can therefore appear or
disappear only in pairs, at a merger. Two zeros exist for small $M$
(Sects.~\ref{sec:smaller} and~\ref{sec:cosmo-sphere}) and the merger at $M=M_c$ is the only
one, so both marginal spheres lie in the regular chart region for every $M<M_c$.

Proposition~\ref{prop:merger} characterizes a multiple zero of $\chi$. For two simple zeros to approach each other and disappear at the double zero as $M$ grows through $M_c$, two further conditions are needed. The zero must be exactly double,
$\partial_r^2(Y-HR)\neq0$, and $Y-HR$ must change with $M$ there. The second condition holds
everywhere. At fixed $t$ and $r$ the compactness $\mu$ is proportional to $M$, and
\begin{equation}
\partial_\mu(Y-HR)=-\frac{2}{(1+\mu)^2(1+kr^2)}-\frac{2HR}{1+\mu}<0
\label{eq:dGdmu-neutral}
\end{equation}
for $H>0$, so increasing $M$ lowers $Y-HR$ at every $r$. For the first condition we differentiate $Y-HR$
twice in $r$ at fixed $t$ and impose Eq.~\eqref{eq:turn} and $Y_A=HR_A$. In terms of the variable
$u=(1+kr_A^2)(1+\mu_-)$ introduced above the result is
\begin{equation}
r_A^2\,\partial_r^2(Y-HR)\big|_A=\frac{5u^2-24u+18}{6u}.
\label{eq:second-derivative}
\end{equation}
The numerator vanishes at $u_*=(12-3\sqrt6)/5\simeq0.930$, that is at $kr_A^2=-(2+3\sqrt6)/50\simeq-0.187$,
and its other zero lies above $\sqrt6$. For $u_*<u<2$, that is $-0.187<kr_A^2<1/5$, the second derivative is
negative. The double zero is then a maximum of $Y-HR$, and increasing $M$ through $M_c$ removes two simple zeros.
This range contains the whole range $-0.052\lesssim kr_A^2<1/5$ with nonnegative background density. At $u=u_*$
the zero is triple. For $kr_A^2<-0.187$ the second derivative is positive. The double zero is then a minimum of
$Y-HR$, and increasing $M$ through the critical value creates a pair of zeros instead of removing one, as a direct
count of the zeros confirms. That part of the curve of double zeros, which lies where $\Omega_k>1$, is therefore
not a merger. The numerator of Eq.~\eqref{eq:second-derivative} is also a factor of $\dd\Omega_k/\dd u$ above and
of the derivative of $M_cH=12\sqrt6\,u^{3/2}(2-u)/(u^2+6)^{5/2}$, which is Eq.~\eqref{eq:Mc} written with $u$.
Both $\Omega_k\simeq1.467$ and $M_cH\simeq0.228$ are therefore stationary at the triple zero. In the plane of the
background parameters $(\Omega_k,M_cH)$ the curve of double zeros thus has a cusp there, at which its merger part
meets the part on which pairs of zeros are created.

The merger has so far compared solutions with different $M$ at fixed $t$. Within a single spacetime $M$ is
constant, but cosmological evolution can drive $a(t)$ and $H(t)$ through the equality $M=M_c[a(t),H(t),k]$. The
double zero is then the instant at which two marginal spheres of that spacetime meet only if, in addition,
$\partial_t\chi\neq0$ at the merger sphere. Equation~\eqref{eq:dRdt} follows from
$\dd r_A/\dd t=-\partial_t\chi/\partial_r\chi$ along the trapping horizon, so this is the condition that its
numerator does not vanish at the merger. For $k=0$ the numerator is proportional to $\dot H$, and at constant $H$ to
$kr_A^2(3\mu_A-2)$, which is nonzero for $k\neq0$ because $\mu_-=u^2/6<2/3$. When the condition holds, the
trapping horizon $\chi=0$ is a smooth hypersurface near the merger sphere and is tangent there to the surface of
constant $t$. With Eq.~\eqref{eq:second-derivative} the smaller and cosmological marginal spheres then exist on
one side of the merger time and not on the other, they join on this hypersurface, and $\dd R_A/\dd t$ diverges. In
the flat stationary case the condition fails. There $\chi$ depends on $t$ and $r$ only through $R$, so
$\partial_t\chi$ vanishes together with $\partial_r\chi$. At $MH=1/(3\sqrt3)$ the double zero persists at all
times, on the degenerate horizon $R=3M$ of the Schwarzschild--de~Sitter spacetime, and no merger takes place in
time.
\subsection{The smaller marginal sphere}
\label{sec:smaller}
The relations above locate the marginal spheres only implicitly. To determine how the curvature of the FLRW background shifts the radii of the marginal spheres, we solve the marginal condition perturbatively, here for the smaller marginal sphere and in
Sect.~\ref{sec:cosmo-sphere} for the cosmological marginal sphere. Here and below, a perturbative shift of a radius compares the areal radii of two solutions at the same cosmological time that differ only in the parameter named: a shift caused by $k$ holds $M$, $Q$, $a$ and $H$ fixed (equivalently, it varies $k/a^2$ or $\Omega_k$ at fixed $M$, $Q$ and $H$), while a shift caused by $M$ or $Q$ holds the other source parameter, $H$ and $\Omega_k$ fixed (in contrast to the charged merger analysis of Sect.~\ref{sec:charged-spheres}, which varies $M$ at fixed $Q/M$, see Sect.~\ref{sec:charged}). Such a comparison is distinct from the motion of a sphere in one spacetime given by Eq.~\eqref{eq:dRdt}. Both calculations use the dimensionless parameters
\begin{equation}
\epsilon \equiv MH,
\qquad
\ell \equiv \frac{kM^2}{4a^2}.
\label{eq:eps-ell}
\end{equation}
We take \(\epsilon\ll1\) and \(|\ell|\ll1\). The parameter \(\epsilon\) compares the mass scale \(M\) with the Hubble scale \(H^{-1}\), while \(\ell\) measures curvature on the scale \(M\). The parameters $\epsilon$ and $\ell$ are invariant under the rescaling $r\to br$, $a\to a/b$, $k\to k/b^2$ of Sect.~\ref{sec:metric}. The definition of $\Omega_k$ relates $\epsilon$ and $\ell$ through
\begin{equation}
\ell=-\frac{\Omega_k\,\epsilon^2}{16}.
\label{eq:ell-omega}
\end{equation}

Equation~\eqref{eq:ell-omega} constrains $\ell$ differently for $k<0$ and for
$k>0$. For $k<0$ one has $\Omega_k>0$, and the condition $\Omega_k\leq1$ gives
$|\ell|\leq\epsilon^2/16$, which for $\epsilon\ll1$ lies far below $\epsilon$. The condition must be imposed by hand, because the McVittie metric leaves $a(t)$ as a free function and therefore does not by itself guarantee a nonnegative background density.

Only for $k>0$ can $\ell$ be comparable to $\epsilon$.
Equation~\eqref{eq:ell-omega} then gives $|\Omega_k|\sim16/\epsilon\gg1$, a strongly curved closed FLRW
background. The noncommuting limits of Sect.~\ref{sec:thermo} belong to this regime.

For the smaller marginal sphere we expand about the Schwarzschild limit $\epsilon=\ell=0$. At fixed $t$ the marginal condition contains $a(t)$ and $H(t)$ but no time derivatives, so the expansion holds at each instant, with $\epsilon$ and $\ell$ evaluated at that instant. The terms of the expansion that depend on $\ell$ alone can be obtained by setting $H=0$, so that $\epsilon=0$. The marginal
condition then reduces to $Y=0$, that is $\partial_rR=0$, and gives $\mu_A=(1-kr_A^2)/(1+kr_A^2)$. Inserting $\mu_A$ into Eq.~\eqref{eq:compactness} and into the definition of $\ell$ gives
\begin{equation}
\begin{gathered}
R_{\rm s}\big|_{H=0}=\frac{2M}{(1-kr_A^2)(1+kr_A^2)^{3/2}},\\
\ell=\frac{kr_A^2(1-kr_A^2)^2}{(1+kr_A^2)^3}.
\end{gathered}
\label{eq:H0-relations}
\end{equation}
For $k>0$, the lapse on the $H=0$ smaller marginal sphere is $N_A=kr_A^2\neq0$, so the static Killing vector remains timelike there and this sphere is not a Killing horizon \cite{Faraoni:2015ula}. It is instead a local minimum of the areal radius $R(r)$ on a surface of constant $t$. Since $H=0$ and $Y=0$ there, Eq.~\eqref{eq:expansions} gives $\theta_{\rm out}=\theta_{\rm in}=0$, so both null expansions vanish on this sphere. It is doubly marginal, not a generic past marginal sphere with one nonzero expansion. For $k<0$ one has $kr_A^2<0$
and $\mu_A>1$, so this $H=0$ marginal sphere lies outside the regular chart region. The smaller marginal sphere in the regular chart region therefore has no $H=0$ limit for $k<0$.

For $k>0$ the function $\ell(kr_A^2)$ of Eq.~\eqref{eq:H0-relations} is largest at
$kr_A^2=1/5$, where it equals $2/27$. The point $kr_A^2=1/5$ is the $H\to0^+$ endpoint of the merger
curve found in Sect.~\ref{sec:merger}. At $H=0$ the smaller marginal sphere, the minimum of $R(r)$, and the sphere of maximal areal radius merge where $\ell$ reaches $2/27$.

For $k<0$ a smaller marginal sphere in the regular chart region can occur at
nonzero $H$. To find when it does, we
first express $\ell$ and $\epsilon$ through the position of a marginal sphere.
For either sign of $k$, the definitions~\eqref{eq:eps-ell} and the marginal condition~\eqref{eq:marginal} give on a marginal sphere
\begin{equation}
\begin{gathered}
\ell=\frac{kr_A^2\mu_A^2}{1+kr_A^2},\\
\epsilon=\frac{2\mu_A\left[1-kr_A^2-\mu_A(1+kr_A^2)\right]}{\sqrt{1+kr_A^2}\,(1+\mu_A)^3}.
\end{gathered}
\label{eq:eps-ell-exact}
\end{equation}
Setting $\mu_A=1$ in Eqs.~\eqref{eq:eps-ell-exact} places the marginal sphere on
the lapse-zero surface, which is the boundary of the region $N>0$. Eliminating
$kr_A^2$ between the two relations at $\mu_A=1$ gives the boundary in terms of
$\epsilon$ and $\ell$. For $\ell<0$ the smaller marginal sphere lies in the
regular chart region only when
\begin{equation}
\epsilon>\frac{-\ell}{2\sqrt{1-\ell}},
\qquad \ell<0.
\label{eq:negative-k-existence}
\end{equation}
On the lapse-zero surface $Y-HR=-r(4aH+kr)/(1+kr^2)$, and
Eq.~\eqref{eq:negative-k-existence} states that this quantity is negative. Since
$r<1/\sqrt{|k|}$ in the chart, it is negative for every $M$ when $4aH\geq\sqrt{|k|}$, that
is, when $\Omega_k\leq64$.

For $|\ell|\ll1$ the condition~\eqref{eq:negative-k-existence} reads
$\epsilon>|\ell|/2$, which has a direct interpretation in terms of the lapse. By
Eq.~\eqref{eq:Y}, the lapse on a marginal sphere with $Y=HR$ is $N_A=kr_A^2+(1+kr_A^2)HR_A$. On the
smaller marginal sphere one has $kr_A^2\simeq\ell$ and $HR_A\simeq2\epsilon$ at leading
order, and therefore $N_A\simeq\ell+2\epsilon$. The inequality is thus the form of $N_A>0$ for $\ell<0$
at leading order.

At $\epsilon=\ell=0$ one has $R_{\rm s}=2M$ and $\mu_A=1$, the Schwarzschild values. As
$\epsilon$ and $|\ell|$ tend to zero, the smaller marginal sphere approaches the
lapse-zero surface from the side $\mu<1$, so its lapse becomes small. Quantities that contain
$1/N_A$, such as the surface gravity of Sect.~\ref{sec:thermo}, are therefore
sensitive to the ratio $\ell/\epsilon$ and not to $\ell$ alone. The radius $R_{\rm s}$, by contrast, has an expansion in powers of $\epsilon$ and $\ell$ in which the ratio $\ell/\epsilon$ does not appear. For the expansion of $R_{\rm s}$ we therefore count $\epsilon$ and $\ell$ as independent small quantities of the same order.

We solve Eqs.~\eqref{eq:eps-ell-exact} order by order for
$kr_A^2$ and $\mu_A$.\footnote{We write $kr_A^2=\sum x_{ij}\epsilon^i\ell^j$ and $\mu_A=1+\sum u_{ij}\epsilon^i\ell^j$, with $i+j\geq1$, insert both into Eqs.~\eqref{eq:eps-ell-exact}, and equate the coefficients of each monomial $\epsilon^i\ell^j$. At each order this gives two linear equations for the new coefficients, whose matrix is the Jacobian at $(kr_A^2,\mu_A)=(0,1)$, with determinant $-1/4$. Second order gives $kr_A^2=\ell+8\epsilon\ell+5\ell^2$ and $\mu_A=1-4\epsilon-2\ell+8\epsilon^2-10\epsilon\ell-8\ell^2$. Inserting these into $R_{\rm s}=M(1+\mu_A)^2/(2\mu_A\sqrt{1+kr_A^2})$, Eq.~\eqref{eq:compactness}, gives Eq.~\eqref{eq:Rs-neutral}, in which the term in $\epsilon\ell$ cancels. } At first order $kr_A^2\simeq\ell$ and
$\mu_A\simeq1-4\epsilon-2\ell$. Inserting the resulting expansions of \(kr_A^2\) and \(\mu_A\) to second order into
Eq.~\eqref{eq:compactness} gives
\begin{equation}
R_{\rm s}=2M\left(1-\frac{\ell}{2}+4\epsilon^2-\frac{9\ell^2}{8}+\cdots\right).
\label{eq:Rs-neutral}
\end{equation}
Equation~\eqref{eq:Rs-neutral} holds $M$ fixed.\footnote{On the smaller marginal sphere $M_{\rm W}\simeq M(1-5\ell/2)$, so at fixed Weyl mass $R_{\rm s}=2M_{\rm W}(1+2\ell+4\epsilon^2+\cdots)$. The sign of the curvature shift therefore depends on the mass held fixed. We hold $M$ fixed because it is the parameter of the metric and is constant in time.}
The terms that survive at $\ell=0$ are even in $\epsilon$, because at $\ell=0$ the marginal condition
reduces to $1-2M/R-H^2R^2=0$, which contains $H$ only through $H^2$. For $k\neq0$, the replacement $H\to-H$ exchanges the branches $Y=HR$ and $Y=-HR$. The radius on a fixed branch therefore need not be even in $H$, so odd powers of $\epsilon$ are allowed for $k\neq0$, although none appears at the order shown in Eq.~\eqref{eq:Rs-neutral}.
At fixed $M$, $a$ and $H$ the leading curvature term
decreases $R_{\rm s}$ for $k>0$ and increases $R_{\rm s}$ for $k<0$. The curvature correction at second order, proportional to $-\ell^2$, decreases $R_{\rm s}$ for either sign of $k$. The expansion holds away from the merger and from the lapse-zero
surface, and \ref{app:numerics} quantifies how the accuracy degrades near both.

\subsection{The cosmological marginal sphere}
\label{sec:cosmo-sphere}
For the cosmological marginal sphere we expand about the FLRW limit $M=0$.
There $Y=(1-kr^2)/(1+kr^2)$ and $R=ar/(1+kr^2)$, and the root of $Y=HR$ lying in the domain of the isotropic coordinates is
\begin{equation}
r_{\rm H}=\frac{-aH+\sqrt{a^2H^2+4k}}{2k},
\label{eq:zeroth-ord-cosm}
\end{equation}
with the limit $r_{\rm H}=1/(aH)$ in the flat case. Its areal radius is
\cite{Akbar:2006kj}
\begin{equation}
R_{\rm H}=\frac{ar_{\rm H}}{1+kr_{\rm H}^2}=\frac{1}{\sqrt{H^2+4k/a^2}}.
\label{eq:RH}
\end{equation}
Since the marginal condition gives $HR_{\rm H}=(1-kr_{\rm H}^2)/(1+kr_{\rm H}^2)$, $\Omega_k$ can be expressed directly in terms of the dimensionless position $kr_{\rm H}^2$,
\begin{equation}
\Omega_k=-\frac{4kr_{\rm H}^2}{(1-kr_{\rm H}^2)^2}.
\label{eq:omega-wH}
\end{equation}
For $k>0$ one has $r_{\rm H}<1/\sqrt{k}$, and the branch $Y=-HR$ has a second FLRW marginal sphere of the same areal radius beyond $r=1/\sqrt k$, the $M=0$ counterpart of the additional marginal sphere of Fig.~\ref{fig:schematic}. For $k<0$ a finite FLRW marginal sphere requires $\Omega_k<1$, and the second zero of $Y-HR$ then lies outside the chart.

Expanding the condition $Y=HR$ about $r_{\rm H}$ to
second order in $M$, with the dependence on $kr_{\rm H}^2$ kept exact, gives
\begin{equation}
\begin{aligned}
R_{\rm cos}={}&R_{\rm H}+\frac{(5kr_{\rm H}^2-1)M}{(1+kr_{\rm H}^2)^{5/2}}
-\frac{3M^2}{2ar_{\rm H}(1+kr_{\rm H}^2)^4}\\
&\times\left(1+5kr_{\rm H}^2-15k^2r_{\rm H}^4+5k^3r_{\rm H}^6\right).
\end{aligned}
\label{eq:cosm-radius}
\end{equation}

The areal radius is fixed by the area of the sphere, so fixing \(R\) identifies the same symmetry sphere in solutions with different \(M\). The shift of the radius caused by a small \(M\) then follows at first order by implicit differentiation as $-(\partial_M\chi/\partial_R\chi)\,M$. The response of $\chi$ to $M$ at fixed $R$ is
\begin{equation}
-\,\frac{\partial \chi}{\partial M}\bigg|_{R\ {\rm fixed},\,M=0}
=
\frac{2(1-5kr^2)}
{ar(1+kr^2)^{3/2}}.
\label{eq:response}
\end{equation}
The right-hand side of Eq.~\eqref{eq:response}, evaluated at the FLRW marginal sphere $r=r_{\rm H}$, changes sign at $kr_{\rm H}^2=1/5$. Since $\chi$ decreases outward through zero at the FLRW marginal sphere, from the untrapped region inside it to the antitrapped region outside it, $\partial_R\chi<0$ and the shift has the sign of $5kr_{\rm H}^2-1$. The
same factor appears in the coefficient of $M$ in Eq.~\eqref{eq:cosm-radius}. For
$kr_{\rm H}^2<1/5$ increasing $M$ decreases $R_{\rm cos}$, and at $k=0$
the linear term gives the Schwarzschild--de~Sitter behavior
$R_{\rm cos}\simeq H^{-1}-M$. For $kr_{\rm H}^2>1/5$ increasing $M$ increases $R_{\rm cos}$. By Eq.~\eqref{eq:omega-wH} the range $kr_{\rm H}^2>1/5$ corresponds to
$\Omega_k<-5/4$, a strongly curved closed universe.

\subsection{Marginal spheres at constant $H$}
\label{sec:const-H}
For $k=0$ and constant $H\neq0$ the areal radii of the marginal spheres are constant. For \(k\neq0\), a constant nonzero \(H\) requires more than a cosmological constant. In the
background, that is for $M=0$, the source of Eq.~\eqref{eq:rho-p} then also contains a fluid
of density $3k/(2\pi a^2)$ whose pressure is minus one third of its density. This fluid
cancels the spatial curvature term in the background Friedmann equation, which allows $H$
to remain constant. For $k<0$ its density is negative. For $M\neq0$ the curvature terms of
Eq.~\eqref{eq:rho-p} depend on radius, and the ratio of their pressure to their density
becomes $-1/[3(1-\mu)]$. Setting $\dot H=0$ in
Eq.~\eqref{eq:dRdt} gives
\begin{equation}
\frac{\dd R_A}{\dd t}
=\frac{2kr_A^2(3\mu_A-2)}{6\mu_A-(1+\mu_A)^2(1+kr_A^2)^2}\,HR_A.
\label{eq:dS9}
\end{equation}
Setting $k=0$ yields $\dd R_A/\dd t=0$, which is consistent with the fluid expansion $\dot R=HRN$ because the marginal sphere moves inward through the fluid along a null curve, $B\,\dd r_A/\dd t=-N$ (Sect.~\ref{sec:marginal}).
For $k\neq0$ and constant $H\neq0$, the right-hand side vanishes only at $\mu_A=2/3$.\footnote{A marginal sphere with $Y=HR$ and $\mu_A=2/3$ has $N_A=1/5$ and hence $kr_A^2<1/5$.
The denominator of Eq.~\eqref{eq:dS9} is positive on the smaller marginal sphere and
negative on the cosmological marginal sphere. The denominator vanishes only at a merger, so its sign on each marginal sphere does not change before the merger. For small $\epsilon$ and small $|kr_A^2|$ the denominator is close to $+2$ on the
smaller marginal sphere and close to $-1$ on the cosmological marginal sphere.} For small \(|\ell|\), the condition \(\mu_A=2/3\) occurs near \(MH=12/125\simeq0.096\), where the smaller marginal sphere of the flat case has $HR_A=1/5$. For \(MH<12/125\), the smaller marginal sphere moves outward for $k>0$ and inward for $k<0$. For \(MH>12/125\) the directions are reversed. For $k\neq0$, the cosmological marginal sphere never reaches $\mu_A=2/3$ and is therefore never at rest.

For the smaller marginal sphere in the regime $MH\ll1$ and $|\ell|\ll1$ one has $\mu_A\simeq1$ and $kr_A^2\simeq\ell$, so
Eq.~\eqref{eq:dS9} gives $\dd R_A/\dd t\simeq\ell\,HR_A$, in agreement with the time derivative of Eq.~\eqref{eq:Rs-neutral}. With $M$, $k$ and $H>0$ constant, $\ell\propto a^{-2}\propto e^{-2Ht}$, so the curvature
correction to $R_{\rm s}$ decays as $a^{-2}$. At late times $R_{\rm s}$
approaches the Schwarzschild--de~Sitter value
$R_{\rm s}\simeq2M(1+4M^2H^2)$. Since the marginal spheres move
even at constant $H$ when $k\neq0$, we turn to a description of their mechanics that does not
assume stationarity.

\section{Trapping horizon mechanics and the unified first law}
\label{sec:thermo}
Hayward's unified first law applies in any spherically symmetric spacetime, stationary or not \cite{Hayward:1997jp}. The Kodama vector is tangent to the surfaces of constant areal radius. When the spacetime is static, $H\equiv0$, it is $(Y/N)\,\partial_t$, parallel to the static Killing vector, and equal to it only for $k=0$, where $Y=N$. In the evolving McVittie geometry it takes the place of the Killing field in the normalization of the surface gravity \cite{Kodama:1979vn,Hayward:1997jp,Faraoni:2015ula}. The same tools have been applied to FLRW horizons \cite{Akbar:2006kj,Cai:2006rs,Lepe:2026hng} and to the temperature of flat McVittie \cite{DiCriscienzo:2007pcr,Faraoni:2007gq,Abdusattar:2022bpg}. The Hayward--Kodama surface gravity is half the d'Alembertian of $R$ in the $(t,r)$ plane
\cite{Hayward:1997jp}, given for the metric Eq.~\eqref{eq:metric} in \ref{app:kappa}. On a marginal sphere with $\theta_{\rm in}=0$, $\nabla^\alpha R$ is null and parallel to $e_{\rm in}^\alpha$. With the normalization $e_{\rm out}\!\cdot e_{\rm in}=-2$, the Hayward--Kodama surface gravity on the marginal sphere then reduces to $-(R_A/4)\,\mathcal L_{e_{\rm out}}\theta_{\rm in}|_A$, which is $\kappa_A$ as defined in Eq.~\eqref{eq:kappa-def}. This identification is valid for arbitrary $k$ and arbitrary $H(t)$, and also for the charged extension. \ref{app:kappa} checks it
directly for the charged metric.

Matter enters Hayward's first law through the work density $W\equiv-\tfrac12h^{ab}T_{ab}$, where $h_{ab}$ is the metric of the $(t,r)$ plane, $T_{ab}$ is the energy--momentum tensor, and the indices $a$ and $b$ run over $t$ and $r$ only. For a perfect fluid $W=(\rho-p)/2$. Restricted to the
trapping horizon, the unified first law reads \cite{Hayward:1997jp}
\begin{equation}
\dd E_{\rm MS} = \frac{\kappa_A}{8\pi}\,\dd(4\pi R_A^2) + W\,\dd V,
\label{eq:neutral-first-law}
\end{equation}
where $V=4\pi R_A^3/3$ is the areal volume. Here $\dd$ denotes a displacement
along the trapping horizon within one spacetime. We define
$T\equiv\kappa_A/(2\pi)$ on every marginal sphere, together with
$S=\pi R_A^2$, one quarter of its area. The area term is then $T\,\dd S$.
The sign of $T$ is the sign of $\kappa_A$. Although the marginal spheres in the expanding chart are past marginal, their outer or inner character depends on the sign of the surface gravity. The tunneling derivation for future outer trapping horizons \cite{Hayward:2008jq} therefore does not directly establish a thermal interpretation of $T$ on these spheres. In the evolving solutions we use $T$ and $S$ as geometric quantities. In the nondegenerate flat stationary case, the smaller marginal spheres foliate a Killing horizon, and the corresponding quantities agree with the Hawking temperature and the Bekenstein--Hawking entropy of the stationary black hole \cite{Hayward:1997jp}.

Hayward's expression $\kappa=E_{\rm MS}/R^2-4\pi RW$ for the surface gravity holds on every sphere as a consequence of the Einstein equations
\cite{Hayward:1997jp}, and the unified first law, Eq.~\eqref{eq:neutral-first-law}, is derived from it. On a marginal sphere $E_{\rm MS}=R_A/2$, and the expression becomes
\begin{equation}
\kappa_A=\frac{1}{2R_A}-2\pi R_A(\rho_A-p_A).
\label{eq:hayward-kappa}
\end{equation}
We write Eq.~\eqref{eq:hayward-kappa} as the sum of the auxiliary static horizon contribution $\kappa_\Lambda$ and a second term,
\begin{equation}
\begin{gathered}
\kappa_A=\kappa_\Lambda+2\pi R_A(\rho_A+p_A),\\
\kappa_\Lambda\equiv\frac{1}{2R_A}-4\pi R_A\rho_A .
\end{gathered}
\label{eq:kappa-split}
\end{equation}
The quantity $\kappa_\Lambda$ is the value that $\kappa_A$ would take if the fluid on the sphere were a
cosmological constant with the same density, $p_A=-\rho_A$. It is the surface gravity $\tfrac12\,\dd f/\dd R$ of an auxiliary Schwarzschild--de~Sitter horizon of radius $R_A$, with $f(R)=1-2m/R-\Lambda R^2/3$, $\Lambda=8\pi\rho_A$ and $m$ fixed by $f(R_A)=0$. The auxiliary static
geometry shares only $R_A$ and $\rho_A$ with the sphere and is not a region of the evolving
spacetime. Where $\rho_A<0$, which requires $\Omega_k>1$, its cosmological constant is negative
and it is Schwarzschild--anti-de~Sitter. The term $2\pi R_A(\rho_A+p_A)$ measures how far the fluid
on the sphere is from a cosmological constant. Without the central mass the split reproduces the known surface gravity of the FLRW apparent horizon, $\kappa=-(1/R_A)[1-\dot R_A/(2HR_A)]$ \cite{Cai:2006rs,Akbar:2006kj}, with $\kappa_\Lambda=-1/R_A$ and the second term $\dot R_A/(2HR_A^2)$ by the Friedmann equations.

With $M\neq0$ or $Q\neq0$, Eqs.~\eqref{eq:rho-p}, \eqref{eq:charged-density} and~\eqref{eq:charged-pressure} show that $\rho+p$ vanishes on a whole surface of constant $t$ only for $k=0$ and $\dot H=0$, since $\mu$ takes a continuous range of values there. Only in the flat stationary case is therefore $\kappa_A=\kappa_\Lambda$ on every marginal sphere.

The quantity $\kappa_\Lambda$ also provides a necessary condition for a merger of marginal spheres. The two relations used in the proof of Proposition~\ref{prop:merger}, with
$\rho_{\rm tot}=\rho$ for the neutral solution, give on a marginal sphere on the surface of constant $t$
\begin{equation}
\partial_r\chi\big|_A=2\kappa_\Lambda\,\partial_rR\big|_A .
\label{eq:dchi-kappa}
\end{equation}
Since $\partial_rR\neq0$ on the branch $Y=HR$, a multiple zero of $\chi$ there is the condition
$\kappa_\Lambda=0$, which is the merger condition of Eq.~\eqref{eq:merger-condition} and Sect.~\ref{sec:merger}. On the merger sphere only the second
term of Eq.~\eqref{eq:kappa-split} remains,
\begin{equation}
\left.\kappa_A\right|_{\mathrm{merger}}
=2\pi R_A(\rho_A+p_A).
\label{eq:kappa-merger}
\end{equation}
The merger sphere is therefore degenerate, $\kappa_A=0$, if and only if $\rho_A+p_A=0$.

For a static black hole, two horizons that merge form a degenerate horizon, and Eq.~\eqref{eq:kappa-merger} shows that this no longer holds once the geometry evolves. Three notions are involved. The instantaneous merger is a double zero of $\chi$ on a surface of constant $t$, which is $\kappa_\Lambda=0$ by Eq.~\eqref{eq:dchi-kappa} and depends on the foliation. A degenerate marginal sphere has $\kappa_A=0$, is neither outer nor inner, and is a property of the trapping horizon alone. A degenerate Killing horizon exists only in the stationary case. In the flat stationary case the three coincide, because $\chi=f(R)$ there and a double zero of $f$ is the degenerate horizon of Schwarzschild--de~Sitter or Reissner--Nordstr\"om--de~Sitter. Outside that case the merger sphere has $\kappa_A=2\pi R_A(\rho_A+p_A)$, so it is degenerate only where $\rho_A+p_A=0$, and otherwise it is past outer or past inner.

More generally, under the assumptions of Proposition~\ref{prop:merger},
Eqs.~\eqref{eq:kappa-split} and~\eqref{eq:dchi-kappa} hold with $\rho_{\rm tot}$ and
$p_{r,{\rm tot}}$ in place of $\rho$ and $p$, and an anisotropic matter source gives
\begin{equation}
\left.\kappa_A\right|_{\mathrm{merger}}
=2\pi R_A
(\rho_{\mathrm{tot}}+p_{r,\mathrm{tot}})_A.
\label{eq:kappa-merger-aniso}
\end{equation}
The sign of the surface gravity at the merger is thus the sign of
$\rho_{\mathrm{tot}}+p_{r,\mathrm{tot}}$, which the null energy condition requires to be
nonnegative. For a radial electromagnetic field the electromagnetic contributions satisfy
$\rho_{\mathrm{EM}}+p_{r,\mathrm{EM}}=0$. The radial Maxwell stress therefore cancels in the sum, and for the Vaidya--Shah solution Eq.~\eqref{eq:kappa-merger-aniso} reduces to the fluid expression,
Eq.~\eqref{eq:kappa-merger}.

Two cases illustrate Eq.~\eqref{eq:kappa-merger}. The first is
the flat case with a Hubble rate that varies in time. For $k=0$ every marginal sphere with $Y=HR$ has
$N_A=HR_A$, and Eqs.~\eqref{eq:rho-p} and \eqref{eq:kappa-merger} give
\begin{equation}
\left.\kappa_A\right|_{\mathrm{merger},\,k=0}
=-\frac{\dot H}{2H}.
\label{eq:kappa-merger-flat}
\end{equation}
The merger sphere is then degenerate only in the stationary case $\dot H=0$.

The second case is nonzero curvature at constant $H$. Equation~\eqref{eq:rho-p} then gives
\begin{equation}
8\pi(\rho+p)=\frac{4k\,(2-3\mu)}{a^2(1+\mu)^5(1-\mu)}.
\label{eq:rho-plus-p}
\end{equation}
On the merger curve of Sect.~\ref{sec:merger} one has $\mu_A=\mu_-<2/3$, so $\kappa_A$ on the
merger sphere has the sign of $k$. For $k>0$ the merger sphere is therefore past outer, in agreement with Ref.~\cite{Esfandiar:2025yip}, which finds this at the moment two marginal spheres form in a matter-dominated background. For example, $\kappa_AR_A\simeq0.081$ at $kr_A^2=0.1$, where $\Omega_k\simeq-13$, and
$\kappa_AR_A\simeq-0.077$ at $kr_A^2=-0.05$, where $\Omega_k\simeq0.97$. Since $\kappa_A$ varies continuously along the
trapping horizon, it has this sign on both marginal spheres sufficiently close to the
merger. Near a positive curvature merger the cosmological marginal sphere is therefore past
outer, and it becomes past inner only farther from the merger. Near a negative curvature
merger the smaller marginal sphere is past inner. By Eq.~\eqref{eq:kappa-merger} a past inner merger sphere is one on which $\rho_A+p_A<0$, so every negative curvature merger at constant $H$ violates the null energy condition on the merger sphere.

Equation~\eqref{eq:rho-plus-p} shows where the fluid satisfies the null energy condition $\rho+p\geq0$ at constant $H$, namely where $k(2-3\mu)\geq0$. For $k>0$ the condition fails for $2/3<\mu<1$, and for $k<0$ it fails for $\mu<2/3$. For small $|\ell|$ and $MH<12/125$ the smaller marginal sphere has $\mu_A>2/3$ (Sect.~\ref{sec:const-H}) and therefore lies in the first of these regions. For the neutral fluid and a general expansion history the condition reads $\dot H\leq2k(2-3\mu)/[a^2(1+\mu)^6]$, which is $\dot H\leq0$ in the flat case. For $k>0$ in a matter-dominated background it is the null energy condition analyzed in Ref.~\cite{Esfandiar:2025yip}, with their radial variable equal to $1/\mu$. Section~\ref{sec:charged-first-law} gives the charged form.

We now evaluate $\kappa_A$ on the smaller marginal sphere at constant $H$, the case of Sect.~\ref{sec:const-H}. On this sphere $R_A\simeq2M$, $kr_A^2\simeq\ell$ and
$N_A\simeq\ell+2\epsilon$ (Sect.~\ref{sec:smaller}). The term of
Eq.~\eqref{eq:kappa-closed} proportional to $1/N_A$ carries the whole curvature
correction at leading order, and
\begin{equation}
4M\kappa_A\simeq1-\frac{\ell}{2(\ell+2\epsilon)}.
\label{eq:kappa-leading}
\end{equation}
Since the ratio $\ell/\epsilon$ is arbitrary (Sect.~\ref{sec:smaller}), Eq.~\eqref{eq:kappa-leading} keeps the combination $\ell/(\ell+2\epsilon)$ whole and is not a Taylor expansion in $\ell$ at fixed $\epsilon$. It omits two kinds of terms. The de~Sitter background contributes terms of order $\epsilon^2$, since at $\ell=0$ the exact value is $4M\kappa_A=1-16\epsilon^2+O(\epsilon^4)$. The curvature contributes terms of order $\ell$ with a coefficient of several units. The relative error of Eq.~\eqref{eq:kappa-leading} is below $1\%$ for $\epsilon\lesssim10^{-2}$ and $|\ell|\lesssim10^{-3}$. It reaches $3\%$ at $\epsilon=0.04$ with $\ell=0$, and $7\%$ at $\epsilon=\ell=0.01$, where the exact value of $4M\kappa_A$ on the smaller marginal sphere is $0.78$ and Eq.~\eqref{eq:kappa-leading} gives $0.83$. The
correction is negligible for $|\ell|\ll\epsilon$, which by
Eq.~\eqref{eq:ell-omega} covers every background with $k<0$ and
$\Omega_k\leq1$. The correction becomes of order one when $\ell$ is comparable to
$\epsilon$, which requires the strongly curved closed background of
Sect.~\ref{sec:smaller}.

For positive curvature the correction in Eq.~\eqref{eq:kappa-leading} lowers
$\kappa_A$. In the regime $\epsilon\ll\ell\ll1$ the ratio $\ell/(\ell+2\epsilon)$
tends to one, and $\kappa_A$ falls from $1/(4M)$ toward $1/(8M)$, so the limits of zero
curvature and zero $H$ do not commute for $k>0$. This regime can be checked against an exact result. The smaller marginal
sphere is then close to its $H=0$ counterpart of Sect.~\ref{sec:smaller}, on which
Eq.~\eqref{eq:kappa-closed} gives exactly $\kappa_A=(1-5kr_A^2)/[4R_A(1+kr_A^2)]$. For small $\ell$ this is
$4M\kappa_A\simeq(1-11\ell/2)/2$, which confirms the limit $1/2$ and the size of the omitted curvature terms. The two limits approach the Schwarzschild point $\epsilon=\ell=0$ from different directions, and $\kappa_A$ depends on the direction because it contains $1/N_A$, with $N_A\to0$ there (Sect.~\ref{sec:smaller}). The direction is the ratio $\ell/\epsilon$, which compares the curvature $kr_A^2$ of the slice at the sphere with the expansion $MH$. For $\epsilon\gg\ell$ the marginal condition $Y=HR$ is met with $Y_A\simeq N_A$, as on the Killing horizon of Schwarzschild--de~Sitter. For $\ell\gg\epsilon$ it is met with $Y_A\simeq0$, so the sphere tends to the minimal sphere of a static slice, a throat. At leading order $4M\kappa_A\simeq(1+Y_A/N_A)/2$, with $Y_A/N_A\simeq2\epsilon/(\ell+2\epsilon)$ (since $Y_A=HR_A\simeq2\epsilon$ and $N_A\simeq\ell+2\epsilon$). Whenever the static minimal sphere exists in the regular chart region (for $k>0$), it requires the radial tension $8\pi p_AR_A^2=-1$ \cite{Morris:1988cz}. As $k\to0$ at $H=0$, $\rho_A\to0$ while $2\pi R_Ap_A=-1/(4R_A)$ stays finite and subtracts half of $1/(2R_A)$ in Eq.~\eqref{eq:hayward-kappa}, halving $\kappa_A$. The mechanism is local. Both $\epsilon$ and $\ell$ are values on the sphere, and $k$ appears only through the curvature of the slice there. Only the limit $k\to0$ at fixed $H$ ends on a Killing horizon, where $\kappa_A\simeq1/(4M)$ is the surface gravity of a black hole in equilibrium. The throat is not a horizon, so the value $1/(8M)$ has no thermal meaning, and the difference between the two limits is not a discontinuity of a temperature. In this regime the fluid on the sphere violates the null energy condition, since $k>0$ and $\mu_A>2/3$ in Eq.~\eqref{eq:rho-plus-p}. The exact $H=0$ value of
$\kappa_A$ vanishes at $kr_A^2=1/5$, the $H\to0^+$ endpoint of the merger curve of
Sect.~\ref{sec:merger}.

For negative curvature the correction in Eq.~\eqref{eq:kappa-leading} raises
$\kappa_A$ instead, because $\ell<0$ and $\ell+2\epsilon>0$. The correction grows
without bound as $\epsilon$ approaches the lower limit $|\ell|/2$ of
Sect.~\ref{sec:smaller}, where the lapse $N_A\simeq\ell+2\epsilon$ vanishes.
Approaching this limit requires $\Omega_k>1$, that is, a negative background density.

Within the range of validity of Eq.~\eqref{eq:kappa-leading} the surface gravity
$\kappa_A$ stays positive for either sign of $k$, so the smaller marginal sphere
remains past outer. The past inner character found above occurs near a negative curvature
merger, which lies outside this range.

In the constant-$H$ case Eq.~\eqref{eq:rho-p} gives
$8\pi M^2p_A\simeq-\ell/[4(\ell+2\epsilon)]$ at leading order, which reproduces
Eq.~\eqref{eq:kappa-leading} when inserted into Eq.~\eqref{eq:kappa-split}, so the shift of $\kappa_A$ sits in the term $2\pi R_A(\rho_A+p_A)$.

Writing $E_{\rm MS}$ in Hayward's expression for $\kappa$ as the Weyl mass of Eq.~\eqref{eq:weyl} plus the
fluid part $4\pi\rho R^3/3$, and evaluating on a marginal sphere, turns the condition $\kappa_A>0$ into
\begin{equation}
\frac{1}{3}\rho_A-p_A
<
\frac{M}{2\pi R_A^3}(1+kr_A^2)^{-5/2},
\label{eq:kappa-bound-neutral}
\end{equation}
which in the flat case is the bound of Ref.~\cite{Abdusattar:2022bpg}.

Reading the area term as a quasistatic heat term requires the marginal sphere to move slowly
on the timescale $|\kappa_A|^{-1}$. The ratio $|\dd R_A/\dd t|/(|\kappa_A|R_A)$
measures the rate of motion, since twice the ratio is the fractional change of $S$ over the
time $|\kappa_A|^{-1}$. The ratio vanishes in the flat stationary case. On the smaller marginal sphere with $k\neq0$ at constant
$H$, Eqs.~\eqref{eq:dS9} and \eqref{eq:kappa-leading} give
\begin{equation}
\frac{|\dd R_A/\dd t|}{|\kappa_A|R_A}
\simeq\frac{8\epsilon|\ell|(\ell+2\epsilon)}{\ell+4\epsilon},
\end{equation}
which reduces to $4\epsilon|\ell|$ for $|\ell|\ll\epsilon$ and stays small across the
perturbative range. The estimate uses cosmological time $t$ and gives only the
order of magnitude once $\ell$ is comparable to $\epsilon$. At a generic nondegenerate merger where $\rho_A+p_A\neq0$ (so the numerator of Eq.~\eqref{eq:dRA-nec} does not vanish), the ratio
diverges, because $\dd R_A/\dd t$ diverges while $\kappa_A$ stays finite. A small ratio is
necessary but not sufficient for a quasistatic reading. The slowly evolving horizons of
Refs.~\cite{Booth:2003ji,Booth:2006bn} also require the trapping horizon to be nearly null, with small shear and small matter flux across
it. We leave the test of the additional requirements for future work.

\section{Charged Vaidya--Shah extension}
\label{sec:charged}
The charged extension of the curved McVittie solution is the Vaidya--Shah spacetime
\cite{Vaidya:1966zzc,Vaidya:1968zza,Gurses:2019ilr}, and the spatially flat charged
solution has been studied in Refs.~\cite{Faraoni:2014nba,Guariento:2019ock}. Table~\ref{tab:local} separates the constants $M$ and $Q$
of the metric from the charge, mass and energy that belong to each sphere.

Throughout this section $\rho$ and $p$ denote the density and pressure of the fluid, and $\rho_{\rm tot}$, $p_{r,{\rm tot}}$ and $p_{t,{\rm tot}}$ the total stresses including the electromagnetic field. For $k\neq0$ the charge is distributed through the fluid, so $q(r)$ differs from $Q$ and the region outside a sphere is not the vacuum Reissner--Nordstr\"om geometry (Sect.~\ref{sec:gauss}). Wherever charged solutions with different $M$ are compared, in Sect.~\ref{sec:charged-spheres} and \ref{app:numerics}, the ratio $Q/M$ is held fixed, so $Q$ changes with $M$.

\begin{table}[h!]
\caption{Constants of the metric and quantities defined on each sphere. The
last column gives their values in the charged solution, derived in
Sects.~\ref{sec:gauss} and~\ref{sec:charged-first-law}. For $k=0$ the entries for $q$ and $M_{\rm W}$ reduce to
$q=Q$ and $M_{\rm W}=M-Q^2/R$.}
\label{tab:local}
\renewcommand{\arraystretch}{1.3}
\begin{tabular}{@{}p{0.11\linewidth}>{\raggedright\arraybackslash}p{0.38\linewidth}p{0.40\linewidth}@{}}
\toprule
$M$, $Q$ & parameters of the metric & constants\\
$q$ & Gauss charge enclosed by the sphere & $Q\,(1+kr^2)^{-3/2}$\\
$M_{\rm W}$ & Weyl mass, which sets the tidal field & $M(1+kr^2)^{-5/2}-q^2/R$\\
$E_{\rm MS}$ & Misner--Sharp energy enclosed by the sphere &
$M_{\rm W}+4\pi\rho R^3/3+q^2/(2R)$\\
\botrule
\end{tabular}
\end{table}

We work in the Einstein--Maxwell system with a single perfect fluid as source, $G_{\alpha\beta}=8\pi(T_{\alpha\beta}+T^{\rm EM}_{\alpha\beta})$, where $T_{\alpha\beta}=(\rho+p)u_\alpha u_\beta+p\,g_{\alpha\beta}$ and $T^{\rm EM}_{\alpha\beta}$ is the electromagnetic energy--momentum tensor. The current is comoving, with charge density $\sigma$ \cite{Gurses:2019ilr},
\begin{equation}
\nabla_\beta F^{\alpha\beta}=4\pi J^\alpha,
\qquad
J^\alpha=\sigma u^\alpha,
\label{eq:maxwell-system}
\end{equation}
where $u^\alpha$ is the four-velocity of the fluid and $F_{\alpha\beta}$ is the electromagnetic field tensor.

The Vaidya--Shah metric has the form of Eq.~\eqref{eq:metric}
\cite{Vaidya:1966zzc,Vaidya:1968zza,Gurses:2019ilr}, with
\begin{equation}
\begin{aligned}
N&=\frac{1-\mu^2+\lambda^2}{\Xi},
\qquad
B=\frac{a(t)\,\Xi}{1+kr^2},\\
\Xi&\equiv(1+\mu)^2-\lambda^2.
\end{aligned}
\label{eq:charged-metric}
\end{equation}
Here $\mu$ is the compactness of Eq.~\eqref{eq:mu} and
$\lambda\equiv Q\sqrt{1+kr^2}/[2a(t)r]$ is the charge analog of $\mu$, so that
$\lambda=(Q/M)\mu$. At $Q=0$ one has $\lambda=0$ and $\Xi=(1+\mu)^2$, and $N$ and $B$
reduce to the expressions of Eq.~\eqref{eq:mu}. The areal radius is
\begin{equation}
R=Br=\frac{ar\,\Xi}{1+kr^2}.
\label{eq:areal-charged}
\end{equation}
The fluid density and pressure are \cite{Gurses:2019ilr}
\begin{align}
8\pi\rho&=3H^2+\frac{12k(1+\mu)}{a^2\,\Xi^3},\label{eq:charged-density}\\
8\pi p&=-\frac{2\dot H}{N}-3H^2-\frac{4k}{a^2N\,\Xi^3},\label{eq:charged-pressure}
\end{align}
which reduce to Eq.~\eqref{eq:rho-p} at $Q=0$. In the neutral solution the background condition $\Omega_k\leq1$ guarantees a nonnegative fluid density at every radius (Sect.~\ref{sec:metric}), and we use it as the criterion for a physically acceptable source. We now check whether this criterion carries over to the charged solution. For $M\geq|Q|$ one has $|\lambda|\leq\mu$, so $\Xi\geq1+2\mu$ and $0<(1+\mu)/\Xi^3\leq1$. For $k<0$ the density is then at least its background value, and $\Omega_k\leq1$ again makes it nonnegative at every radius, as in Sect.~\ref{sec:metric}. For $|Q|>M$, the density can be negative even when $\Omega_k\leq1$. With $M=0$, $Q=1$, $a=1$, $k=-0.001$ and $H=0.1$, for example, $\Omega_k=0.4$, yet $8\pi\rho\simeq-0.040$ at $r=0.75$, where $N\simeq2.6$.

The case $M=0$ and $Q\neq0$ requires separate treatment. The lapse numerator
$1+\lambda^2$ never vanishes, while $\Xi=1-\lambda^2$ vanishes at $\lambda=1$, which in the flat case is the sphere $r=|Q|/(2a)$. At $\lambda=1$ the areal radius vanishes and the electromagnetic invariants diverge. The divergence agrees with the naked
singularity of flat charged McVittie when $|Q|>M$ \cite{Faraoni:2014nba}. For $M=0$ there is no smaller marginal sphere, only the naked singularity at $\lambda=1$, but a
cosmological marginal sphere remains in the flat case \cite{Faraoni:2014nba} and,
for small $k$, in the expansion of Sect.~\ref{sec:charged-spheres}. We do not classify configurations with $M\neq0$, $Q\neq0$
that have no smaller marginal sphere.

\subsection{Marginal spheres and trapping horizon evolution}
\label{sec:charged-spheres}
Charge decreases the radius of the smaller marginal sphere, just as charge decreases the
horizon radius of the Reissner--Nordstr\"om black hole. The marginal spheres are otherwise
found as in Sect.~\ref{sec:geometry}.
Section~\ref{sec:marginal} used only $Y=(N-kr^2)/(1+kr^2)$ and $\dot R=HRN$. Both relations
still hold, so the marginal condition, the null expansions and the past character
carry over with the charged $N$ and $R$. Only the closed form of $\kappa_A$ changes.
In the flat stationary case $\kappa_A$ reads
\begin{equation}
\kappa_A=-\frac{R_A^2-3MR_A+2Q^2}{R_A^3}.
\label{eq:kappa-RNdS}
\end{equation}
For $|Q|<M$ the smaller marginal sphere, which reduces to the
Reissner--Nordstr\"om black hole horizon as $H\to0$, is then past outer, and the cosmological marginal sphere is past inner.

In the flat stationary case, the marginal condition implies
\begin{equation}
H^2R^4-R^2+2MR-Q^2=0.
\label{eq:RNdS-quartic}
\end{equation}
For a charged Reissner--Nordstr\"om--de~Sitter black hole with three distinct horizons, this polynomial has four real roots, three positive and one negative. The positive roots give the radii of the Cauchy, black hole and cosmological horizons.

Which of these roots correspond to marginal spheres in the expanding chart? For $0<|Q|\leq M$, with $\gamma\equiv\sqrt{1-Q^2/M^2}$, the areal radius in the chart satisfies $R\geq M(1+\gamma)$ (strictly for $|Q|=M$). Since $f(R)=1-2M/R+Q^2/R^2-H^2R^2<0$ on the entire interval $[M(1-\gamma),M(1+\gamma)]$, the static region $f>0$ between the black hole and cosmological horizons lies strictly above $M(1+\gamma)$, whereas the Cauchy horizon lies below $M(1-\gamma)\leq M(1+\gamma)$. Neither its radius nor the negative root is therefore attained in the chart. When the two admissible roots on the branch $Y=HR$ exist, they give the smaller and cosmological marginal spheres. The smaller sphere has the areal radius of the black hole event horizon but lies on the past branch of the corresponding Killing horizon, as discussed in Sect.~\ref{sec:marginal}.

The marginal spheres also move as the universe expands, and, as in Sect.~\ref{sec:merger}, their rate of change along the trapping horizon decides whether two marginal spheres of one spacetime actually meet as time passes. Implicit differentiation of $\chi(t,r_A(t))=0$ along the trapping horizon, gives
\begin{equation}
\frac{\dd R_A}{\dd t}=\left.\left(\partial_tR-\partial_rR\,\frac{\partial_t\chi}{\partial_r\chi}\right)\right|_{r_A}.
\label{eq:RdotQ}
\end{equation}
Substituting the charged $N$ and $R$ of Eqs.~\eqref{eq:charged-metric} and \eqref{eq:areal-charged}, we derive the charged form of Eq.~\eqref{eq:dRdt} in closed form in \ref{app:charged-evolution} with its limiting cases and a numerical check.

To locate a merger in the charged solution we apply Proposition~\ref{prop:merger} to the total energy--momentum tensor, which now includes the radial electric field. The field adds $q^2/(8\pi R^4)$ to the total energy density and makes the total pressure anisotropic, $p_{r,{\rm tot}}-p_{t,{\rm tot}}=-q^2/(4\pi R^4)$. A coincidence of two marginal spheres must therefore satisfy
\begin{equation}
8\pi\rho_AR_A^2+\frac{q_A^2}{R_A^2}=1,
\qquad
M_{\rm W}(r_A)=\frac{R_A^2-q_A^2}{3R_A},
\label{eq:charged-merger}
\end{equation}
where the Gauss charge $q_A=q(r_A)$ and the Weyl mass of the charged solution are listed in Table~\ref{tab:local} and derived in Sects.~\ref{sec:gauss} and~\ref{sec:charged-first-law}. In the flat stationary case, where $q=Q$ and $M_{\rm W}=M-Q^2/R$, the second relation becomes $R_A^2-3MR_A+2Q^2=0$, the degeneracy condition of the Reissner--Nordstr\"om--de~Sitter horizons, at which $\kappa_A$ of Eq.~\eqref{eq:kappa-RNdS} vanishes.

As in the neutral case, the double zero can also be found directly. On the branch $Y=HR$ one has $\partial_r(HR)=HBY=Y^2/r$, so $\partial_r(Y-HR)=0$ becomes $r\,\partial_rY=Y^2$. With $\partial_r\mu=-\mu/[r(1+kr^2)]$, $\partial_r(kr^2)=2kr^2/r$ and $\lambda=(Q/M)\mu$, this is an algebraic relation between $\mu_A$ and $kr_A^2$,
\begin{equation}
\Xi_A^2\,(1+kr_A^2)^2=6\mu_A(1+\mu_A)^2-2\lambda_A^2\,(3\mu_A+4).
\label{eq:turn-charged}
\end{equation}
At $Q=0$ it reduces to Eq.~\eqref{eq:turn}, and the first relation of Eq.~\eqref{eq:charged-merger}, with the density of Eq.~\eqref{eq:charged-density} and the Gauss charge of Eq.~\eqref{eq:enclosed-charge}, gives the same equation. Equation~\eqref{eq:turn-charged} is quartic in $\mu_A$ but linear in $(1+kr_A^2)^2$, so $kr_A^2$ is a single valued function of $\mu_A$, and at fixed $Q/M$ we use $\mu_A$ as the parameter. Its roots at fixed $kr_A^2$ are merger spheres of different backgrounds, not marginal spheres of one spacetime. With $Y_A=HR_A$, the areal radius of Eq.~\eqref{eq:areal-charged} and $\mu$ of Eq.~\eqref{eq:mu}, the critical mass and the curvature density parameter of the background are
\begin{equation}
M_cH=\frac{2\mu_A\sqrt{1+kr_A^2}}{\Xi_A}\,Y_A,
\qquad
\Omega_k=-\frac{4kr_A^2\,\Xi_A^2}{(1+kr_A^2)^2\,Y_A^2},
\label{eq:Mc-charged}
\end{equation}
with $Y_A=(N_A-kr_A^2)/(1+kr_A^2)$ and $N_A$ from Eq.~\eqref{eq:charged-metric}. The merger sphere has $R_A/M_c=\Xi_A/[2\mu_A\sqrt{1+kr_A^2}]$. At $Q=0$ Eq.~\eqref{eq:turn} gives $2\mu_A/(1+\mu_A)^2=(1+kr_A^2)^2/3$, and Eq.~\eqref{eq:Mc-charged} reduces to Eqs.~\eqref{eq:Mc} and~\eqref{eq:Omega-merger}. At $k=0$ it gives the degenerate Reissner--Nordstr\"om--de~Sitter horizon. Equations~\eqref{eq:turn-charged} and~\eqref{eq:Mc-charged} thus give the charged curve of multiple zeros in closed parametric form, as the pair $(\Omega_k,M_cH)$ at each $Q/M$.

As in Sect.~\ref{sec:merger}, only part of this curve describes a merger. It needs $Y_A>0$ and a double zero that is a maximum of $Y-HR$. As proved analytically in \ref{app:charged-uniqueness} for every $0\leq|Q|\leq M$, the maximum of $M_cH$ along the curve is a zero of exact multiplicity three of $Y-HR$, and the merger part runs from it to the endpoint $Y_A=0$, where $M_cH\to0$. For $Q/M=0.5$ the merger curve covers $-0.177\lesssim kr_A^2<0.189$, with a maximum $M_cH\simeq0.237$ at $\Omega_k\simeq1.500$. For $Q/M=0.9$ it covers $-0.142\lesssim kr_A^2<0.135$, with a maximum $M_cH\simeq0.264$ at $\Omega_k\simeq1.631$. A nonnegative background density, $\Omega_k\leq1$, restricts the negative side to $kr_A^2\gtrsim-0.047$ and $kr_A^2\gtrsim-0.032$, respectively. At fixed $Q/M$, with $c\equiv1-Q^2/M^2\in[0,1]$,
\begin{equation}
\partial_\mu(Y-HR)=-\frac{2(1+2c\mu+c\mu^2)}{\Xi^2(1+kr^2)}-\frac{2HR(1+c\mu)}{\Xi},
\label{eq:dGdmu-charged}
\end{equation}
which is negative for $H>0$, so increasing $M$ lowers $Y-HR$ at every $r$.

Unlike the neutral case, the square root in Eq.~\eqref{eq:turn-charged} does not rationalize for $Q\neq0$, and $kr_A^2(\mu_A)$ develops a turning point near extremality ($Q/M\gtrsim0.97$). Using $\mu_A$ as the global parameter instead (\ref{app:charged-uniqueness}) shows that a unique triple zero divides the admissible curve ($Y_A>0$) into two parts. On the nonmerger segment every multiple zero has $\partial_r^2(Y-HR)\geq0$ and $\Omega_k>1$, whereas on the merger segment every double zero is a strict local maximum ($\partial_r^2(Y-HR)<0$) along which $\Omega_k$ decreases strictly from above $1$ to $-\infty$ and $M_cH$ decreases strictly to $0$.

Every background with $\Omega_k\leq1$ therefore has a unique merger sphere and a unique critical mass $M_c>0$. For a fixed background with $\Omega_k<1$ and $H>0$, combining Eq.~\eqref{eq:dGdmu-charged} with boundary bounds and a counting argument (\ref{app:charged-uniqueness}) proves analytically that under mass variation at fixed $0\leq|Q|/M\leq1$ (including $Q=M$), $Y-HR$ has exactly two simple zeros for $0<M<M_c$, one double zero at $M=M_c$, and no zeros for $M>M_c$. Thus $M<M_c$ is both necessary and sufficient for both marginal spheres to lie in the regular chart region, and four distinct zeros never occur on $Y=HR$. This result applies to the branch $Y=HR$, backgrounds with $\Omega_k<1$ (and $\Omega_k\leq1$ for the uniqueness of $M_c$), and mass variations at fixed $Q/M$. It does not cover the separate branch $Y=-HR$, which can also contain marginal spheres in the regular chart region for $k>0$ (Sect.~\ref{sec:marginal}), backgrounds with $\Omega_k\geq1$, or variations at fixed absolute charge $Q$.

The merger curve also decides whether the merger sphere satisfies the null energy condition. The radial Maxwell stress cancels in $\rho_{\rm tot}+p_{r,{\rm tot}}$, so by Eq.~\eqref{eq:kappa-merger-aniso} the surface gravity of the merger sphere is the fluid expression $\kappa_A=2\pi R_A(\rho_A+p_A)$ of Eq.~\eqref{eq:kappa-merger}, and the null energy condition holds there if and only if $\kappa_A\geq0$. At constant $H$, Eqs.~\eqref{eq:charged-density} and~\eqref{eq:charged-pressure} give
\begin{equation}
8\pi(\rho+p)=\frac{4k\,[3N(1+\mu)-1]}{a^2N\,\Xi^3}.
\label{eq:rho-plus-p-charged}
\end{equation}
On the curve of double zeros, $Y_A=0$ and $3N_A(1+\mu_A)=1$ both reduce to the same cubic,
\begin{equation}
3\left(1-\frac{Q^2}{M^2}\right)\mu_A^3+4\left(1-\frac{Q^2}{M^2}\right)\mu_A^2-\mu_A-2=0,
\label{eq:merger-end-charged}
\end{equation}
so the endpoint $M_cH\to0$ of the merger curve is exactly where the bracket in Eq.~\eqref{eq:rho-plus-p-charged} vanishes. For $|Q|<M$ the product $N(1+\mu)$ decreases with $\mu$, and the bracket is therefore positive on the whole merger curve. At constant $H$, the surface gravity of a charged merger sphere thus has the sign of $k$. For $k>0$ the fluid satisfies the null energy condition on the merger sphere, and for $k<0$ it violates it. By Sect.~\ref{sec:thermo} the same holds for the total energy--momentum tensor. At $Q=0$ Eq.~\eqref{eq:merger-end-charged} becomes $(3\mu_A-2)(1+\mu_A)^2=0$, which recovers the neutral endpoint $\mu_-=2/3$ and the neutral result.

The boundary of the smaller marginal sphere for $\ell>0$ in \ref{app:numerics} lies on this merger curve.

We now repeat the perturbative expansion of Sect.~\ref{sec:smaller} with charged $N$ and $R$. For the nonextremal case $M>|Q|$ ($\gamma>0$), the inner and outer
Reissner--Nordstr\"om horizons are located at $M(1-\gamma)$ and $M(1+\gamma)$, so
$M\gamma$ is half their separation. The neutral
case corresponds to $\gamma=1$, and the extremal limit $|Q|\to M$ corresponds to
$\gamma\to0$. We find the radius of the smaller marginal sphere as\footnote{We use the procedure that gives Eq.~\eqref{eq:Rs-neutral}. With $x=kr_A^2$, a marginal sphere has $\ell=x\mu_A^2/(1+x)$ and $\epsilon=2\mu_A\sqrt{1+x}\,Y_A/\Xi_A$, where $Y_A=(N_A-x)/(1+x)$ by Eq.~\eqref{eq:Y}, $N$ and $\Xi$ are given by Eq.~\eqref{eq:charged-metric}, and $\lambda=(Q/M)\mu$. We expand about the outer Reissner--Nordstr\"om horizon, $(x,\mu_A)=(0,1/\gamma)$, where the Jacobian of $(\ell,\epsilon)$ with respect to $(x,\mu_A)$ has determinant $-1/(1+\gamma)^2$. First order gives $x=\gamma^2\ell$ and $\mu_A=1/\gamma-(1+\gamma)[\gamma^2\ell+(1+\gamma)\epsilon]/\gamma^2$. Inserting the second order result into $R_{\rm s}=M\Xi_A/(2\mu_A\sqrt{1+x})$, which follows from Eq.~\eqref{eq:areal-charged}, gives Eq.~\eqref{eq:bh-charged}. The fourth order in $\epsilon$ at $\ell=0$ gives Eq.~\eqref{eq:bh-charged-eps4}.}
\begin{equation}
\begin{aligned}
R_{\rm s}={}&M(1+\gamma)\bigg[1
+\frac{\epsilon^{2}(1+\gamma)^{3}}{2\gamma}
-\frac{\ell\,\gamma^{2}}{2}\\
&-\frac{\ell^{2}\gamma^{3}(4+5\gamma)}{8}+\cdots\bigg].
\end{aligned}
\label{eq:bh-charged}
\end{equation}
At $\gamma=1$ Eq.~\eqref{eq:bh-charged} reduces to the neutral result,
Eq.~\eqref{eq:Rs-neutral}. The expansion is not uniform as $\gamma\to0$. At $\ell=0$ it
continues as
\begin{equation}
\begin{aligned}
\frac{R_{\rm s}}{M}={}&1+\gamma+\frac{(1+\gamma)^4}{2\gamma}\,\epsilon^2\\
&+\frac{(1+\gamma)^7(7\gamma-1)}{8\gamma^3}\,\epsilon^4+\mathcal O(\epsilon^6),
\end{aligned}
\label{eq:bh-charged-eps4}
\end{equation}
so each further power of $\epsilon^2$ brings two further powers of $1/\gamma$. Near
extremality the ratio of the term in $\epsilon^4$ to the term in $\epsilon^2$ is of order
$\epsilon^2/\gamma^2$. Besides $\epsilon\ll1$ and $|\ell|\ll1$, the expansion therefore
requires
\begin{equation}
\epsilon\ll\gamma .
\label{eq:charged-validity}
\end{equation}
This condition implies that the term proportional to $\epsilon^2$ in the brackets of
Eq.~\eqref{eq:bh-charged} is small, but it is more restrictive. At $\gamma=10^{-4}$
and $\epsilon=3\times10^{-3}$, for example, that term is only $0.045$, yet
Eq.~\eqref{eq:bh-charged} overestimates the radius by $4.2\%$, because $\epsilon/\gamma=30$.

For $\gamma\lesssim\epsilon$, which includes the extremal limit, the radius follows instead
from an expansion in $\epsilon$ at fixed $\gamma/\epsilon$. At $\ell=0$ the marginal
condition can be written as $(R-M)^2=M^2\gamma^2+H^2R^4$, and its outer root is\footnote{Two iterations of $R=M+\sqrt{M^2\gamma^2+H^2R^4}$, starting from $R=M$, give Eq.~\eqref{eq:bh-near-extremal}. The first gives $R=M(1+\sqrt{\gamma^2+\epsilon^2})$, and the second adds $2M\epsilon^2$ up to terms of order $M\epsilon^2\sqrt{\gamma^2+\epsilon^2}$.} 
\begin{equation}
\begin{aligned}
R_{\rm s}={}&M\Big[1+\sqrt{\gamma^2+\epsilon^2}+2\epsilon^2\\
&+\mathcal O\Big(\epsilon^2\sqrt{\gamma^2+\epsilon^2}\Big)\Big].
\end{aligned}
\label{eq:bh-near-extremal}
\end{equation}
Equation~\eqref{eq:bh-near-extremal} holds uniformly for $\gamma\ll1$ at $\ell=0$. At $\gamma=0$ it gives
$R_{\rm s}=M(1+\epsilon+2\epsilon^2)$, the expansion of the extremal root
$M[1-\sqrt{1-4\epsilon}\,]/(2\epsilon)$, and for $\epsilon\ll\gamma\ll1$ it reduces to
Eq.~\eqref{eq:bh-charged} at leading order in $\gamma$. For every $\gamma\leq0.2$ its relative
error is below $2\times10^{-3}$ for $\epsilon\leq0.05$ and below $1\%$ for $\epsilon\leq0.1$. In the
example above it is $10^{-7}$.
Equation~\eqref{eq:bh-near-extremal} is derived at $\ell=0$, and Table~\ref{tab:domains} lists it with that condition. For $\ell\neq0$ a comparison with numerical zeros of $Y-HR$ shows corrections of relative order $\ell\gamma^2$ and $\ell\epsilon^2$ with coefficients of order unity. The first is the term $-\ell\gamma^2/2$ of Eq.~\eqref{eq:bh-charged}. We do not derive a remainder estimate that is uniform in $\gamma/\epsilon$, so the formula is restricted to $\ell=0$.

\ref{app:numerics} compares Eq.~\eqref{eq:bh-charged} with numerical zeros of $Y-HR$ in the regular chart region for $Q/M=0$, $0.5$ and $0.99$, which also checks its coefficients independently of the perturbative calculation.

For negative curvature the smaller marginal sphere of the charged solution obeys a bound analogous to
Eq.~\eqref{eq:negative-k-existence}. The lapse is positive when $\mu<1/\gamma$,
a condition that loosens as the charge grows. For $\ell<0$ the smaller marginal sphere
lies in the regular chart region only when
\begin{equation}
\epsilon>\frac{-\ell\,\gamma^2}{(1+\gamma)\sqrt{1-\ell\,\gamma^2}}.
\label{eq:negative-k-existence-charged}
\end{equation}
For $Q=0$ Eq.~\eqref{eq:negative-k-existence-charged} reduces to Eq.~\eqref{eq:negative-k-existence}. On the lapse-zero surface of the charged solution $Y-HR=-r[2(1+\gamma)aH/\gamma+kr]/(1+kr^2)$. Since $(1+\gamma)/\gamma\geq2$, the bound again holds for every $M$ when $\Omega_k\leq64$.

Repeating the expansion of Sect.~\ref{sec:cosmo-sphere} with the charged metric
functions shows that, at fixed $M$, $H$ and $\Omega_k$, the charge shifts the cosmological marginal sphere to
\begin{equation}
R_{\rm cos}=R_{\rm cos}^{(Q=0)}
+\frac{Q^2(1-3kr_{\rm H}^2)}{2ar_{\rm H}(1+kr_{\rm H}^2)^2},
\label{eq:cosm-charge}
\end{equation}
where $R_{\rm cos}^{(Q=0)}$ is the right-hand side of Eq.~\eqref{eq:cosm-radius} and terms of
third order in $M$ and $Q$ are omitted. The expansion of Eq.~\eqref{eq:bh-charged} for the smaller marginal sphere assumes $M>|Q|$, whereas Eq.~\eqref{eq:cosm-charge} does not.

\begin{figure*}[t]
    \centering
    \includegraphics[width=0.98\textwidth]{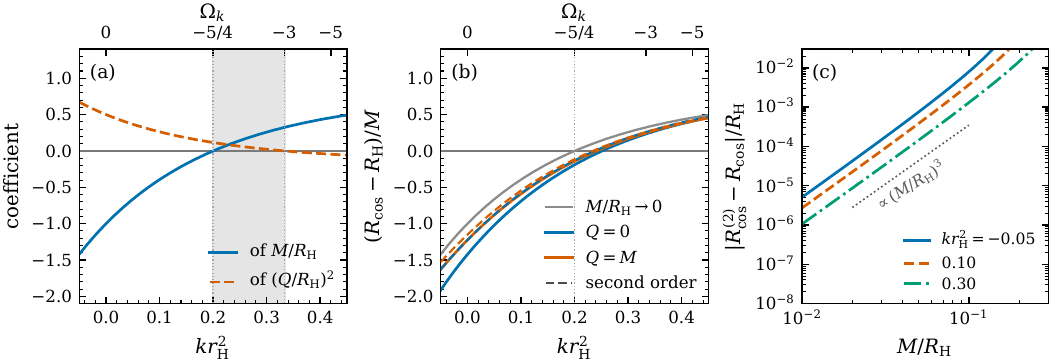}
    \caption{Curvature dependence of the cosmological marginal sphere. The top axes
    in (a) and (b) give the curvature density parameter $\Omega_k$ of the background,
    Eq.~\eqref{eq:omega-wH}. (a) The coefficients of $M/R_{\rm H}$ and
    $(Q/R_{\rm H})^2$ in $(R_{\rm cos}-R_{\rm H})/R_{\rm H}$, from
    Eqs.~\eqref{eq:cosm-radius} and \eqref{eq:cosm-charge}. In the gray band,
    $1/5<kr_{\rm H}^2<1/3$, both coefficients are positive. (b) The shift
    $(R_{\rm cos}-R_{\rm H})/M$ for $M/R_{\rm H}=0.15$, for $Q=0$ and $Q=M$. Solid
    curves are numerical zeros of $Y-HR$, dashed curves are the expressions
    to second order, and the gray curve is the limit $M/R_{\rm H}\to0$. The value $Q=M$ is chosen only to show the size of the charge correction. (c) The error of the radius to second order,
    $R_{\rm cos}^{(2)}$, the right-hand side of Eq.~\eqref{eq:cosm-radius}, for $Q=0$ against
    $M/R_{\rm H}$, for $kr_{\rm H}^2=-0.05$, $0.10$ and $0.30$. The dotted line has slope $3$.}
    \label{fig:cosmo-curvature}
\end{figure*}

Figure~\ref{fig:cosmo-curvature}(b) compares numerical zeros of $Y-HR$ with
Eqs.~\eqref{eq:cosm-radius} and \eqref{eq:cosm-charge} for $M/R_{\rm H}=0.15$.
The truncated expansion differs from the numerical radius $R_{\rm cos}$ by less
than $1\%$ for $kr_{\rm H}^2\gtrsim0.2$. At $kr_{\rm H}^2=-0.05$ the difference
is about $6\%$ for $Q=0$ and about $2\%$ for $Q=M$. The shift
$R_{\rm cos}-R_{\rm H}$ is a difference of two radii, so the relative error of
the shift is larger than the relative error of $R_{\rm cos}$. The zero of the
shift lies at $kr_{\rm H}^2\simeq0.25$ for $Q=0$ and at $kr_{\rm H}^2\simeq0.24$
for $Q=M$, and it moves to $kr_{\rm H}^2=1/5$ as
$M/R_{\rm H}\to0$.

\subsection{The enclosed charge}
\label{sec:gauss}
We determine the Gauss charge $q(r)$, which for $k\neq0$ differs from $Q$ and varies with radius, before returning to the unified first law.

For the radial electric field used here, $F_{tr}=-F_{rt}$ is the only independent nonzero component of
$F_{\alpha\beta}$. The time component of the Maxwell equation in Eq.~\eqref{eq:maxwell-system} is
\begin{equation}
\partial_r \left(-\frac{R^2F_{tr}}{NB}\right) = 4\pi \sigma BR^2,
\label{eq:maxwell-time}
\end{equation}
with the charge density \cite{Gurses:2019ilr}
\begin{equation}
4\pi \sigma = -\frac{6k\lambda}{a^2\,\Xi^3}.
\label{eq:charge-density}
\end{equation}
The quantity differentiated on the left-hand side is the electric flux through the sphere of radius $r$ divided by $4\pi$, which by Gauss's law is the charge enclosed by the sphere. We therefore define the
Gauss charge
\begin{equation}
q(t,r)\equiv-\frac{R^2F_{tr}}{NB}.
\end{equation}
The fluid is at rest in the coordinates $(t,r)$, so $J^r=0$, and the radial component of the Maxwell equation then requires the flux through each sphere of fixed $r$ to be constant in time. The Gauss charge $q$ therefore does not depend on $t$.
In terms of $q$, Eq.~\eqref{eq:maxwell-time} reads $\partial_rq=4\pi\sigma BR^2$.
Integrating this relation with the charge density of
Eq.~\eqref{eq:charge-density} gives
\begin{equation}
q(r)=\frac{Q}{(1+kr^2)^{3/2}}.
\label{eq:enclosed-charge}
\end{equation}
A sphere at $kr^2=1$, for example, encloses $Q/2^{3/2}$.
In the regular chart region, $\lambda$ has the sign of $Q$ and $\Xi>0$, so by
Eq.~\eqref{eq:charge-density} the fluid charge density $\sigma$ has the sign of
$-kQ$. The enclosed charge behaves differently in the following three curvature cases.
\begin{itemize}
\item For $k>0$ the fluid carries charge of the sign opposite to $Q$, so each fluid shell cancels part of the flux that reaches it from inside. The enclosed charge $|q(r)|$ falls to zero at the regular center $r\to\infty$, as it must, since a closed universe carries no net charge.
\item In the flat case the fluid is neutral and $q(r)=Q$.
\item For $k<0$ the fluid carries charge of the sign of $Q$, and $|q(r)|$ grows
without bound as $1+kr^2\to0$, the edge of the chart at spatial infinity. Since $q$
is the flux through a physical sphere, the growth of $|q|$ is not a coordinate artifact. The
local electric field still tends to zero at spatial infinity.
\end{itemize}
Since $q$ is constant in time at fixed $r$, the enclosed charge of a marginal sphere changes only
because the marginal sphere moves through the charged fluid.

\subsection{Surface gravity, work density and the first law}
\label{sec:charged-first-law}
The definition of the surface gravity in Sect.~\ref{sec:thermo} applies unchanged.
Here $\rho$ and $p$ are the density and pressure of the fluid alone. The Maxwell field of the Gauss charge adds $q^2/(8\pi R^4)$ to the energy density, $-q^2/(8\pi R^4)$ to the radial pressure and $+q^2/(8\pi R^4)$ to the tangential pressure. The fluid charge density $\sigma$ appears only in Maxwell's equation and in the Lorentz force on the fluid.
By the definition of the Gauss charge, the outward radial electric field measured by the fluid observers equals $q/R^2$. Its energy density
$q^2/(8\pi R^4)$ adds to the work density, which becomes
\begin{equation}
W=\frac{\rho-p}{2}+\frac{q^2}{8\pi R^4},
\end{equation}
and the Misner--Sharp energy picks up the corresponding electrostatic term,
\begin{equation}
E_{\rm MS}
=
\frac{M}{(1+kr^2)^{5/2}}
+\frac{4\pi}{3}\rho R^3
-\frac{q^2}{2R}.
\end{equation}
The first term is not the Weyl mass of the charged solution. With the electric stresses of Sect.~\ref{sec:charged-spheres}, the
first line of Eq.~\eqref{eq:weyl} gives
\begin{equation}
M_{\rm W}=\frac{M}{(1+kr^2)^{5/2}}-\frac{q^2}{R}.
\label{eq:weyl-charged}
\end{equation}
The term $-q^2/R$ is the contribution of the anisotropic electric stress to the
Weyl curvature. The electric field thus lowers the Weyl mass by $q^2/R$ but the Misner--Sharp
energy only by $q^2/(2R)$ (Table~\ref{tab:local}). This split matters for the outer condition, because Hayward's relation contains $E_{\rm MS}$ while Eq.~\eqref{eq:kappa-bound-neutral} is written with the Weyl mass.
At $k=0$ Eq.~\eqref{eq:weyl-charged} gives $\Psi_2=-M/R^3+Q^2/R^4$, the
Reissner--Nordstr\"om value. A direct evaluation of the Weyl tensor of the
metric~\eqref{eq:charged-metric} gives the same result as Eq.~\eqref{eq:weyl-charged}. The unified first law
Eq.~\eqref{eq:neutral-first-law} holds with the work density $W$ given above, and Hayward's relation
keeps the form $\kappa_A=E_{{\rm MS},A}/R_A^2-4\pi R_AW_A$. The condition
$\kappa_A>0$ then keeps the form of Eq.~\eqref{eq:kappa-bound-neutral}, with
$M(1+kr_A^2)^{-5/2}$ replaced by the Weyl mass $M_{\rm W}(r_A)$ of
Eq.~\eqref{eq:weyl-charged}. The explicit electric terms of $E_{\rm MS}$ and $W$ cancel, so the charge enters the condition only through $M_{\rm W}$.

The split of Eq.~\eqref{eq:kappa-split} carries over with one change. The electric field adds
$-q_A^2/(2R_A^3)$ to $\kappa_\Lambda$,
\begin{equation}
\kappa_\Lambda=\frac{1}{2R_A}-4\pi R_A\rho_A-\frac{q_A^2}{2R_A^3},
\label{eq:kappa-lambda-charged}
\end{equation}
which is the surface gravity that an auxiliary Reissner--Nordstr\"om--de~Sitter horizon of radius
$R_A$ and charge $q_A$ with $\Lambda=8\pi\rho_A$ would have. The term $2\pi R_A(\rho_A+p_A)$ is unchanged,
because the electric field has $\rho_{\rm EM}+p_{r,{\rm EM}}=0$. Equation~\eqref{eq:dchi-kappa}
holds with this $\kappa_\Lambda$, since the field adds $q^2/(8\pi R^4)$ to $\rho_{\rm tot}$. The
necessary condition Eq.~\eqref{eq:charged-merger} for a charged coincidence is therefore again $\kappa_\Lambda=0$.

With the fluid density and pressure of Eqs.~\eqref{eq:charged-density} and \eqref{eq:charged-pressure}, the combination $\mathcal P\equiv(p-\rho)/2$, which is the negative of the fluid contribution from $W$, is
\begin{equation}
8\pi\mathcal P=-3H^2-\frac{\dot H}{N}
-\frac{2k}{a^2\,\Xi^3}\left(3+3\mu+\frac{1}{N}\right).
\label{eq:P-fluid}
\end{equation}
Reference~\cite{Abdusattar:2022bpg} denotes this quantity by $P$. We use a calligraphic letter as a
reminder that $\mathcal P$ is neither the material pressure $p$ nor the pressure
$P=-\Lambda/(8\pi)$ of extended black hole thermodynamics, in which the cosmological constant
$\Lambda$ is varied \cite{Kastor:2009wy,Kubiznak:2016qmn}.
The pressure keeps the $1/N$ structure of the neutral case. For $k\neq0$ and $H>0$ the
lapse-zero surface of the charged solution is therefore singular as well (\ref{app:lapse}). Equations~\eqref{eq:charged-density} and \eqref{eq:charged-pressure} also give the null energy condition of the charged fluid, $\dot H\leq2k[3N(1+\mu)-1]/(a^2\Xi^3)$, which reduces to the condition of Sect.~\ref{sec:thermo} at $Q=0$. At constant $H$ it reads $k[3N(1+\mu)-1]\geq0$. The bracket $3N(1+\mu)-1$ equals $2-3\mu$ at $Q=0$, and the charge moves its zero from $\mu=2/3$ to larger $\mu$, to $\mu\simeq0.83$ at $Q/M=0.6$.

The unified first law has no charge term. For $k\neq0$ the enclosed charge
nevertheless changes along the trapping horizon (Sect.~\ref{sec:gauss}), and the electromagnetic work can be rewritten as a
charge term. On the trapping horizon,
\begin{equation}
\frac{q_A^2}{8\pi R_A^4}\,\dd V
=\frac{q_A^2}{2R_A^2}\,\dd R_A
=-\dd\left(\frac{q_A^2}{2R_A}\right)
+\frac{q_A}{R_A}\,\dd q_A .
\end{equation}
Absorbing the total differential into the left-hand side of the first law gives
\begin{equation}
\dd\left(E_{\rm MS}+\frac{q_A^2}{2R_A}\right)
= T\,\dd S+\frac{\rho-p}{2}\,\dd V+\frac{q_A}{R_A}\,\dd q_A .
\label{eq:corr-first-law}
\end{equation}
Equation~\eqref{eq:corr-first-law} is equivalent to the unified first law. The terms $q_A^2/(2R_A)$ and $(q_A/R_A)\,\dd q_A$ together replace the single field term $q_A^2/(8\pi R_A^4)\,\dd V$.
Here $T\,\dd S$ is the signed area term of Sect.~\ref{sec:thermo}. The fluid work term equals $-\mathcal P\,\dd V$ in terms of the quantity $\mathcal P$ of Eq.~\eqref{eq:P-fluid}. The decomposition in Eq.~\eqref{eq:corr-first-law} is not unique, because the differential of any function of $q_A$ alone can be moved from the charge term into the total differential on the left-hand side. We choose the one in which the coefficient of
$\dd q_A$ is $q_A/R_A$, and we call this coefficient the Coulomb work coefficient. For $k=0$ it equals the Reissner--Nordstr\"om potential $Q/R_A$. For $k\neq0$ it is
not a potential. The potential $\mathcal A_t$ of
\ref{app:cavity-wall} has magnitude $(1+kr_A^2)q_A/R_A$ on the
marginal sphere and depends on the gauge. Along the trapping horizon $Q$ and $k$
are fixed, and Eq.~\eqref{eq:enclosed-charge} gives
\begin{equation}
\dd q_A
=
-\frac{3kQr_A}{(1+kr_A^2)^{5/2}}\,\dd r_A .
\label{eq:dqA}
\end{equation}

\subsection{Geometric $T$--$R$--$\mathcal P$ identity}
\label{sec:pv}
The quantities $T$, $R_A$, $q_A$ and $\mathcal P$ of Eq.~\eqref{eq:P-fluid}, all evaluated on a marginal sphere, obey an algebraic relation that follows from Hayward's unified first law \cite{Hayward:1997jp}. The relation is a geometric identity, not an equilibrium equation of state.
With $E_{{\rm MS},A}=R_A/2$, $T=\kappa_A/(2\pi)$ and the Coulomb form of the electromagnetic work density, Hayward's relation of
Sect.~\ref{sec:charged-first-law} gives
\begin{equation}
\mathcal P=\frac{T}{2R_A}-\frac{1}{8\pi R_A^2}+\frac{q_A^2}{8\pi R_A^4}.
\label{eq:eos}
\end{equation}
These inputs are not specific to the Vaidya--Shah metric. Equation~\eqref{eq:eos} therefore holds, with the signed $T$ of Sect.~\ref{sec:thermo},
on every marginal sphere of any spherically symmetric Einstein--Maxwell solution with a perfect fluid and a radial Coulomb field. It contains the same information as
the split of Eqs.~\eqref{eq:kappa-split} and~\eqref{eq:kappa-lambda-charged}, written in the
variables $T$, $R_A$, $q_A$ and $\mathcal P$.

When derivatives of Eq.~\eqref{eq:eos} are needed, we compare Vaidya--Shah solutions that are nearby in the parameter space $(M,Q,H,\dot H)$, at the same cosmological time with $k$ and $a$ fixed. The
parameters $M$, $Q$ and $H$ determine $R_A$ and $q_A$, while $\dot H$ changes $T$
through Eq.~\eqref{eq:kappa-charged-compact} of \ref{app:kappa}. Thus $T$, $R_A$ and $q_A$ can be
varied independently away from exceptional points such as a merger. For
$k\neq0$, Eq.~\eqref{eq:enclosed-charge} shows that keeping $q_A$ fixed as
$r_A$ changes generally requires $Q$ to change between the compared solutions.

At $q_A=0$ Eq.~\eqref{eq:eos} is the relation that Ref.~\cite{Abdusattar:2022bpg} found
for flat McVittie. With the length $2R_A$ in the role of the specific volume, Eq.~\eqref{eq:eos} has the same algebraic form as the equation of state of a charged black hole in anti-de~Sitter space
\cite{Kubiznak:2012wp}. In the anti-de~Sitter case the pressure is set by the negative cosmological
constant and the charge is a constant, whereas in Eq.~\eqref{eq:eos} $\mathcal P$ is a fluid quantity and $q_A$ changes with the position of the sphere. The common algebraic form
comes from the $R_A^{-4}$ electromagnetic work density. As in the
anti-de~Sitter case, a curve of fixed $T$ and $q_A$ has a horizontal inflection at
$R_A=\sqrt6\,|q_A|$, where $\mathcal P=1/(96\pi q_A^2)$ is positive.

For a perfect fluid, $\mathcal P>0$ means $p>\rho$ and violates the dominant energy
condition $|p|\leq\rho$. A fluid that satisfies the dominant energy condition therefore cannot
reach the inflection point. The same restriction applies to the
Hawking--Page-like transition of flat McVittie, which needs positive
$\mathcal P$, as noted in Ref.~\cite{Abdusattar:2022bpg}.

\subsection{Size of the curvature effects}
\label{sec:regimes}
Three regimes of the dynamical results must be distinguished, and Table~\ref{tab:domains} collects the conditions. The first is the region in which the solution is defined and expanding, $1+kr^2>0$, $N>0$ and $H>0$. The second is the region in which the source satisfies the energy conditions. Nonnegative density requires $\Omega_k\leq1$. The source is in any case the perfect fluid of Eq.~\eqref{eq:rho-p} and nothing else. Its curvature part has a pressure to density ratio of $-1/[3(1-\mu)]$ at constant $H$ (Sect.~\ref{sec:const-H}), and we do not propose it as a model of matter. The third is the range allowed by observations. Planck 2018 CMB, lensing and BAO data give $\Omega_k=0.0007\pm0.0019$ at 68\% confidence in nonflat $\Lambda$CDM \cite{Planck:2018vyg}, and the bound depends on the cosmological model and on the data sets combined \cite{eBOSS:2020yzd,DESI:2025zgx}. Models in which the spatial curvature changes with time, even in sign, have been constructed as well \cite{Stichel:2018faz,Gurses:2020ndy,Sanchez2022ACO}.

The results of Sects.~\ref{sec:geometry}--\ref{sec:charged} fall into three groups.
\begin{itemize}
\item Results that hold for any $\Omega_k$, including the observed range: the split of $\kappa_A$, the coincidence condition $\kappa_\Lambda=0$ and the degeneracy criterion, the past character of the marginal spheres, the closed parametric form of $M_c$ (unique for $\Omega_k\leq1$ and $0\leq|Q|\leq M$) and the $T$--$R$--$\mathcal P$ identity.
\item Effects whose sign is set by $k$ at any $|\Omega_k|$ but whose size is small at the observed value: the motion of the spheres at constant $H$, the outer or inner character near a merger, and the null energy condition. At constant $H$ it fails on the merger sphere for $k<0$, with or without charge, on the smaller marginal sphere for $k>0$ and small $MH$, and on the cosmological marginal sphere for $k<0$ (Sects.~\ref{sec:thermo} and~\ref{sec:charged-spheres}).
\item Effects that need $|\Omega_k|$ of order one or larger: the noncommuting limits of Sect.~\ref{sec:thermo}, which need $|\Omega_k|\gg1$ and a fluid that violates the null energy condition on the sphere, and the reversal of the shift of $R_{\rm cos}$, which needs $\Omega_k<-5/4$ and satisfies it.
\end{itemize}
The last two groups describe the McVittie geometry and are not predictions for a cosmological system. In the neutral solution a merger at $|\Omega_k|\leq1$ needs $0.18\lesssim MH\lesssim0.21$, a central mass comparable to the Hubble scale. Much smaller critical masses require positive curvature with $|\Omega_k|\gg1$, since $M_cH\to0$ as $kr_A^2\to1/5$, where $\Omega_k\to-\infty$. At $kr_A^2=0.199$, for example, $M_cH\simeq0.002$ and $\Omega_k\simeq-2.5\times10^5$. In the third regime, for the representative value $|\Omega_k|=10^{-3}$, the curvature
corrections are small. The critical value $M_cH$ changes by $7\times10^{-5}$ of its flat
value. For $\epsilon\leq0.1$ the radius of the smaller marginal sphere changes by less than
$10^{-7}$, its surface gravity by about $10^{-5}$, and its rate of motion at constant $H$ is
below $2\times10^{-7}$ of $HR_{\rm s}$. On the cosmological marginal sphere the coefficient of $M$ in
$R_{\rm cos}$ changes by about $2\times10^{-3}$ and the Gauss charge by about $4\times10^{-4}$. For $H_0=70$~km\,s$^{-1}$\,Mpc$^{-1}$, $\epsilon=MH$ is $4.6\times10^{-17}$ for Sgr~A$^\ast$ and $1.1\times10^{-13}$ for a black hole of $10^{10}$ solar masses. Placing the whole mass of the Virgo cluster at the center gives the upper value $1.3\times10^{-8}$ (Table~1 of Ref.~\cite{Gregoris:2026}). For the neutral solution at constant $H$, the leading fractional curvature corrections to $R_{\rm s}$ and $\kappa_A$ have magnitudes $|\Omega_k|\epsilon^2/32$ and $|\Omega_k|\epsilon/64$, respectively. Taking $|\Omega_k|=10^{-3}$ gives corrections below $10^{-12}$ for the masses quoted above. The values of $|\Omega_k|$ of order unity or larger in
Figs.~\ref{fig:schematic}, \ref{fig:critical-mass}, \ref{fig:cosmo-curvature}
and~\ref{fig:accuracy} are chosen to make the curvature dependence of the McVittie geometry visible.
\begin{table*}[p]
\caption{Conditions on the parameters. The upper part concerns the evolving geometry of Sects.~\ref{sec:geometry}--\ref{sec:charged} in the regular chart region $N>0$ with $H>0$, and the lower part the cavity ensemble of Sect.~\ref{sec:cavity}, with $k=0$, $\dot H=0$ and $\Lambda=3H^2$. Rows whose second column begins with ``Range'' give where an expansion applies, and the last row of the upper part is an observational value. Every other condition is necessary and sufficient for the property stated first. Symbols not in Table~\ref{tab:symbols} are $\gamma=\sqrt{1-Q^2/M^2}$, $\Xi=(1+\mu)^2-\lambda^2$, $N$ of Eq.~\eqref{eq:charged-metric} and $D=1-\eta(1+X+X^2)$.}
\label{tab:domains}
\renewcommand{\arraystretch}{1.05}
\begin{tabular}{@{}>{\raggedright\arraybackslash}p{0.26\linewidth}>{\raggedright\arraybackslash}p{0.50\linewidth}>{\raggedright\arraybackslash}p{0.18\linewidth}@{}}
\toprule
Condition & Property or role & Introduced in\\
\midrule
$\Omega_k\leq1$ &
Nonnegative density of the FLRW background, and for $M\geq|Q|$ also of the fluid at every radius. For $|Q|>M$ the fluid density can be negative. The condition restricts only $k<0$. &
Sects.~\ref{sec:metric} and~\ref{sec:charged}\\
$\dot H\leq2k\,[3N(1+\mu)-1]/(a^2\Xi^3)$ &
Null energy condition $\rho+p\geq0$ of the fluid at the given point of the regular chart region. For $Q=0$ the bracket is $2-3\mu$ and $\Xi^3=(1+\mu)^6$, and at constant $H$ the condition reads $k(2-3\mu)\geq0$. &
Sects.~\ref{sec:thermo} and~\ref{sec:charged-first-law}\\
$\mathcal P\leq0$ together with the row above &
Dominant energy condition $|p|\leq\rho$ of the fluid at the given point. The inflection point of the $T$--$R$--$\mathcal P$ identity lies outside this range. &
Sect.~\ref{sec:pv}\\
$M<M_c$, for $\Omega_k<1$ and $|Q|\leq M$ (at fixed $Q/M$) &
The smaller and the cosmological marginal sphere both lie in the regular chart region on the branch $Y=HR$, and four distinct zeros never occur.
They merge at $M=M_c$, for $Q=0$ at a position in $-0.052\lesssim kr_A^2<1/5$. Across $0\leq|Q|\leq M$, Eqs.~\eqref{eq:turn-charged} and~\eqref{eq:Mc-charged} fix the unique merger for $\Omega_k\leq1$, and $M<M_c$ is necessary and sufficient for $\Omega_k<1$. &
Sects.~\ref{sec:merger}, \ref{sec:charged-spheres} and \ref{app:charged-uniqueness}\\
Eq.~\eqref{eq:negative-k-existence} for $Q=0$, Eq.~\eqref{eq:negative-k-existence-charged}
for $M>|Q|$ &
For $k<0$, $Y-HR$ is negative on the lapse-zero surface. The smaller marginal sphere
needs this in order to lie in the regular chart region. Both conditions hold for every $M$
when $\Omega_k\leq64$. &
Sects.~\ref{sec:smaller} and~\ref{sec:charged-spheres}\\
$\epsilon\ll1$ and $|\ell|\ll1$. With charge also $M>|Q|$ and
$\epsilon\ll\gamma$, Eq.~\eqref{eq:charged-validity}. &
Range of the expansions of $R_{\rm s}$, Eqs.~\eqref{eq:Rs-neutral}
and~\eqref{eq:bh-charged}. &
Sects.~\ref{sec:smaller} and~\ref{sec:charged-spheres}\\
$\ell=0$, $\gamma\ll1$ and $\epsilon\ll1$ &
Range of the near-extremal form of $R_{\rm s}$, Eq.~\eqref{eq:bh-near-extremal}, derived at $\ell=0$, for any ratio $\epsilon/\gamma$. &
Sect.~\ref{sec:charged-spheres}\\
$M\ll R_{\rm H}$ and $|Q|\ll R_{\rm H}$ &
Range of the expansions of $R_{\rm cos}$ about the FLRW marginal sphere,
Eqs.~\eqref{eq:cosm-radius} and~\eqref{eq:cosm-charge}. &
Sects.~\ref{sec:cosmo-sphere} and~\ref{sec:charged-spheres}\\
$\Omega_k=0.0007\pm0.0019$ &
Observational value for the curvature of the background in nonflat $\Lambda$CDM, at 68\% confidence \cite{Planck:2018vyg}. The curvature corrections are then small. &
Sect.~\ref{sec:regimes}\\
\midrule
$0<\eta<1$ &
$\Lambda>0$, and the wall lies inside the horizon of empty de~Sitter space. &
Sect.~\ref{sec:exact-crossing}\\
$0<X<1$ &
The wall lies outside the black hole horizon. &
Sect.~\ref{sec:exact-crossing}\\
$D>0$, for $0<X<1$ and $\Phi_\rmB^2\geq0$ &
The wall lies in the static region, $\chi_\rmB>0$. &
Eq.~\eqref{eq:dS-chi} and Sect.~\ref{sec:exact-crossing} (from $\chi_\rmB=(1-X)[D-Q^2/(R_\rmB^2X)]$)\\
$\Phi_\rmB^2\geq0$ &
The wall potential and the charge are real. &
Eqs.~\eqref{eq:dS-charge} and~\eqref{eq:exact-Phi}\\
$\kappa_A>0$, that is $Q^2<R_A^2(1-3H^2R_A^2)$ &
$R_A$ is the radius of the black hole horizon, and $T_\rmB>0$. At a crossing with
$\eta>0$ the condition holds automatically. &
Eqs.~\eqref{eq:dS-TB} and~\eqref{eq:exact-T}\\
Eq.~\eqref{eq:exact-window} for $\eta<1/3$, $0<|\Phi_\rmB|<\sqrt{3/2}$ for $\eta=1/3$, and $|\Phi_\rmB|<1/\sqrt{1-\eta}$ for
$\eta>1/3$ &
A crossing exists at the wall potential $\Phi_\rmB$. &
Sect.~\ref{sec:exact-crossing}\\
$\eta\ll1$ and Eq.~\eqref{eq:PhiB-expansion-bound-abs} &
Range of the formulas at first order for the first root. &
Sect.~\ref{sec:small-lambda}\\
\botrule
\end{tabular}
\end{table*}
\section{Equilibrium thermodynamics in a finite cavity}
\label{sec:cavity}

We consider the grand canonical ensemble of a Reissner--Nordstr\"om--de~Sitter black hole in a finite cavity. The wall lies between the black hole and cosmological horizons, where the static Killing vector is timelike. At a nondegenerate black hole horizon, regularity of the Euclidean section fixes the period of Euclidean time to $2\pi/\kappa_A$ \cite{Gibbons:1977mu,Gibbons:1976ue}. Since the past and future horizon branches have the same area and surface gravity, the equilibrium construction is independent of which branch the expanding chart contains.

We impose the parameter restrictions of the static black hole rather than those of the evolving charged solution. For $H=0$, we recover the Reissner--Nordstr\"om cavity of Sect.~\ref{sec:lambda0-cavity}. We use this ensemble as the equilibrium reference in Sect.~\ref{sec:bridge}.

The ensemble is that of York \cite{York:1986it} and of Braden, Brown, Whiting and York, who constructed the charged grand canonical cavity \cite{Braden:1990hw}, with the reduced action of Fernandes and Lemos \cite{Fernandes:2023byx}. Charged de~Sitter cavities were studied by Carlip and Vaidya \cite{Carlip:2003ne}, by Simovic and Mann \cite{Simovic:2018tdy,Simovic:2019zgb} and by Wang and Huang \cite{Wang:2002nq}, the neutral de~Sitter cavity at fixed $\Lambda>0$ by Lemos and Zaslavskii \cite{Lemos:2024sjs}, and related cavities in Refs.~\cite{Peca:1998cs,Fernandes:2025vzb,ElMoumni:2022wjk,Kong:2025wms,Abdusattar:2022bpg}. Sections~\ref{sec:cavity-data} and~\ref{sec:boundary-law} state the wall data, the grand potential and the stability criterion of these works in our notation for completeness. Section~\ref{sec:lambda0-cavity} recalls the known $\Lambda=0$ ensemble. The new results begin in Sect.~\ref{sec:exact-crossing}.

We use the term \emph{crossing} for a choice of wall data at which the black hole and the reference space, hot flat space for $\Lambda=0$ and empty de~Sitter space for $\Lambda>0$, have equal grand potential. A crossing compares these two configurations only, not every configuration that could fill the cavity, such as a charged shell \cite{Fernandes:2023byx}, so it is not a phase diagram and does not decide which configuration dominates.

\subsection{Wall data and the crossing condition}
\label{sec:cavity-data}
In the Reissner--Nordstr\"om--de~Sitter geometry the fluid
is a cosmological constant $\Lambda=3H^2$, with $\rho=-p=\Lambda/(8\pi)$, which we hold fixed and give no thermodynamic variation, as in
Refs.~\cite{Wang:2002nq,Lemos:2024sjs}. In static coordinates the metric function is
\begin{equation}
f(R)=1-\frac{2M}{R}+\frac{Q^2}{R^2}-H^2R^2,
\end{equation}
and $\chi=f(R)$. The radii $R_{\rm s}$ and $R_{\rm cos}$ of the smaller and cosmological marginal spheres are now
the radii of the black hole horizon and of the cosmological horizon, the zeros of $f$ that bound the static
region $f>0$. In the cavity construction a subscript $A$ refers to the black hole horizon, so that $R_A=R_{\rm s}$ and $\kappa_A=\frac12\,\dd f/\dd R$ at $R=R_A$.

The cavity wall sits at areal radius $R_\rmB$ in the static region, so that
$\chi_\rmB\equiv f(R_\rmB)>0$, and a subscript $\rmB$ marks a quantity defined on it. The ensemble fixes the wall temperature $T_\rmB$ and the electric wall potential
$\Phi_\rmB$.\footnote{From here on, ``potential'' alone means the electric potential, namely $\Phi_\rmB$ or the electrostatic potential ($\mathcal A_t$, or $\mathcal A_\tau$ in \ref{app:action}) from which it is computed. The thermodynamic potential of the ensemble is always called the grand potential $\Omega_\rmB$. } Together with the horizon entropy $S$ and the Brown--York energy $E_\rmB$ they are \cite{Tolman:1930ona,Tolman:1930zza,Braden:1990hw,Brown:1992br,Simovic:2018tdy}
\begin{equation}
\begin{gathered}
T_\rmB =\frac{\kappa_A}{2\pi\sqrt{\chi_\rmB}},
\qquad
S=\pi R_A^2,\\
\Phi_\rmB=\frac{Q}{\sqrt{\chi_\rmB}}\left(\frac{1}{R_A}-\frac{1}{R_\rmB}\right),\\
E_\rmB=R_\rmB\left(\sqrt{1-H^2R_\rmB^2}-\sqrt{\chi_\rmB}\right).
\end{gathered}
\label{eq:RNdS-cavity-data}
\end{equation}
The wall temperature is the equilibrium temperature of the static geometry, redshifted by the Tolman factor, and is positive, unlike the signed quantity $T$ of Sect.~\ref{sec:thermo}. The wall potential $\Phi_\rmB$ is the electric potential difference between the horizon and the wall, with the sign convention of Ref.~\cite{Braden:1990hw}. The energy is the Brown--York quasilocal energy with empty de~Sitter space as the reference. Since $k=0$ the charge enclosed by the wall is $Q$.

The grand potential at fixed wall temperature and wall potential is\footnote{The grand potential $\Omega_\rmB$ should not be confused with the curvature density parameter $\Omega_k$.}
\begin{equation}
\Omega_\rmB=E_\rmB-T_\rmB S-\Phi_\rmB Q.
\label{eq:OmegaB}
\end{equation}
Its form follows from the boundary conditions of the ensemble. The Euclidean action of the black hole, measured from
empty de~Sitter space with the temperature and the electric potential held fixed on the wall, is $\Omega_\rmB/T_\rmB$ (\ref{app:action}), so the energy in $\Omega_\rmB$ is $E_\rmB$ and not the
mass parameter $M$. Reference~\cite{Simovic:2019zgb} builds a free energy of Gibbs type on $M$ in place of $E_\rmB$, as in extended thermodynamics, and Ref.~\cite{Simovic:2018tdy} uses the Helmholtz free energy $E_\rmB-T_\rmB S$ at fixed charge, which agrees with $\Omega_\rmB$ only for $Q=0$. Their crossings with the reference space therefore differ from ours.

The empty de~Sitter reference space has the same cavity wall and the same wall potential as the black hole, which it satisfies with a constant electric potential and no electric field. It has no horizon inside the wall and, since the solution with $M=0$ and $Q\neq0$ is singular (Sect.~\ref{sec:charged}), it carries no charge, so its grand potential is zero for every $\Phi_\rmB$. This is the standard neutral reference of cavity calculations
\cite{Carlip:2003ne,Simovic:2019zgb,Fernandes:2023byx}. We write $\Delta\Omega_\rmB$ for the grand potential
difference between the black hole and the reference space, so a crossing satisfies
\begin{equation}
\Delta\Omega_\rmB=\Omega_\rmB=0.
\label{eq:trans}
\end{equation}
At $\Phi_\rmB=0$ Eq.~\eqref{eq:trans} is the condition of vanishing free energy of
Ref.~\cite{Simovic:2018tdy} and the equal action condition of
Ref.~\cite{Lemos:2024sjs}. The latter measures the energy from flat space and
subtracts the free energy of hot de~Sitter space, which gives the same difference $\Delta\Omega_\rmB$.

\subsection{A boundary first law and thermodynamic stability}
\label{sec:boundary-law}
Here $\delta$ denotes a change from one solution to another that is nearby in the parameter space $(M,Q)$ (Table~\ref{tab:symbols}). Varying Eqs.~\eqref{eq:RNdS-cavity-data} at fixed
$R_\rmB$ and fixed $H$, with $\delta M=\kappa_AR_A\,\delta R_A+(Q/R_A)\,\delta Q$ from the horizon condition $f(R_A)=0$, gives the boundary first law of Refs.~\cite{York:1986it,Braden:1990hw},
\begin{equation}
\delta E_\rmB=T_\rmB\,\delta S+\Phi_\rmB\,\delta Q.
\label{eq:boundary-first-law}
\end{equation}
It holds whenever the cavity wall lies between the black hole and
cosmological horizons, and it fixes the sign and normalization of $\Phi_\rmB$. With Eq.~\eqref{eq:OmegaB} it gives
\begin{equation}
\delta\Omega_\rmB
=
-S\,\delta T_\rmB-Q\,\delta\Phi_\rmB.
\label{eq:cavity-differential}
\end{equation}
Along a crossing at fixed $R_\rmB$ and $H$ the grand potential stays zero, so the crossing temperature $T_{\rm cross}(\Phi_\rmB)$ obeys a relation of Clapeyron type, $\dd T_{\rm cross}/\dd\Phi_\rmB=-Q/S$, which at $\Lambda=0$ is the charged cavity relation of Ref.~\cite{Braden:1990hw}.

The boundary first law also gives the local thermodynamic stability criterion. In
the method of the reduced action of Refs.~\cite{York:1986it,Braden:1990hw,Fernandes:2023byx}, which we use with $E_\rmB$ measured from empty de~Sitter space,
$R_A$ and $Q$ vary while $R_\rmB$, $T_\rmB$, $\Phi_\rmB$ and $\Lambda$ are
fixed, and the gravitational constraints eliminate $M$ through $f(R_A)=0$. The reduced Euclidean action is then
\begin{equation}
I=\frac{E_\rmB-\Phi_\rmB Q}{T_\rmB}-S ,
\label{eq:reduced-action}
\end{equation}
derived in \ref{app:action}, which also gives its sources. Here $T_\rmB$ and $\Phi_\rmB$ are the prescribed wall data, while $E_\rmB$, $S$ and $Q$ depend on the variables $R_A$ and $Q$. By Eq.~\eqref{eq:boundary-first-law}, $I$ is stationary at the black holes whose $T_\rmB$ and $\Phi_\rmB$ in Eqs.~\eqref{eq:RNdS-cavity-data} take the prescribed values, and its Hessian there in the variables $(S,Q)$ is the Hessian of $E_\rmB(S,Q)$ divided by $T_\rmB$. The Maxwell relation that follows from Eq.~\eqref{eq:boundary-first-law} turns the determinant into a product of two derivatives, so the stationary point of $I$ is a
local minimum when
\begin{equation}
\left(\frac{\partial\Phi_\rmB}{\partial Q}\right)_{S}>0,
\qquad
\left(\frac{\partial T_\rmB}{\partial S}\right)_{\Phi_\rmB}>0 .
\label{eq:stability}
\end{equation}
The second inequality is the positivity of the heat capacity at fixed wall potential $\Phi_\rmB$.
At $\Lambda=0$ Eq.~\eqref{eq:stability} is the criterion discussed in Ref.~\cite{Fernandes:2023byx}.

\subsection{The charged cavity without a cosmological constant}
\label{sec:lambda0-cavity}
At $H=0$, and hence $\Lambda=0$, the ensemble is the known charged cavity of
Ref.~\cite{Braden:1990hw}, the four-dimensional case of Ref.~\cite{Fernandes:2023byx}. The
smaller marginal sphere is the Reissner--Nordstr\"om horizon and the reference is flat space. We recall its results because the case $\Lambda>0$ builds on them. They introduce the two black hole branches and the crossing value $X_0$, and they are the limit $\Lambda\to0$ of Sect.~\ref{sec:exact-crossing}. Eliminating the charge at fixed
$\Phi_\rmB$ through
\begin{equation}
y\equiv(1-\Phi_\rmB^2)\frac{R_A}{R_\rmB},
\qquad
0<y<1-\Phi_\rmB^2,
\label{eq:y-def}
\end{equation}
the wall temperature and the grand potential difference are
\begin{equation}
T_\rmB R_\rmB
=\frac{(1-\Phi_\rmB^2)^2}{4\pi y\sqrt{1-y}},
\qquad
\frac{\Delta\Omega_\rmB}{R_\rmB}
=1-\frac{1-\tfrac34 y}{\sqrt{1-y}}.
\label{eq:parametric}
\end{equation}
The wall temperature has a
minimum at $y=2/3$, which lies in the
range of Eq.~\eqref{eq:y-def} only for $|\Phi_\rmB|<1/\sqrt3$. For $\Phi_\rmB=0$, $T_\rmB$ diverges as $y\to1^-$ ($R_A\to R_\rmB$), so two black hole solutions exist at every temperature above the minimum, a small black hole with $y<2/3$ and a large black hole with $y>2/3$. For $0<|\Phi_\rmB|<1/\sqrt3$, however, $y$ stops at $1-\Phi_\rmB^2<1$ as $R_A\to R_\rmB$, so the large black hole branch attains only the bounded interval $(T_{\min},T_1)$, with upper bound $T_1 R_\rmB=(1-\Phi_\rmB^2)/(4\pi|\Phi_\rmB|)$, while only the small black hole branch ($y<2/3$) extends to arbitrarily high wall temperatures. The large black hole satisfies both inequalities of Eq.~\eqref{eq:stability} and is locally stable in the reduced grand canonical ensemble \cite{Braden:1990hw}.
The crossing occurs for the large black hole, at $y=8/9$, so
\begin{align}
X_0\equiv\frac{R_A}{R_\rmB}
&=\frac{8}{9(1-\Phi_\rmB^2)},
\label{eq:flat-X0}\\
T_{\rm cross}
&=\frac{27(1-\Phi_\rmB^2)^2}{32\pi R_\rmB}.
\label{eq:flat-transition}
\end{align}
The condition $X_0<1$ gives $|\Phi_\rmB|<1/3$. For $0<|\Phi_\rmB|<1/3$, the large black hole therefore has $\Delta\Omega_\rmB<0$ only in the bounded window $T_{\rm cross}<T_\rmB<T_1$. For $T_\rmB\geq T_1$ only the small black hole ($\Delta\Omega_\rmB>0$) realizes the wall temperature, so hot flat space again has the lower grand potential between the two compared configurations.

\subsection{Analytic solution of the crossing condition}
\label{sec:exact-crossing}
For $\Lambda>0$, with $H$ still constant, we define
\begin{equation}
X\equiv\frac{R_A}{R_\rmB},
\qquad
\eta\equiv H^2R_\rmB^2=\frac{\Lambda R_\rmB^2}{3}.
\label{eq:X-eta}
\end{equation}
The cavity wall lies outside the black hole horizon, so $0<X<1$, and the cavity wall lies in the static
region, so $\chi_\rmB>0$. Empty de~Sitter space fills the cavity only if the wall lies inside
the de~Sitter horizon, so $\eta<1$. Table~\ref{tab:domains} collects these conditions, the
further ones derived below, and the conditions of
Sects.~\ref{sec:geometry}--\ref{sec:charged}.

The horizon condition $f(R_A)=0$ eliminates $M$,
\begin{equation}
\frac{2M}{R_\rmB}
=
X+\frac{Q^2}{R_\rmB^2X}-\eta X^3.
\label{eq:dS-mass}
\end{equation}
We write $D\equiv1-\eta(1+X+X^2)$. Using Eq.~\eqref{eq:dS-mass} together with
the wall potential in Eq.~\eqref{eq:RNdS-cavity-data} gives
\begin{equation}
\frac{Q^2}{R_\rmB^2}
=
\frac{\Phi_\rmB^2X^2D}
{1-(1-\Phi_\rmB^2)X},
\label{eq:dS-charge}
\end{equation}
and
\begin{equation}
\chi_\rmB
=
\frac{(1-X)^2D}
{1-(1-\Phi_\rmB^2)X}.
\label{eq:dS-chi}
\end{equation}
The wall must be in the static region, $R_{\rm s}<R_\rmB<R_{\rm cos}$, where $\chi_\rmB>0$. Eliminating $M$ with Eq.~\eqref{eq:dS-mass} gives $\chi_\rmB=(1-X)[D-Q^2/(R_\rmB^2X)]$. Since $0<X<1$, the condition $\chi_\rmB>0$ is $D>Q^2/(R_\rmB^2X)$, and hence $D>0$. The common denominator of Eqs.~\eqref{eq:dS-charge} and~\eqref{eq:dS-chi}, $1-X+\Phi_\rmB^2X$, is positive for $0<X<1$. The right-hand side of Eq.~\eqref{eq:dS-charge} is therefore nonnegative and vanishes only for $\Phi_\rmB=0$. Conversely, wall data with $0<X<1$, $D>0$ and real $\Phi_\rmB$ give $Q^2\geq0$ and $\chi_\rmB>0$.

The surface gravity and the wall temperature are
\begin{equation}
\begin{aligned}
\kappa_A R_\rmB
&=\frac{1-Q^2/(R_\rmB^2X^2)-3\eta X^2}{2X},\\
T_\rmB R_\rmB&=\frac{\kappa_A R_\rmB}{2\pi\sqrt{\chi_\rmB}}.
\end{aligned}
\label{eq:dS-TB}
\end{equation}
The crossing condition~\eqref{eq:trans}, divided by $R_\rmB$, is
\begin{equation}
\sqrt{1-\eta}-\sqrt{\chi_\rmB}
=
\pi X^2T_\rmB R_\rmB
+\frac{Q^2(1-X)}{R_\rmB^2X\sqrt{\chi_\rmB}}.
\label{eq:crossing-X}
\end{equation}
The left-hand side is $E_\rmB/R_\rmB$. The terms on the right-hand side are
$T_\rmB S/R_\rmB$ and $\Phi_\rmB Q/R_\rmB$, respectively.

\subsubsection{Factorization of the grand potential}
The crossing condition can be solved exactly. At fixed $X$ and $\eta$,
Eq.~\eqref{eq:dS-chi} makes $C\equiv\sqrt{\chi_\rmB}/(1-X)$ a decreasing
function of $\Phi_\rmB^2$, so $C$ can replace $\Phi_\rmB$ as the unknown. The
left-hand side of Eq.~\eqref{eq:crossing-X} minus the right-hand side is
$\Omega_\rmB/R_\rmB$. In terms of $C$ the grand potential factorizes for every black hole in the
cavity, as \ref{app:factor} shows,
\begin{equation}
\frac{\Omega_\rmB}{R_\rmB}=\frac{(C_+-C)(C-C_-)}{4C},
\label{eq:Omega-factor}
\end{equation}
with
\begin{equation}
C_\pm\equiv2\sqrt{1-\eta}\pm\sqrt{1+\eta(X^2+2X-1)}.
\label{eq:exact-crossing}
\end{equation}
Since $C$ is positive and finite for every black hole in the cavity, the grand potential vanishes exactly at $C=C_+$ and at $C=C_-$, and these are the only crossings. We call $C=C_+$ the first root and $C=C_-$ the second root. The two roots are not the small and the large black hole of Sect.~\ref{sec:lambda0-cavity}, which are two solutions at the same wall data. Each root is a curve of crossings parametrized by $X$. At
$\eta=0$ the first root returns the crossing of Sect.~\ref{sec:lambda0-cavity}.
At $\eta=0$ the second root gives $\chi_\rmB=(1-X)^2$, which is the extremal
Reissner--Nordstr\"om black hole, with $|\Phi_\rmB|=1$, $T_\rmB=0$ and
$\Omega_\rmB=0$ for every $X$. For these black holes $E_\rmB=R_A=|Q|=\Phi_\rmB Q$. The term $T_\rmB S$ vanishes as well, both for the limit of nonextremal black holes, where $T_\rmB=0$, and for an extremal black hole in the sense of Ref.~\cite{Hawking:1994ii}, whose entropy is zero and whose Euclidean time can have any period. At $\Lambda=0$ the second root is therefore a degenerate line of extremal black holes, which Ref.~\cite{Braden:1990hw} sets aside in its stability analysis, and not a set of true crossings. A positive $\Lambda$ gives these extremal black holes a positive $T_\rmB$, so the second root must be kept together with the first root. References~\cite{Simovic:2018tdy,Simovic:2019zgb} located the crossings of their free energies numerically, and Ref.~\cite{Lemos:2024sjs} treated the neutral case, to which we return below. Here both roots are explicit for any charge and $0<\eta<1$.

On either root, Eqs.~\eqref{eq:dS-chi} and~\eqref{eq:crossing-X} give the
wall potential and the wall temperature,
\begin{align}
(1-\Phi_\rmB^2)X
&=1-\frac{D}{C_\pm^2},
\label{eq:exact-Phi}\\
\pi X^2T_{\rm cross}R_\rmB
&=\sqrt{1-\eta}-\frac{D}{C_\pm}.
\label{eq:exact-T}
\end{align}
Equations~\eqref{eq:exact-Phi} and~\eqref{eq:exact-T} solve the crossing condition
parametrically. They give $\Phi_\rmB$ and $T_{\rm cross}$ in closed form at a given $X$ and
$\eta$, whereas finding $X$ at a given $\Phi_\rmB$ and $\eta$ still requires the solution of
an algebraic equation. The
right-hand side of Eq.~\eqref{eq:exact-T} is
positive on the first root and on the second root for $\eta>0$. The surface gravity is then positive, so
$R_A$ is the black hole horizon and not the Cauchy horizon or the cosmological horizon.

\subsubsection{Admitted wall potentials}
A black hole at a crossing must satisfy two further conditions, $0<X<1$ and
$\Phi_\rmB^2\geq0$. These conditions make the
left-hand side of Eq.~\eqref{eq:exact-Phi} smaller than one, so
Eq.~\eqref{eq:exact-Phi} requires $D>0$. The inequality $D>0$ in turn gives
$C_->0$, as the definition $C=\sqrt{\chi_\rmB}/(1-X)$ requires on the second
root. \ref{app:factor} shows how $\Phi_\rmB^2$ varies with $X$ along each
root. On the first root $\Phi_\rmB^2$ increases with $X$. On the second root with
$\eta>0$, $\Phi_\rmB^2$ decreases with $X$. Each value of $\Phi_\rmB^2$ therefore
occurs at most once on each root as $X$ varies. The values of $\Phi_\rmB^2$ at
the endpoints of each root then bound the wall potentials that the root admits.

\begin{figure}[t]
\centering
\includegraphics[width=0.9\columnwidth]{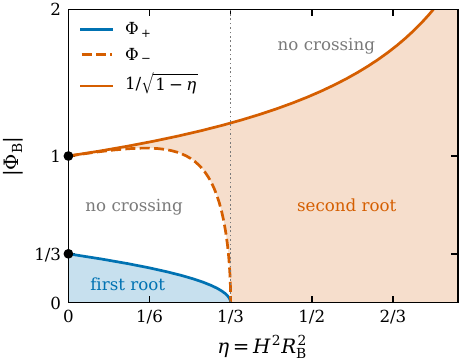}
\caption{Wall potentials that admit an equal grand potential crossing, against
$\eta=H^2R_\rmB^2$. The shaded regions are the admitted wall potentials. The first root of Eq.~\eqref{eq:Omega-factor} lies below
$\Phi_+$. The second root lies between $\Phi_-$ and $1/\sqrt{1-\eta}$ and reaches
$\Phi_\rmB=0$ for $\eta>1/3$. Filled circles mark the $\Lambda=0$ values $1/3$
and $1$, and the dotted line marks $\eta=1/3$.}
\label{fig:roots}
\end{figure}

On the first root
$\Phi_\rmB^2$ rises from zero at the neutral crossing to $\Phi_+^2$ at $X\to1$,
where the black hole horizon reaches the cavity wall. On the second root
$\Phi_\rmB^2$ starts from $1/(1-\eta)$ at $X\to0$, where the black hole shrinks
to zero size, and falls to $\Phi_-^2$ at $X\to1$. For $0<\eta<1/3$ the admitted wall potentials are therefore
\begin{equation}
\begin{aligned}
|\Phi_\rmB|&<\Phi_+ &&\text{(first root)},\\
\Phi_-<|\Phi_\rmB|&<\frac{1}{\sqrt{1-\eta}} &&\text{(second root)},
\end{aligned}
\label{eq:exact-window}
\end{equation}
with
\begin{equation}
\Phi_\pm\equiv\frac{\sqrt{1-3\eta}}{2\sqrt{1-\eta}\pm\sqrt{1+2\eta}}.
\label{eq:Phi-pm}
\end{equation}
The gap $\Phi_+\leq|\Phi_\rmB|\leq\Phi_-$ lies between the interval of the first
root and the interval of the second root, and no crossing exists in the gap. The
admitted intervals depend on $\eta$ as follows, and Fig.~\ref{fig:roots} shows them. As $\eta\to0$ the interval of the first root becomes $|\Phi_\rmB|<1/3$, the range of Sect.~\ref{sec:lambda0-cavity}, and the interval of the second root collapses to the extremal value $|\Phi_\rmB|=1$. Equation~\eqref{eq:Phi-pm} gives $\Phi_->1$ exactly when $33\eta^2<8\eta$, that is, for $0<\eta<8/33$, so the whole interval of the second root lies above $|\Phi_\rmB|=1$, where by Eq.~\eqref{eq:y-def} no black hole exists at $\Lambda=0$. Such wall potentials are possible because $\Phi_\rmB$ carries the redshift factor $1/\sqrt{\chi_\rmB}$ of the wall, which the cosmological constant raises, and on this root $Q^2\to R_A^2$ as $X\to0$. At $\eta=1/3$, that is at $\Lambda R_\rmB^2=1$, the interval of the first root shrinks to zero, and the first root is absent for larger $\eta$. For $1/3<\eta<1$ crossings exist on the second root only, which reaches $\Phi_\rmB=0$ at some $X<1$ and admits $0\leq|\Phi_\rmB|<1/\sqrt{1-\eta}$.

The black holes on the roots need not satisfy $|Q|<M$, which Sect.~\ref{sec:charged} assumes only for the perturbative radii of the evolving solution. In the cavity the black hole horizon requires $\kappa_A>0$, that is $Q^2<R_A^2(1-3\eta X^2)$ (Table~\ref{tab:domains}). Its extremal limit, where it meets the Cauchy horizon, has $M=R_A(1-2H^2R_A^2)$ and $|Q|=R_A\sqrt{1-3H^2R_A^2}$, so $|Q|>M$ there for every $H>0$ up to the ultracold point $H^2R_A^2=1/6$, at which the Cauchy, black hole and cosmological horizons coincide in a triple zero of $f$, with $M=2R_A/3$ and $Q^2=R_A^2/2$ \cite{Romans:1991nq,Cai:1997ih}. Nearly extremal black holes with $|Q|$ slightly above $M$ therefore have the usual Cauchy, black hole and cosmological horizons. The second root contains such black holes. At $\eta=0.1$ and $X=0.5$, for example, $Q/M\simeq1.011$, with the Cauchy horizon at $0.47R_\rmB$ and the cosmological horizon at $2.60R_\rmB$.

For $\eta<1/3$ both roots end at $X\to1$. This limit is a boundary configuration and not a
regular member of the ensemble. The limiting geometry has
$Q^2=R_\rmB^2(1-3\eta)$, and both $\chi_\rmB$ and the surface gravity $\kappa_A$ vanish, so a second horizon reaches the cavity wall together with
the black hole horizon. It is the Cauchy horizon for $\eta<1/6$ and the cosmological horizon for $1/6<\eta<1/3$. At $\eta=1/6$ all three horizons coincide at the wall, which is the ultracold configuration defined above. The limiting geometry is common to both roots, but the limiting values of $\Phi_\rmB$ and
$T_\rmB$ are not, because they depend on how the limit $X\to1$ is taken.

\subsubsection{The neutral crossing}
At $\Phi_\rmB=0$ the geometry is Schwarzschild--de~Sitter, and the crossing condition is the equal action condition of Ref.~\cite{Lemos:2024sjs}, which that reference leaves implicit. We find that the neutral crossings
of both roots lie on a single explicit curve in the
$(X,\eta)$ plane,
\begin{equation}
\eta^2X^2(8+X^3)+2\eta(4-4X^2-3X^3)+9X-8=0.
\label{eq:neutral-curve}
\end{equation}
Equation~\eqref{eq:neutral-curve} is quadratic in $\eta$, and its solutions are
\begin{equation}
\begin{aligned}
\eta_\mp(X)={}&\frac{3X^3+4X^2-4}{X^2(8+X^3)}\\
&\mp\frac{4(1-X)\sqrt{1+2X+5X^2+2X^3}}{X^2(8+X^3)}.
\end{aligned}
\label{eq:neutral-eta}
\end{equation}
At a given $X$ the two solutions belong to different roots of
Eq.~\eqref{eq:Omega-factor}.
\begin{itemize}
\item The smaller solution, $\eta_-$, belongs to the first root. It runs from $\eta=0$ at $X=8/9$,
in agreement with Eq.~\eqref{eq:flat-X0} at $\Phi_\rmB=0$, to $\eta=1/3$ at $X\to1$.
\item The larger solution, $\eta_+$, belongs to the second root. It falls from $\eta\to1$ at $X\to0$
to $\eta=1/3$ at $X\to1$. For example, $\eta=1/2$ gives $X=2-\sqrt2$.
\end{itemize}

The two solutions meet at $\eta=1/3$ in the limit $X\to1$, where Eq.~\eqref{eq:exact-T}
gives $T_{\rm cross}R_\rmB\to\sqrt2/(\sqrt3\,\pi)$ on both roots. This is the Nariai limit, in which the black hole horizon and the cosmological horizon coincide, here at the cavity wall. Since the limit $X\to1$ is not a member of the ensemble, the value is approached and not attained. It agrees with Ref.~\cite{Lemos:2024sjs}, and the range $1/3<\eta<1$ corresponds to the range $1<\Lambda R_\rmB^2<3$ of that reference.

\subsubsection{Local stability and the sign of the grand potential}
It remains to check the two inequalities of Eq.~\eqref{eq:stability} at the
crossings. We begin with the first inequality, the positivity of
$(\partial\Phi_\rmB/\partial Q)_S$. Equations~\eqref{eq:dS-charge}
and~\eqref{eq:dS-chi} give
\begin{equation}
\left(\frac{\partial\Phi_\rmB}{\partial Q}\right)_{S}
=\frac{1-(1-\Phi_\rmB^2)X}{R_\rmB X\sqrt{\chi_\rmB}}.
\label{eq:dPhidq}
\end{equation}
The right-hand side of Eq.~\eqref{eq:dPhidq} is positive for every black hole in
the cavity, because $0<X<1$ and $\chi_\rmB>0$. The first inequality therefore
holds whether or not the black hole lies at a crossing.

The second inequality, the positivity of
$(\partial T_\rmB/\partial S)_{\Phi_\rmB}$, is not automatic and must be checked
on each root. \ref{app:factor} differentiates Eq.~\eqref{eq:dS-TB} with
respect to $X$ at fixed $\Phi_\rmB$ and $\eta$, and imposes the crossing
condition afterwards. The result is
$(\partial T_\rmB/\partial X)_{\Phi_\rmB,\eta}>0$ on the first root and on the
second root, for $0<X<1$ and $0<\eta<1$. The entropy $S=\pi R_\rmB^2X^2$
increases with $X$, so this inequality is equivalent to the second
inequality of Eq.~\eqref{eq:stability}.

We have thus shown that both inequalities of Eq.~\eqref{eq:stability} hold at every crossing, so for
$0<\eta<1$ every black hole at a crossing is locally thermodynamically
stable in the reduced grand canonical cavity ensemble. In fact, the global temperature analysis below and in \ref{app:factor} shows that $(\partial T_\rmB/\partial X)_{\Phi_\rmB,\eta}>0$ holds throughout the entire large black hole branch $(X_{\min},X_{\rm high})$ (and throughout the single regular branch when $|\Phi_\rmB|\geq1/\sqrt{1-\eta}$), extending local stability from the crossing point $X_{\rm cross}$ to all black holes on that branch. Two limits of this statement remain. It is local stability with respect to spherically symmetric variations of $R_A$ and $Q$ in the reduced action rather than global stability over all cavity configurations (Sect.~\ref{sec:cavity}), and it is not dynamical stability under time dependent perturbations of the geometry.

The endpoint $\eta=0$ is different on the second root. On its extremal black holes, where $T_\rmB=0$ for every $X$ as noted above, $(\partial T_\rmB/\partial X)_{\Phi_\rmB,\eta}=0$. The thermal stability condition is then marginal, and they are not shown to be strict local minima. The first root stays strictly stable
at $\eta=0$.

For $\eta>0$ we find that the roots $C_\pm$ also fix the sign of the grand potential away from
a crossing. Given values of $\Phi_\rmB$ and $\eta$ admit at
most one crossing. The reason is that $\Phi_\rmB^2$ is monotonic in $X$ on each
root, and that the intervals of Eq.~\eqref{eq:exact-window} do not overlap. At
fixed $\Phi_\rmB$ and $\eta$ the black holes in the cavity are labeled by $X$, and the wall temperature varies along them. We write $X_{\rm cross}$ for the value of $X$ at the crossing.
\ref{app:factor} establishes the following three properties of these black holes.
\begin{itemize}
\item Every black hole with $X<X_{\rm cross}$ has $\Omega_\rmB>0$.
\item Every black hole with $X>X_{\rm cross}$ has $\Omega_\rmB<0$.
\item Every black hole with $X>X_{\rm cross}$ has $T_\rmB>T_{\rm cross}$.
\end{itemize}

The third property gives the forward implication $X>X_{\rm cross}\Rightarrow T_\rmB>T_{\rm cross}$, not the converse. A cavity in contact with a reservoir is specified by prescribing $(T_\rmB,\Phi_\rmB)$ at its wall, so comparing the black hole and empty de~Sitter space at a given wall temperature requires first determining the exact regularity interval in $X$ and the wall temperature range attained by each branch.

Substituting Eq.~\eqref{eq:dS-charge} into Eq.~\eqref{eq:dS-TB} factors $(1-X)$ out of $\kappa_A$, namely $\kappa_A R_\rmB=(1-X)K(X)/[2XW(X)]$ (\ref{app:factor}), with $W(X)\equiv1-(1-\Phi_\rmB^2)X>0$ and $K(X)\equiv[1-(1-\eta)\Phi_\rmB^2]+2\eta\Phi_\rmB^2 X+3\eta(\Phi_\rmB^2-1)X^2$. Because $\sqrt{\chi_\rmB}=(1-X)\sqrt{D(X)/W(X)}$, this factor cancels identically in $T_\rmB$, leaving
\begin{equation}
T_\rmB R_\rmB=\frac{K(X)}{4\pi X\sqrt{D(X)\,W(X)}}.
\label{eq:TB-exact}
\end{equation}
A regular black hole ($0<X<1$, $\chi_\rmB>0$, $\kappa_A>0$) therefore exists if and only if $D(X)>0$ and $K(X)>0$, which fixes a single regularity interval $(X_{\rm low},X_{\rm high})$ (\ref{app:factor}). The upper endpoint is the cavity wall ($X_{\rm high}=1$) for $0\leq\eta\leq1/3$ and the cosmological horizon reaching the wall ($D=0$) for $1/3<\eta<1$. The lower endpoint is $X_{\rm low}=0$ for $|\Phi_\rmB|\leq1/\sqrt{1-\eta}$ (excluding the flat extremal case $\eta=0$, $|\Phi_\rmB|=1$), whereas above this threshold regular black holes, where they exist, start at an extremal horizon $X_{\rm ext}$ with $K=0$ and $T_\rmB=0$ (Table~\ref{tab:cavity-branches}).

Whether the large black hole branch stays bounded in temperature follows directly from Eq.~\eqref{eq:TB-exact}. For $0\leq\eta<1/3$ and $\Phi_\rmB\neq0$, both $D(1)=1-3\eta$ and $W(1)=\Phi_\rmB^2$ remain positive at $X=1$, so $\kappa_A$ and $\sqrt{\chi_\rmB}$ both vanish linearly in $(1-X)$ and $T_\rmB$ approaches a finite limit as $X\to1^-$,
\begin{equation}
T_1(\Phi_\rmB,\eta)\,R_\rmB
\equiv\lim_{X\to1^-}T_\rmB R_\rmB
=\frac{1-3\eta-(1-6\eta)\Phi_\rmB^2}{4\pi|\Phi_\rmB|\sqrt{1-3\eta}}.
\label{eq:T1}
\end{equation}
At $\eta=0$, Eq.~\eqref{eq:T1} reduces to $(1-\Phi_\rmB^2)/(4\pi|\Phi_\rmB|)$ from Sect.~\ref{sec:lambda0-cavity}, and at $|\Phi_\rmB|=\Phi_\pm$ it equals $\lim_{X\to1^-}T_{{\rm cross},\pm}(X)\,R_\rmB$, so the window between $T_{\rm cross}$ and $T_1$ shrinks to zero width at the gap edges. In all other regimes either $W$ or $D$ vanishes at $X_{\rm high}$ and $T_\rmB\to\infty$ as $X\to X_{\rm high}^-$, except at the neutral point $\eta=1/3$, $\Phi_\rmB=0$, where a second factor of $(1-X)$ cancels and $T_\rmB$ decreases strictly from $+\infty$ to $1/(2\pi R_\rmB)$ as $X\to1^-$ (distinct from the crossing curve limit above, since the limit at $(X,\eta)=(1,1/3)$ depends on direction).

As shown in \ref{app:factor}, for $|\Phi_\rmB|<1/\sqrt{1-\eta}$ every critical point of $T_\rmB(X)$ in $(0,X_{\rm high})$ satisfies $(\ln T_\rmB)''>0$ and is therefore a strict local minimum, so $T_\rmB(X)$ has at most one critical point. For $|\Phi_\rmB|\geq1/\sqrt{1-\eta}$ ($\eta>0$), $\partial_X T_\rmB>0$ everywhere on $(X_{\rm low},X_{\rm high})$. Whenever a crossing exists on either root, $\partial_X T_\rmB|_{X_{\rm cross}}>0$ forces a unique minimum $X_{\min}\in(0,X_{\rm cross})$, dividing the regular black holes into an unstable small branch $(0,X_{\min})$ attaining $(T_{\min},\infty)$ with $\Omega_\rmB>0$ and a locally stable large branch $(X_{\min},X_{\rm high})$ increasing strictly from $T_{\min}$ to $T_{\rm high}\equiv\lim_{X\to X_{\rm high}^-}T_\rmB$, with $\Omega_\rmB<0$ on $(X_{\rm cross},X_{\rm high})$.

\begin{figure}[t]
\centering
\includegraphics[width=0.95\columnwidth]{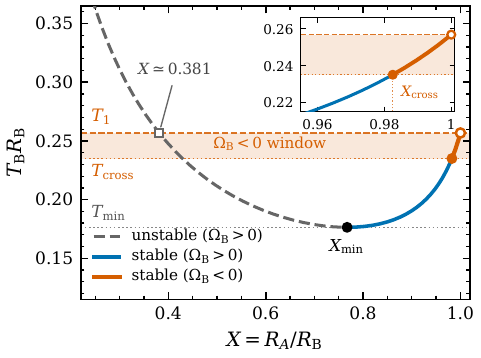}
\caption{Wall temperature $T_\rmB R_\rmB$ against $X=R_A/R_\rmB$, Eq.~\eqref{eq:TB-exact}, for the charged cavity benchmark $\eta=0.1$ and $\Phi_\rmB=0.25$. The dashed gray curve is the unstable small black hole branch ($\Omega_\rmB>0$), the solid blue segment is the locally stable large branch with $\Omega_\rmB>0$, and the solid orange segment is the locally stable large branch with $\Omega_\rmB<0$, magnified near $X=1$ in the inset. The filled black circle marks $(X_{\min},T_{\min}R_\rmB)$, the filled orange circle marks the crossing $(X_{\rm cross},T_{\rm cross}R_\rmB)$, the open orange circle marks the excluded upper limit $T_1R_\rmB$ as $X\to1^-$, and the open square marks the sole remaining small black hole at $T_\rmB=T_1$. The shaded band highlights the bounded temperature window $T_{\rm cross}<T_\rmB<T_1$ where $\Omega_\rmB<0$. }
\label{fig:cavity-branches}
\end{figure}

The resulting branches, attained wall temperature ranges, and grand potential comparison across the full $(\eta,\Phi_\rmB)$ plane are collected in Table~\ref{tab:cavity-branches}. As emphasized in Sect.~\ref{sec:cavity}, this comparison includes only the regular black hole and empty de~Sitter space ($\Omega_{\rm dS}=0$) rather than all possible cavity configurations. On either crossing root, empty de~Sitter space has the lower grand potential for $T_\rmB<T_{\rm cross}$, whereas the unique large locally stable black hole has $\Omega_\rmB<0$ strictly on $T_{\rm cross}<T_\rmB<T_{\rm high}$. For charged cavities with $0\leq\eta<1/3$, $T_{\rm high}=T_1$ is finite, so for $T_\rmB\geq T_1$ the large branch has ended at $X\to1^-$, leaving only the small unstable branch ($\Omega_\rmB>0$), and empty de~Sitter space again has the lower grand potential. At $\eta=0.1$ and $\Phi_\rmB=0.25$ ($\Phi_+\simeq0.2796$), for instance, $X_{\min}\simeq0.7672$ ($T_{\min}R_\rmB\simeq0.1764$), $X_{\rm cross}\simeq0.9825$ ($T_{\rm cross}R_\rmB\simeq0.2350$), and $T_1 R_\rmB=0.675/(\pi\sqrt{0.7})\simeq0.2568$ (Fig.~\ref{fig:cavity-branches}). The $\Omega_\rmB<0$ branch therefore spans only $0.2350<T_\rmB R_\rmB<0.2568$, and at $T_\rmB=T_1$ only the small black hole at $X\simeq0.3811$ ($\Omega_\rmB/R_\rmB\simeq+0.0935$) remains. In the remaining crossing regimes $T_{\rm high}=\infty$, so the $\Omega_\rmB<0$ branch extends to all $T_\rmB>T_{\rm cross}$. Across the gap and at $\eta=1/3$, $\Phi_\rmB=0$, every regular black hole has $\Omega_\rmB>0$, whereas for $|\Phi_\rmB|\geq1/\sqrt{1-\eta}$ every regular black hole lies on a single locally stable branch with $\Omega_\rmB<0$ on the interval listed in Table~\ref{tab:cavity-branches}.

\begin{table*}[!t]
\caption{Regular black hole branches and attained wall temperature ranges in the static Reissner--Nordstr\"om--de~Sitter cavity ($0\leq\eta<1$). The rightmost column compares only the regular black hole against empty de~Sitter space ($\Omega_{\rm dS}=0$, hot flat space at $\eta=0$) and is not a full phase diagram over all possible cavity configurations. Here $P\equiv\Phi_\rmB^2$, $T_1$ is given by Eq.~\eqref{eq:T1}, $T_0(\eta)R_\rmB=\eta/[2\pi(1-\eta)^{3/2}]$, and $P_\mp^{\rm(turn)}(\eta)$ are the turning thresholds of Eq.~\eqref{eq:Pturn} in \ref{app:factor}. At $T_{\min}$ the small and large branches meet at a regular black hole where the reduced Hessian has a zero eigenvalue, and at $T_{\rm cross}$ the black hole and empty de~Sitter space have equal grand potentials. }
\label{tab:cavity-branches}
\renewcommand{\arraystretch}{1.08}
\begin{tabular}{@{}>{\raggedright\arraybackslash}p{0.26\linewidth}>{\raggedright\arraybackslash}p{0.26\linewidth}>{\raggedright\arraybackslash}p{0.19\linewidth}>{\raggedright\arraybackslash}p{0.21\linewidth}@{}}
\toprule
$(\eta,|\Phi_\rmB|)$ regime & Regular branches and $T_\rmB$ ranges & $\Omega_\rmB<0$ window & Lower $\Omega_\rmB$ (BH vs.\ dS only)\\
\midrule
Crossing, $0\leq\eta<1/3$, $\Phi_\rmB\neq0$ (first or second root) &
Small $(T_{\min},\infty)$ with $\Omega_\rmB>0$, large (stable) $(T_{\min},T_1)$ &
$T_{\rm cross}<T_\rmB<T_1$ (bounded) &
dS for $T_\rmB<T_{\rm cross}$, BH for $T_{\rm cross}<T_\rmB<T_1$, dS again for $T_\rmB\geq T_1$\\
Crossing, $0\leq\eta<1/3$ and $\Phi_\rmB=0$, or $\eta=1/3$ and $0<|\Phi_\rmB|<\sqrt{3/2}$, or $1/3<\eta<1$ and $|\Phi_\rmB|<1/\sqrt{1-\eta}$ &
Small $(T_{\min},\infty)$ with $\Omega_\rmB>0$, large (stable) $(T_{\min},\infty)$ &
$T_{\rm cross}<T_\rmB<\infty$ (unbounded) &
dS for $T_\rmB<T_{\rm cross}$, BH for all $T_\rmB>T_{\rm cross}$\\
Gap, $0\leq\eta<1/3$, $\Phi_+\leq|\Phi_\rmB|\leq\Phi_-$ (excluding $\eta=0$, $|\Phi_\rmB|=1$) &
If $P<P_-^{\rm(turn)}$ or $P>P_+^{\rm(turn)}$, small $(T_{\min},\infty)$ and large $(T_{\min},T_1)$, both with $\Omega_\rmB>0$, or single unstable branch $(T_1,\infty)$ otherwise &
None ($\Omega_\rmB>0$ always) &
dS at every $T_\rmB$\\
Exceptional neutral point $\eta=1/3$, $\Phi_\rmB=0$ &
Single unstable branch on $(0,1)$, attaining $(1/(2\pi R_\rmB),\infty)$ &
None ($\Omega_\rmB>0$ always) &
dS at every $T_\rmB$\\
$|\Phi_\rmB|=1/\sqrt{1-\eta}$ with $0<\eta<1$ &
Single stable branch $(T_0(\eta),T_{\rm high})$ &
$T_0(\eta)<T_\rmB<T_{\rm high}$ ($T_1$ if $\eta<1/3$, $\infty$ if $\eta\geq1/3$) &
BH inside $(T_0,T_{\rm high})$, dS outside (no BH exists)\\
$|\Phi_\rmB|>1/\sqrt{1-\eta}$, regular BHs exist &
Single stable branch on $(X_{\rm ext},X_{\rm high})$, attaining $(0,T_{\rm high})$ &
$0<T_\rmB<T_{\rm high}$ ($T_1$ if $\eta<1/3$, $\infty$ if $\eta\geq1/3$) &
BH inside $(0,T_{\rm high})$, dS for $T_\rmB\geq T_1$ if $\eta<1/3$ (no BH exists)\\
No regular nonextremal BHs ($\eta=0$ and $|\Phi_\rmB|\geq1$, or $0<\eta<1/6$ and $P\geq\frac{1-3\eta}{1-6\eta}$) &
None (degenerate extremal line $T_\rmB=0$ at $\eta=0$, $|\Phi_\rmB|=1$) &
None &
dS only\\
\botrule
\end{tabular}
\end{table*}

\subsection{A small cosmological constant}
\label{sec:small-lambda}
For $\eta\ll1$ the first root can be expanded in powers of $\eta$. At fixed
$\Phi_\rmB$, the crossing value of $X$ is
\begin{equation}
X_{\rm cross}
=
X_0+\eta\,\frac{8(77-45\Phi_\rmB^2)}
{2187(1-\Phi_\rmB^2)^3}+\mathcal O(\eta^2),
\label{eq:X-corr}
\end{equation}
where $X_0$ is the $\Lambda=0$ crossing value of Eq.~\eqref{eq:flat-X0}. The crossing
temperature is
\begin{equation}
T_{\rm cross}
=
\frac{27(1-\Phi_\rmB^2)^2}{32\pi R_\rmB}
\left[1+\tau_H(\Phi_\rmB)\eta+\mathcal O(\eta^2)\right],
\label{eq:Tcross-corr}
\end{equation}
with
\begin{equation}
\tau_H(\Phi_\rmB)
=\frac{(X_0+2)(X_0-1)}{4}.
\label{eq:tau-H}
\end{equation}
The bound $\Phi_+$ of Eq.~\eqref{eq:Phi-pm} gives, at first order,
\begin{equation}
|\Phi_\rmB|
<\frac13-\frac{\eta}{2}+\mathcal O(\eta^2).
\label{eq:PhiB-expansion-bound-abs}
\end{equation}
The admitted range of Eq.~\eqref{eq:PhiB-expansion-bound-abs} lies inside $|\Phi_\rmB|<1/3$, where $X_0<1$, so $\tau_H<0$ and a positive cosmological constant lowers the crossing temperature at first order, most strongly at zero wall potential, $\Phi_\rmB=0$, where $\tau_H(0)=-13/162\simeq-0.080$.

At $\Phi_\rmB=0$,
Eqs.~\eqref{eq:X-corr} and~\eqref{eq:Tcross-corr} reproduce at first order the
radius and equal action temperature of Ref.~\cite{Lemos:2024sjs}.

For $\eta\leq0.1$, Eq.~\eqref{eq:Tcross-corr} differs from the exact crossing temperature of Eq.~\eqref{eq:exact-T} by less
than $5\times10^{-4}$ in relative terms over the admitted range of the first root. The bound~\eqref{eq:PhiB-expansion-bound-abs} at first order
differs from $\Phi_+$ by less than
$4\times10^{-3}$.

The second root has no isolated $\Lambda=0$ crossing to expand about. For $\eta\ll1$ it lies at $\Phi_\rmB^2\simeq1+\eta$ and $T_{\rm cross}R_\rmB\simeq\eta/(2\pi)$ for every $X$, so its black holes are nearly extremal, with $T_{\rm cross}$ below the de~Sitter temperature $H/(2\pi)$ by the factor $HR_\rmB$.

\subsection{The cavity Gibbs relation outside the flat stationary case}
\label{sec:bridge}
Hayward's unified first law describes the energy balance along a trapping horizon independently of the rate of evolution, whereas the cavity Gibbs relation compares neighboring equilibrium configurations.

To examine the latter relation in an evolving spacetime, we use the wall quantities of \ref{app:cavity-wall}, with the normalized Kodama flow defining the wall observer and the corresponding FLRW background as the reference geometry. The geometrically prescribed temperature parameter is $T_\rmB=\kappa_A/(2\pi\sqrt{\chi_\rmB})$. At a given cosmological time, $\delta$ denotes variations of $(M,Q)$ at fixed wall radius and cosmological background, including $H$ and $\dot H$.

For $k=0$ and $\dot H\neq0$ we find (\ref{app:cavity-wall})
\begin{equation}
\delta E_\rmB-T_\rmB\,\delta S-\Phi_\rmB\,\delta q_\rmB
=
\frac{\dot HR_A}{2H\sqrt{\chi_\rmB}}\,\delta R_A .
\label{eq:Hdot-residual}
\end{equation}
The wall observer moves along the Kodama vector. The reference background has the same $H$ and is matched to the solution by areal radius at the comparison time, and Eq.~\eqref{eq:Hdot-residual} is exact at that time. The right-hand side is $-2\pi R_A(\rho_A+p_A)\,R_A\,\delta R_A/\sqrt{\chi_\rmB}$, since the term $-\dot H/(2H)$ of $\kappa_A$ (\ref{app:kappa}) equals $2\pi R_A(\rho_A+p_A)$ on a marginal sphere with $k=0$ by Eqs.~\eqref{eq:charged-density} and~\eqref{eq:charged-pressure}. As an example, take $Q=0$ in a matter-dominated background, where $\dot H=-3H^2/2$. The marginal condition at $k=0$ gives $\delta M=\kappa_A^{(0)}R_A\,\delta R_A$, with $\kappa_A^{(0)}=(3M-R_A)/R_A^2$ the stationary value of Eq.~\eqref{eq:kappa-stationary}, so the right-hand side of Eq.~\eqref{eq:Hdot-residual} is $-3H/(4\kappa_A^{(0)})$ times $\delta E_\rmB$, whatever the wall radius. For $MH=0.01$, where $\kappa_A^{(0)}\simeq1/(4M)$, the residual is $3\%$ of $\delta E_\rmB$. For $k\neq0$ at constant
$H$ we take the neutral case, work to first order in $k$ and keep the leading
order in $\epsilon$ and $M/R_\rmB$. For $|\ell|\ll\epsilon$ the result is
\begin{equation}
\delta E_\rmB-T_\rmB\,\delta S\simeq-\frac{\delta M}{\sqrt{\chi_\rmB}}
\left(\frac{15}{2}kr_\rmB^2-\frac{\ell}{4\epsilon}\right).
\label{eq:k-residual}
\end{equation}
Here $r_\rmB$ is the isotropic radius of the cavity wall. The first term in the parentheses comes from the cavity wall. The second term is the shift of $\kappa_A$ by the fluid pressure
in Eq.~\eqref{eq:kappa-leading}.

With these wall quantities both residuals are of first order in $\dot H$ and in $k$. The shift by the fluid pressure in Eq.~\eqref{eq:k-residual} also sits in the term $2\pi R_A(\rho_A+p_A)$ (Sect.~\ref{sec:thermo}), so the term that decides whether the merger sphere is degenerate enters both residuals of the prescribed cavity Gibbs relation.

The split of Sect.~\ref{sec:thermo} identifies which part of $\kappa_A$ is responsible. With the redshifted surface gravity of the auxiliary static horizon, $T_\Lambda\equiv\kappa_\Lambda/(2\pi\sqrt{\chi_\rmB})$, in place of $T_\rmB$, the wall quantities obey an exact relation for every $k$, $\dot H$ and charge. At fixed $R_\rmB$ the relation $\chi_\rmB=1-2E_{\rm MS}(R_\rmB)/R_\rmB$ gives $\sqrt{\chi_\rmB}\,\delta E_\rmB=\delta E_{\rm MS}(R_\rmB)$, and integrating $\partial_rE_{\rm MS}=4\pi R^2\rho_{\rm tot}\,\partial_rR$ (Sect.~\ref{sec:metric}) outward from the marginal sphere, where $E_{\rm MS}=R_A/2$, gives
\begin{equation}
\delta E_\rmB=T_\Lambda\,\delta S+\frac{1}{\sqrt{\chi_\rmB}}\int_{R_A}^{R_\rmB}4\pi R^2\,\delta\rho_{\rm tot}\big|_R\,\dd R .
\label{eq:shell-first-law}
\end{equation}
Here $\delta\rho_{\rm tot}|_R$ is the change of the total energy density at fixed areal radius, and the terms at $R_A$ combine into $T_\Lambda\,\delta S$ because $\kappa_\Lambda R_A=\tfrac12-4\pi R_A^2\rho_{{\rm tot},A}$ by Eqs.~\eqref{eq:kappa-split} and~\eqref{eq:kappa-lambda-charged}. To make the role of the fixed-$H$ constraint explicit for $k=0$, keep $\delta H$ arbitrary at fixed $R_\rmB$ first. Since the $k=0$ fluid density $\rho=3H^2/(8\pi)$ is homogeneous and the enclosed charge is $q(r)=Q$ at every radius, integrating $\partial_r E_{\rm MS}=4\pi R^2\rho_{\rm tot}\,\partial_r R$ from $E_{\rm MS}(R_A)=R_A/2$ gives $E_{\rm MS}(R_\rmB)=R_A/2+(H^2/2)(R_\rmB^3-R_A^3)+(Q^2/2)(1/R_A-1/R_\rmB)$, and varying $E_\rmB=R_\rmB(\sqrt{1-H^2R_\rmB^2}-\sqrt{\chi_\rmB})$ with respect to $(R_A,Q,H)$ yields the exact identity
\begin{equation}
\delta E_\rmB=T_\Lambda\,\delta S+\Phi_\rmB\,\delta Q+\left(\frac{R_\rmB^3-R_A^3}{\sqrt{\chi_\rmB}}-\frac{R_\rmB^3}{\sqrt{1-H^2R_\rmB^2}}\right)H\,\delta H.
\label{eq:shell-first-law-dH}
\end{equation}
Since $\delta\rho=3H\,\delta H/(4\pi)$, the last term equals the redshifted variation of the fluid energy inside the cavity shell minus that of the FLRW reference background. Two points follow from Eq.~\eqref{eq:shell-first-law-dH}. First, the redshifted auxiliary surface gravity $T_\Lambda=\kappa_\Lambda/(2\pi\sqrt{\chi_\rmB})$ already enters as the coefficient of $\delta S$ even when $\delta H\neq0$, because the radial constraint $\partial_r E_{\rm MS}=4\pi R^2\rho_{\rm tot}\,\partial_r R$ depends solely on $\rho_{\rm tot}$ and not on $p$ or $\dot H$. Second, holding $H$ fixed while varying $(M,Q)$ also fixes the uniform fluid density throughout the cavity ($\delta\rho=0$). This drops the $H\,\delta H$ term in Eq.~\eqref{eq:shell-first-law-dH} and leaves $\delta E_\rmB=T_\Lambda\,\delta S+\Phi_\rmB\,\delta Q$. Since a flat fluid with fixed $H$ has the same constant density and zero density variation on the slice as a cosmological constant $\Lambda=3H^2$, Eq.~\eqref{eq:shell-first-law-dH} takes the static Reissner--Nordstr\"om--de~Sitter form even when $\dot H\neq0$. The whole residual of Eq.~\eqref{eq:Hdot-residual} is therefore $(T_\Lambda-T_\rmB)\,\delta S=-(\kappa_A-\kappa_\Lambda)\,\delta S/(2\pi\sqrt{\chi_\rmB})$, determined by the difference $\kappa_A-\kappa_\Lambda$ through the entropy variation and wall redshift factor, the same difference that decides whether a merger sphere is degenerate. For $k\neq0$ the integral does not reduce to terms at the wall. The fluid density at fixed areal radius depends on $M$ and $Q$, which is the radial dependence of the Weyl mass noted in Sect.~\ref{sec:metric}, and with charge the fluid itself carries the charge density of Eq.~\eqref{eq:charge-density}. Consequently, $q(r)$ varies between the marginal sphere and the wall (just as $\dd q_A\neq0$ in Eq.~\eqref{eq:dqA}), while $\rho_{\rm tot}$ appears in Eq.~\eqref{eq:shell-first-law} once (Sect.~\ref{sec:charged-first-law}). In the neutral case, at the order of Eq.~\eqref{eq:k-residual}, $T_\Lambda$ removes the term due to the fluid pressure and the integral is $-(15/2)kr_\rmB^2\,\delta M$, so the cavity wall term of Eq.~\eqref{eq:k-residual} is the variation of the fluid energy between the marginal sphere and the wall. For the Brown--York energy used here, this matter contribution remains present when the wall radius and the reference geometry are held fixed, since $\sqrt{\chi_\rmB}\,\delta E_\rmB=\delta E_{\rm MS}(R_\rmB)$. Equation~\eqref{eq:shell-first-law} is an identity arising from a constrained slice variation. Since $\kappa_\Lambda$ belongs to the auxiliary static horizon rather than a horizon of the evolving solution, identifying $T_\Lambda$ with a temperature experienced by a wall observer would require an independent physical argument.

Since $\delta$ compares different solutions at fixed cosmological time, the Gibbs residuals do not by themselves measure irreversibility. The area term of Hayward's unified first law has the form $T\,\dd S$ independently of the rate of evolution (Sect.~\ref{sec:thermo}), but a physical Clausius relation requires a thermodynamic interpretation of $T$ and $S$ and an entropy balance for the fluid.

For the neutral smaller marginal sphere in a spatially flat, matter-dominated background, Eq.~\eqref{eq:dRdt} gives a dimensionless motion rate $|\dd R_A/\dd t|/(|\kappa_A|R_A)\simeq48\epsilon^3$, whereas the relative Gibbs residual is $3\epsilon$ at leading order. For nonzero curvature at constant $H$ with $|\ell|\ll\epsilon$, the corresponding motion rate and relative pressure contribution are $4\epsilon|\ell|$ and $|\ell|/(4\epsilon)$. In both cases the ratio is $1/(16\epsilon^2)$. Thus, in the chosen cosmological foliation, the residual can be parametrically larger than the rate of horizon motion, although both vanish as $\epsilon\to0$ in the flat case.

The main result of this section is the energy variation given by Eq.~\eqref{eq:shell-first-law}. In the spatially flat solution, the difference between the prescribed Gibbs relation and this identity comes entirely from the difference between $\kappa_A$ and $\kappa_\Lambda$. Spatial curvature introduces a further contribution from the variation of the matter distribution between the marginal sphere and the wall.

These contributions explain why the stationary cavity Gibbs relation does not extend directly to the evolving solution with the prescribed wall quantities. A thermodynamic description of the evolving cavity would require the identification of the appropriate state variables and the energy and entropy exchanges associated with them.

\section{Conclusion}
\label{sec:conclusion}
We have studied McVittie's spatially curved solution and its charged Vaidya--Shah extension, first as dynamical geometries and then, in their Reissner--Nordstr\"om--de~Sitter limit, as an equilibrium system in a finite cavity. Table~\ref{tab:domains} lists the conditions under which the results hold.

On the dynamical geometry the results rest on the split of Eqs.~\eqref{eq:kappa-split} and~\eqref{eq:kappa-lambda-charged}. Spatial curvature changes where the two marginal spheres coincide and in which direction they move at constant $H$. The surface gravity of the merger sphere is $2\pi R_A(\rho_A+p_A)$, which has the sign of $-\dot H$ for $k=0$ and the sign of $k$ at constant $H$, with or without charge (Eqs.~\eqref{eq:kappa-merger-flat} and~\eqref{eq:rho-plus-p} and Sect.~\ref{sec:charged-spheres}). For the charged solution ($0\leq|Q|\leq M$), Eqs.~\eqref{eq:turn-charged} and~\eqref{eq:Mc-charged} give the curve of multiple zeros in closed parametric form, and an analytic proof establishes the uniqueness of the critical mass $M_c$ for $\Omega_k\leq1$ together with the exact two-sphere structure (necessity and sufficiency of $M<M_c$, with four zeros excluded) on the branch $Y=HR$ for $\Omega_k<1$ under mass variation at fixed $Q/M$ (Sect.~\ref{sec:charged-spheres} and \ref{app:charged-uniqueness}). For $k>0$ the limits $k\to0$ and $H\to0$ of the surface gravity of the smaller marginal sphere do not commute. For the evolving geometries, $\kappa_A/(2\pi)$ is a signed geometric quantity whose thermodynamic interpretation requires further input. For the observationally allowed $|\Omega_k|$ all curvature effects are small, and the large effects need strongly curved backgrounds (Sect.~\ref{sec:regimes}).

In the flat stationary case we construct the equilibrium cavity ensemble and compare the grand potentials of the Reissner--Nordstr\"om--de~Sitter black hole and empty de~Sitter space. The grand potential factorizes, Eq.~\eqref{eq:Omega-factor}, and its two roots give the wall potential and the crossing temperature in closed form. The second root has no counterpart at $\Lambda=0$, where it degenerates to extremal Reissner--Nordstr\"om black holes with $\Omega_\rmB=0$. For a small positive cosmological constant ($\eta\ll1$), they become crossings at $\Phi_\rmB^2\simeq1+H^2R_\rmB^2$ and $T_{\rm cross}\simeq H^2R_\rmB/(2\pi)$, at wall potentials $|\Phi_\rmB|>1$ that admit no black hole at $\Lambda=0$, whereas for larger $\eta$ the second root extends to smaller wall potentials and reaches $\Phi_\rmB=0$ for $\eta>1/3$ (Sect.~\ref{sec:exact-crossing}). For $0<H^2R_\rmB^2<1$, local stability in the reduced ensemble, Eq.~\eqref{eq:stability}, holds across the entire large black hole branch (and the single branch for $|\Phi_\rmB|\geq1/\sqrt{1-\eta}$), which is still neither global nor dynamical stability. Comparing regular black holes with empty de~Sitter space over their attained wall temperature ranges (Table~\ref{tab:cavity-branches}) shows that in charged cavities admitting a crossing with $0\leq\eta<1/3$, the locally stable black hole has lower grand potential only on the bounded window $(T_{\rm cross},T_1)$, whereas it extends to arbitrarily high temperatures in the other crossing regimes. In the critical and supercritical regimes $|\Phi_\rmB|\geq1/\sqrt{1-\eta}$ ($\eta>0$), no crossing occurs, yet whenever regular black holes exist they form a single locally stable branch with $\Omega_\rmB<0$ across its attained temperature range, bounded above by $T_1$ for $\eta<1/3$ and unbounded for $\eta\geq1/3$ (Sect.~\ref{sec:exact-crossing}).

In the evolving cavity, the redshifted auxiliary surface gravity $T_\Lambda=\kappa_\Lambda/(2\pi\sqrt{\chi_\rmB})$ already enters the radial constraint identity~\eqref{eq:shell-first-law} as the coefficient of $\delta S$ even when $\delta H\neq0$, Eq.~\eqref{eq:shell-first-law-dH}, while holding $H$ (and thus the homogeneous $k=0$ fluid density) fixed eliminates the bulk density variation term to leave the reduced Gibbs form, whereas spatial curvature adds a bulk matter variation (Sect.~\ref{sec:bridge}). The combination $\rho_A+p_A$ thus sets both the merger surface gravity and the Gibbs residual, while identifying $T_\Lambda$ with a temperature experienced by a wall observer would require an independent physical argument.

In spherical symmetry the Misner--Sharp energy is defined independently of an observer or reference geometry, and determines the marginal condition and the energy balance along trapping horizons. The Brown--York energy, by contrast, depends on the boundary observer and reference geometry, and is conjugate to proper time at the cavity wall. For our choice of wall quantities at fixed radius and reference geometry, their variations satisfy $\sqrt{\chi_\rmB}\,\delta E_\rmB=\delta E_{\rm MS}(R_\rmB)$, which relates the cavity Gibbs relation to the geometrical energy balance in Sect.~\ref{sec:bridge}.

Three questions remain open. The first is an equation of state for the fluid of the curved or charged solution, which would turn the matter term of Eq.~\eqref{eq:shell-first-law} into heat and chemical work. The second is an action principle for a cavity in an evolving spacetime. The third is the comparison with further configurations in the cavity, such as a charged shell, which would turn the crossings into a phase diagram.

\section*{Funding}
No funding was received for conducting this study.

\section*{Declaration of competing interest}
The authors have no competing interests to declare that are relevant to the content of this article.

\section*{Declaration of generative AI and AI-assisted technologies in the manuscript preparation process}
During the preparation of this work the authors used Claude, Gemini, and ChatGPT in order to improve the language and readability of the manuscript and to assist with auxiliary symbolic and numerical verification scripts. After using these tools, the authors reviewed and edited the content as needed and take full responsibility for the content of the published article.

\section*{Data availability}
No datasets were analyzed. All data shown in the figures and used in the numerical
checks are generated by the code listed under Code availability.

\section*{Code availability}
The scripts that produce the figures and the numerical and symbolic checks quoted in this paper are
available at
\url{https://github.com/GokalpElacmaz/Spatial-Curvature-Charge-and-Horizon-Thermodynamics-in-McVittie-Spacetimes}. Each figure is produced by the script of the same name, and the scripts whose names begin with \texttt{verify} perform the checks.

\appendix

\section{Relation to the Guariento--Mercati form}
\label{app:GM}
The neutral metric Eq.~\eqref{eq:metric} is equivalent to the McVittie solution obtained by
Guariento and Mercati \cite{Guariento:2016hqo} within the Kustaanheimo--Qvist class of
shear-free perfect fluid solutions \cite{Kustaanheimo:1948qvist,Krasinski:1997yxj}.
Let $\bar r$ be their radial coordinate, let $R_{\rm GM}(\bar r)$ and
$\mathcal W(\bar r)$ denote their radial functions, and let $m$ be their mass
parameter. Their curvature parameter equals $4k$. The Guariento--Mercati form and Eq.~\eqref{eq:metric} are related by
\begin{equation}
\dd\bar r=\frac{\dd r}{1+kr^2},
\qquad
R_{\rm GM}(\bar r)=\frac{r}{1+kr^2},
\end{equation}
\begin{equation}
\mathcal W(\bar r)=\frac{r}{\sqrt{1+kr^2}},
\qquad
m=M.
\end{equation}
It follows that
\begin{equation}
\dd\bar r^2+R_{\rm GM}^2(\bar r)\dd\Omega^2
=
\frac{\dd r^2+r^2\dd\Omega^2}{(1+kr^2)^2}.
\end{equation}
For $k>0$, integrating the first relation gives $R_{\rm GM}=\sin(2\sqrt{k}\,\bar r)/(2\sqrt{k})$, the radial function of a space of constant curvature $4k$, with the hyperbolic sine for $k<0$. The result confirms the factor of four quoted in Sect.~\ref{sec:metric}. Substitution into their Eq.~(70) reproduces the metric functions and the areal radius
in Eqs.~\eqref{eq:metric}--\eqref{eq:areal}. Written with our $k$, their
relation for $\mathcal W$ is
\begin{equation}
(\mathcal W')^2=1-k\,\mathcal W^2,
\end{equation}
where the prime denotes $\dd/\dd\bar r$ in this appendix only. With their Eqs.~(61) and (64) the relation for $\mathcal W$ gives
\begin{equation}
M_{\rm W}
=
m(\mathcal W')^5
=
\frac{M}{(1+kr^2)^{5/2}},
\end{equation}
which is the Weyl mass of Eq.~\eqref{eq:weyl}.

\section{The regular center for $k>0$}
\label{app:center}
For $k>0$ the areal radius reaches a largest value and falls back to zero as
$r\to\infty$. We show here that the end $r\to\infty$ of the chart is a regular center and
not a singularity. Let $\mu_\infty\equiv M\sqrt k/(2a)$ be the limit of $\mu$ as $r\to\infty$. The inversion $\tilde r=1/(kr)$ gives $B^2(dr^2+r^2d\Omega^2)=\tilde B^2(d\tilde r^2+\tilde r^2d\Omega^2)$ with $\tilde B=a(1+\mu)^2/(1+k\tilde r^2)$ and $\mu=\mu_\infty\sqrt{1+k\tilde r^2}$. For $\mu_\infty<1$ the functions $N$ and $\tilde B$ are smooth and positive functions of $\tilde r^2$ at $\tilde r=0$, so the metric is smooth there in the Cartesian coordinates built from $\tilde r$. In the same limit the areal radius and the proper radial distance to the end $r\to\infty$ both approach
$a(1+\mu_\infty)^2/(kr)$. Their ratio tends to one, which is the elementary flatness
condition, so the spheres close up as spheres do around an ordinary point of flat space.
The density and pressure of Eq.~\eqref{eq:rho-p} stay finite and depend smoothly on the
squared proper distance, since $\mu-\mu_\infty$ decreases as $r^{-2}$. The tidal field
goes to zero because $M_{\rm W}$ falls off as $r^{-5}$ while $R^3$ falls off only as
$r^{-3}$. For $M=0$ the center $r\to\infty$ is the antipode of $r=0$ in the closed FLRW
space. Since $\mu$ decreases monotonically to $\mu_\infty$, the region $N>0$ reaches the
center only if $\mu_\infty<1$, and the lapse at the center is $(1-\mu_\infty)/(1+\mu_\infty)$.

The closed solution of Nandra, Lasenby and Hobson is a physically different spacetime. Its density is homogeneous and it has a second point mass, an image of the first, at the antipode \cite{Nandra:2011ug}. In the curved McVittie solution the density depends on radius and the antipode is a regular center where the Weyl mass vanishes. Since the Weyl mass is an invariant, no coordinate change relates the two.

\section{The lapse-zero surface}
\label{app:lapse}
We show here that for $k\neq0$ and $H>0$ the lapse-zero surface $N=0$ is singular
even when the pressure stays finite on the surface. We treat the neutral surface $\mu=1$ first.

The pressure of Eq.~\eqref{eq:rho-p} stays finite on the surface at all times only if the cancellation condition $\dot H=-k/(32a^2)$ of Sect.~\ref{sec:metric} holds at all times. Since $\dd[H^2-k/(32a^2)]/\dd t=2H[\dot H+k/(32a^2)]$,
the cancellation condition selects the expansion histories in which $H^2-k/(32a^2)$ stays constant. On such histories the
pressure tends to $-\rho$ at $\mu=1$, and the Ricci scalar $\mathcal R=8\pi(\rho-3p)$
tends to $12H^2+3k/(2a^2)$. The time derivative of $\mathcal R$ at fixed $r$ does not vanish at $\mu=1$,
\begin{equation}
\partial_t\mathcal R\big|_{\mu=1}=-\frac{45kH}{32a^2},
\label{eq:dtRicci}
\end{equation}
while $\partial_r\mathcal R$ stays finite. The invariant
\begin{equation}
\nabla_\alpha \mathcal R\,\nabla^\alpha\mathcal R
=-\frac{(\partial_t\mathcal R)^2}{N^2}+\frac{(\partial_r\mathcal R)^2}{B^2}
\end{equation}
therefore diverges as $N^{-2}$. In the classification of Ellis and Schmidt this is a curvature singularity of derivative type \cite{Ellis:1977pj}, the Ricci scalar itself stays finite but its gradient does not.

Radial light rays reach the surface at a finite affine parameter $s$. Consider an
outgoing radial null geodesic with tangent $v^\alpha$, for which $v^r=Nv^t/B$. Along the
ray $\dd r/\dd t=N/B$, and the identity $\dot B=HBN$ holds everywhere. The $t$ component of the geodesic equation gives
\begin{equation}
\frac{\dd}{\dd t}\ln\left(Nv^t\right)=-\frac{N'}{B}-HN.
\label{eq:null-E}
\end{equation}
The right-hand side stays finite as $N\to0$, so $Nv^t$ tends to a nonzero constant. Traced
back in time, the lapse along the ray falls to zero linearly in $t$, since
$\dd N/\dd t=\dot N+N'N/B$ tends to $\dot N=2H\mu/(1+\mu)^2=H/2$. With
$\dd s=\dd t/v^t\propto N\,\dd t$ the linear fall of the lapse gives $s-s_1\propto(t-t_1)^2$, where a subscript 1
marks a value on the surface.

Since $\partial_t\mathcal R$ does not vanish on the surface, the Ricci scalar obeys
$\mathcal R-\mathcal R_1\propto t-t_1\propto(s-s_1)^{1/2}$ along the ray. The Ricci scalar stays
finite while the derivative $\dd\mathcal R/\dd s$ diverges. The areal radius, by contrast, is
smooth along the ray, since $\dd R/\dd s=Nv^t(HR+Y)$ stays finite.

For $M>|Q|$ the lapse-zero surface of the charged solution, $\mu^2-\lambda^2=1$, behaves in the same way. The surface lies at
$\mu=1/\gamma$, where $\Xi=2(1+\gamma)/\gamma$. The pressure of
Eq.~\eqref{eq:charged-pressure} stays finite only if
$\dot H=-k\gamma^3/[4a^2(1+\gamma)^3]$, and on the histories that keep the pressure finite
\begin{equation}
\partial_t\mathcal R=-\frac{9kH\gamma^2(1+4\gamma)}{4a^2(1+\gamma)^3}.
\end{equation}
The condition on $\dot H$ and the expression for $\partial_t\mathcal R$ reduce to the neutral expressions at $\gamma=1$. We checked the charged expressions numerically
for $k$ of either sign. The geodesic argument carries over, since $\dot B=HBN$ holds for
the charged metric as well (\ref{app:kappa}) and $\dot N=H\gamma/(1+\gamma)$
does not vanish on the surface.

Both arguments need $H\neq0$. On the histories that keep the pressure finite, $H^2$
minus a fixed multiple of $k/a^2$ stays constant. Hence $H$ can vanish only at an
isolated instant, a turnaround for $k>0$ or a bounce for $k<0$. When $H=0$,
$\partial_t\mathcal R$ and $\dot N$ vanish on the surface, and the arguments above do
not apply. We do not treat the instant $H=0$, which lies outside the expanding case $H>0$
studied in the paper.

Nolan's nonflat McVittie spacetimes are a different family of exact solutions, with a homogeneous density (see Sect.~\ref{sec:intro}). For $k<0$ their past boundary, apart from the big bang, is free of scalar curvature singularities \cite{Nolan:2017rtj}. The derivative singularity found here is therefore a property of the curved McVittie solution, whose density depends on radius, and not of every spacetime with a mass in an open FLRW background.

The singularity differs from the one found by Nolan at the asymptotic horizon of flat McVittie spacetimes with $\Lambda=0$ \cite{Nolan:2025}, where the first curvature derivative invariants are finite but a second derivative invariant diverges. Nolan also finds divergent tidal components along infalling timelike geodesics. To compare the tidal behavior, let $u^\alpha=N^{-1}\delta^\alpha_t$ be the fluid four-velocity and $v^\alpha$ the geodesic tangent, so that $-u_\alpha v^\alpha=Nv^t$ is the geodesic energy measured by the fluid.

Consider now the curved McVittie metric, Eq.~\eqref{eq:metric}, with $k\neq0$ and $H>0$, on a history satisfying $\dot H=-k/(32a^2)$ near its surface $N=0$ ($\mu=1$). Along an outgoing radial null geodesic, $-u_\alpha v^\alpha=Nv^t$ tends to a finite nonzero limit by Eq.~\eqref{eq:null-E}, since $N'$ and $B$ remain finite and nonzero at $\mu=1$. In the fluid frame the components of $R_{abcd}$ are combinations of $\rho$, $p$ and $\Psi_2$, all of which stay finite there. With $e^\alpha$ a unit vector tangent to the spheres, the only transverse tidal component along the geodesic is
\begin{equation}
R_{\alpha\beta\gamma\delta}v^\alpha e^\beta v^\gamma e^\delta=4\pi(\rho+p)(Nv^t)^2 ,
\label{eq:lapse-tidal}
\end{equation}
which is bounded and vanishes as $N\to0$ (since $p\to-\rho$ at $\mu=1$). Since both the single and double affine integrals of this bounded transverse tidal curvature remain finite up to $N=0$ (and the Jacobi fields remain finite as well), the singularity is weak in the senses of Kr\'olak and of Tipler along outgoing radial null geodesics on this neutral cancellation history \cite{Tipler:1977,Clarke:1985}, while timelike and nonradial geodesics are not examined here. The divergence occurs at first order in curvature derivatives, where $u^\alpha\nabla_\alpha\mathcal R=N^{-1}\partial_t\mathcal R$ diverges since $\partial_t\mathcal R$ has the nonzero limit of Eq.~\eqref{eq:dtRicci}.

\section{Charged trapping horizon evolution}
\label{app:charged-evolution}
This appendix gives the charged form of Eq.~\eqref{eq:dRdt} in closed form. By Eq.~\eqref{eq:Y}, which holds for the charged metric as well, a marginal sphere with $Y=HR$
satisfies
\begin{equation}
N_A-kr_A^2=(1+kr_A^2)HR_A.
\end{equation}
Using $\dot\mu=-H\mu$, $\dot\lambda=-H\lambda$ and $\mu'=-\mu/[r(1+kr^2)]$,
$\lambda'=-\lambda/[r(1+kr^2)]$ in Eq.~\eqref{eq:RdotQ}, and imposing the marginal
condition $Y=HR$ after differentiation, gives the closed form
\begin{equation}
\begin{aligned}
&\frac{\dd R_A}{\dd t}
=HR_A\,\bigg\{\dot H\,R_A^2(1+kr_A^2)^2\\
&\quad+2kr_A^2\left[\frac{1-(1+\mu_A)N_A}{\Xi_A}-N_A(1+N_A)\right]\bigg\}\\
&\quad\times\bigg[2\,\frac{1-(1+\mu_A)N_A}{\Xi_A}-2kr_A^2(1+N_A)\\
&\qquad-(1+kr_A^2)^2H^2R_A^2\bigg]^{-1}.
\end{aligned}
\label{eq:RdotQ-closed}
\end{equation}
Equation~\eqref{eq:RdotQ-closed} contains no radial derivatives and reduces to
Eq.~\eqref{eq:dRdt} at $Q=0$. For $k=0$ and constant $H$ the term in braces vanishes and
$\dd R_A/\dd t=0$, as required for the Reissner--Nordstr\"om--de~Sitter limit
\cite{Faraoni:2014nba}. We checked Eq.~\eqref{eq:RdotQ-closed} against a numerical implicit
differentiation of the trapping horizon for a matter-dominated history. The closed form and the numerical derivative agree to 14 digits.

\section{Charged Hayward--Kodama surface gravity}
\label{app:kappa}
Section~\ref{sec:thermo} shows that $\kappa_A=-(R_A/4)\mathcal L_{e_{\rm out}}\theta_{\rm in}|_A$
for any spherically symmetric metric. For the metric Eq.~\eqref{eq:metric} the Hayward--Kodama surface gravity is
\begin{equation}
\kappa=\frac{1}{2NB}\left[\partial_r\!\left(\frac{NR'}{B}\right)-\partial_t\!\left(\frac{B\dot R}{N}\right)\right].
\label{eq:Hayward-Kodama-sg}
\end{equation}
We first bring it to a compact form for the Vaidya--Shah
metric, then evaluate the compact form for $k=0$, and finally verify the relation to $\mathcal L_{e_{\rm out}}\theta_{\rm in}$ directly. Equation~\eqref{eq:Hayward-Kodama-sg} simplifies using
\begin{equation}
\dot R=HRN,
\qquad
\dot B=HBN,
\qquad
Y=\frac{N-kr^2}{1+kr^2},
\end{equation}
where $N$ is given by Eq.~\eqref{eq:charged-metric}. The first identity is
Eq.~\eqref{eq:Rdot}. The second follows from $B=a\Xi/(1+kr^2)$ together with
$\dot\mu=-H\mu$ and $\dot\lambda=-H\lambda$, which give
\begin{equation}
\begin{aligned}
\dot B
&=
\frac{aH}{1+kr^2}
\left[\Xi-2\mu(1+\mu)+2\lambda^2\right]\\
&=
\frac{aH}{1+kr^2}
\left(1-\mu^2+\lambda^2\right)
=
HBN.
\end{aligned}
\end{equation}
The third identity is Eq.~\eqref{eq:Y}. Since $R=Br$,
\begin{equation}
\frac{N}{B}\partial_rR=NY.
\end{equation}
The time derivative in Eq.~\eqref{eq:Hayward-Kodama-sg} becomes
\begin{equation}
-\partial_t(HRB)
=
-\dot H\,RB-2H^2NBR.
\end{equation}
Hence
\begin{equation}
\kappa=\frac{1}{2NB}\,\partial_r\!\left[\frac{N(N-kr^2)}{1+kr^2}\right]
-H^2R-\frac{R}{2N}\,\dot H.
\label{eq:kappa-charged-compact}
\end{equation}
For $k=0$ one has
$N^2=1-2M/R+Q^2/R^2$ and $\partial_rR/B=N$, so
Eq.~\eqref{eq:kappa-charged-compact} gives
\begin{equation}
\kappa_{k=0}
=
\frac{M}{R^2}
-\frac{Q^2}{R^3}
-H^2R
-\frac{R}{2N}\,\dot H.
\end{equation}
Where $Y=HR$, one has $N_A=HR_A$. For $H\neq0$,
\begin{equation}
\kappa_A
=
\frac{M}{R_A^2}
-\frac{Q^2}{R_A^3}
-H^2R_A
-\frac{\dot H}{2H}.
\label{eq:charged-kappa-flat-horizon}
\end{equation}
For constant nonzero $H$ this gives $\kappa_A=\frac12\,\dd f/\dd R$ at $R_A$, with
$f(R)=1-2M/R+Q^2/R^2-H^2R^2$, the Reissner--Nordstr\"om--de~Sitter result
\cite{Faraoni:2014nba}.

The identification of $\kappa_A$ with the change of $\theta_{\rm in}$ follows from
Eq.~\eqref{eq:kappa-charged-compact}. Since $R=Br$, one has $Y=rR'/R$. Differentiating
$Y=rR'/R$ in time and using $\dot R=HRN$ gives $\dot Y=rHN'$. On a marginal sphere with $Y=HR$ one has
$H=Y/R$, and with $r/R=1/B$ the time derivative becomes $\dot Y/N=YN'/(BN)$. The right-hand side of
Eq.~\eqref{eq:kappa-def} then becomes
\begin{equation}
\kappa_A=\frac12\left[\frac{N'Y+NY'}{NB}-R\left(\frac{\dot H}{N}+2H^2\right)\right]_A.
\end{equation}
Since $N(N-kr^2)/(1+kr^2)=NY$, Eq.~\eqref{eq:kappa-charged-compact} reads
$\kappa=\partial_r(NY)/(2NB)-H^2R-R\dot H/(2N)$, which agrees with the expression above when evaluated on the marginal sphere. The
derivation uses only $\dot R=HRN$ and $\dot B=HBN$, so the agreement holds for the neutral and the
charged solution and for any $k$ and $\dot H$.

\section{Numerical study of the smaller marginal sphere radius}
\label{app:numerics}
\setcounter{figure}{0}
\renewcommand{\theHfigure}{F.\arabic{figure}}
\begin{figure*}[t]
    \centering
    \includegraphics[width=0.98\textwidth]{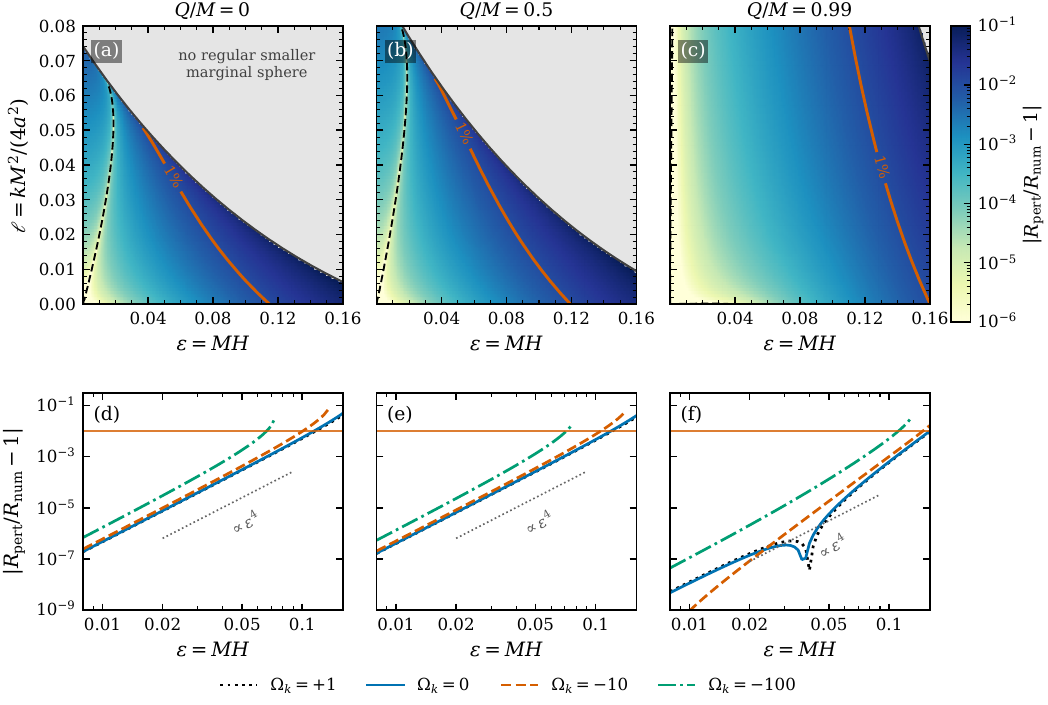}
    \caption{Relative error $|R_{\rm pert}/R_{\rm num}-1|$ of the perturbative radius of the smaller marginal sphere, Eq.~\eqref{eq:bh-charged}, against the numerical zero of $Y-HR$ in the region $N>0$, for $Q/M=0$ (a, d), $0.5$ (b, e) and $0.99$ (c, f). The gray region, bounded by the solid dark curve, has no such zero. (a)--(c) Error maps for $\ell\geq0$. The orange curve marks an error of 1\%, the dashed black curve is where $R_{\rm pert}=R_{\rm num}$, and errors above $10^{-1}$ use the darkest color. The line $|\Omega_k|=10^{-3}$ lies on the bottom edge. (d)--(f) Error at fixed $\Omega_k$, from $+1$ to $-100$. Since $\ell=-\Omega_k\epsilon^2/16$, the error is of order $\epsilon^4$, as the dotted line of slope $4$ shows. The horizontal orange line marks an error of 1\%.}
    \label{fig:accuracy}
\end{figure*}
This appendix tests Eq.~\eqref{eq:bh-charged} against numerical zeros of $Y-HR$. Figure~\ref{fig:accuracy} shows the relative error for $Q/M=0$, $0.5$ and $0.99$ on a $181\times91$ grid in the $(\epsilon,\ell)$ plane, with the omitted terms of Eq.~\eqref{eq:bh-charged} dropped.

The gray region, where no smaller marginal sphere lies in the regular chart region, is bounded for $\ell<0$ by Eqs.~\eqref{eq:negative-k-existence} and~\eqref{eq:negative-k-existence-charged}, and for $\ell>0$ by the merger curve of Sects.~\ref{sec:merger} and~\ref{sec:charged-spheres}. At $\epsilon=0$ the latter boundary is the endpoint of the merger curve, which Eqs.~\eqref{eq:merger-end-charged}, \eqref{eq:turn-charged} and~\eqref{eq:eps-ell-exact} place at $\ell=2/27$, $0.0930$ and $1.103$ for the three values of $Q/M$, the last far outside the plotted range. The maps show only $\ell\geq0$, because open backgrounds with $\Omega_k\leq1$ have $|\ell|\leq\epsilon^2/16$ (Sect.~\ref{sec:smaller}) and lie on their bottom edge.

Where all three maps have a smaller marginal sphere, the median error is $2.4\times10^{-3}$, $1.4\times10^{-3}$ and $1.3\times10^{-4}$ for the three values of $Q/M$, and errors above $10^{-1}$ occur only within one grid spacing of the gray region. In the flat case the error reaches $1\%$ at $\epsilon=0.115$ for $Q/M=0$ and at $\epsilon=0.119$ for $Q/M=0.5$. For $Q/M=0.99$, where $\gamma\simeq0.14$ and $\epsilon/\gamma$ reaches $1.1$, it stays at or below about $1\%$, because the coefficient of $\epsilon^4$ in Eq.~\eqref{eq:bh-charged-eps4} vanishes at $\gamma=1/7$. The dip in panel (f) is where $R_{\rm pert}-R_{\rm num}$ changes sign.
\section{Cavity wall quantities beyond the flat stationary case}
\label{app:cavity-wall}
This appendix derives the residuals stated in Sect.~\ref{sec:bridge}. The quantities $a$, $H$ and
$\dot H$ below are evaluated at the comparison time $t_0$.

We place the cavity wall at areal radius $R_\rmB$, with isotropic radius $r_\rmB$, in the untrapped region,
\begin{equation}
\chi_\rmB=Y_\rmB^2-H^2R_\rmB^2>0,
\end{equation}
where an observer can stay at fixed areal radius. Such an observer moves along the
Kodama vector, which in the coordinates of Eq.~\eqref{eq:metric} is
\cite{Kodama:1979vn}
\begin{equation}
K^\alpha=\left(\frac{Y}{N},-\frac{HR}{B},0,0\right),
\qquad
-K^\alpha K_\alpha =\chi.
\end{equation}
The observer's four-velocity on the cavity wall is $K^\alpha/\sqrt{\chi_\rmB}$, with time
component $Y_\rmB/(N_\rmB\sqrt{\chi_\rmB})$, and we require $Y_\rmB>0$ so that the
observer is future directed \cite{Hayward:1997jp}. In the areal coordinates of
Ref.~\cite{Kong:2025wms} the same vector is $\partial_t$.

In the gauge $\mathcal A_r=0$, where $\mathcal A_\alpha$ is the electromagnetic vector
potential, Maxwell's equation gives $\mathcal A_t=-Q/(R\sqrt{1+kr^2})$ up to a
function of time that drops out of potential differences. We define the wall
potential as the potential difference between the cavity wall and the marginal sphere,
taken along the curve of constant $t$ and measured by the cavity wall observer,
\begin{equation}
\begin{aligned}
\Phi_\rmB={}&\frac{Y_\rmB\,Q}{N_\rmB\sqrt{\chi_\rmB}}\\
&\times\left[\frac{1}{R_A\sqrt{1+kr_A^2}}-\frac{1}{R_\rmB\sqrt{1+kr_\rmB^2}}\right].
\end{aligned}
\end{equation}
The sign agrees with that of the charged cavity \cite{Braden:1990hw}. Outside the
flat stationary case the value of $\Phi_\rmB$ depends on the path used for the potential difference, so
$\Phi_\rmB$ is used only for the residuals computed in Sect.~\ref{sec:bridge}. In the flat stationary case $\Phi_\rmB$ becomes the
usual cavity potential of Eqs.~\eqref{eq:RNdS-cavity-data}. The wall potential differs from the Coulomb work coefficient $q_A/R_A$ in
Eq.~\eqref{eq:corr-first-law} because $\Phi_\rmB$ is evaluated between two radii and includes
the wall redshift.

The charge inside the cavity wall is the Gauss charge
$q_\rmB\equiv q(r_\rmB)=Q/(1+kr_\rmB^2)^{3/2}$ from
Eq.~\eqref{eq:enclosed-charge}. As wall temperature we use
$T_\rmB=\kappa_A/(2\pi\sqrt{\chi_\rmB})$, as in Sect.~\ref{sec:cavity-data}, with the signed $\kappa_A$ of Sect.~\ref{sec:thermo}.

The cavity wall energy is the Brown--York energy \cite{Brown:1992br}. A spherical section of
the cavity wall has extrinsic curvature trace $\mathcal K=2\sqrt{\chi}/R$ in the untrapped
region. The same steps in the FLRW reference geometry, where
$\chi=1-R^2/R_{\rm H}^2$ by Eq.~\eqref{eq:RH}, give
$\mathcal K_0=2\sqrt{1-R^2/R_{\rm H}^2}/R$. Hence
\begin{equation}
\begin{aligned}
E_\rmB&=\frac{1}{8\pi}\int_{R=R_\rmB}(\mathcal K_0-\mathcal K)\,\dd A\\
&=R_\rmB\left(\sqrt{1-\frac{R_\rmB^2}{R_{\rm H}^2}}-\sqrt{\chi_\rmB}\right),
\end{aligned}
\end{equation}
where $\dd A$ is the area element of the cavity wall, and $R_\rmB<R_{\rm H}$ is needed when
$R_{\rm H}$ is finite. The Brown--York energy depends on the boundary observer and on the
reference subtraction \cite{Booth:1998eh,Booth:1999se}. We use the Kodama observer in
the physical geometry and in the reference geometry, and we match the walls of the two geometries by areal radius at the same cosmological time.

A quasistatic thermodynamic reading of the wall quantities would require them to vary negligibly over the local timescale $|\kappa_A|^{-1}$, and in particular a small ratio $|\dd R_A/\dd t|/(|\kappa_A|R_A)$ (Sect.~\ref{sec:thermo}). The instantaneous identities below, however, follow from variations at fixed $t=t_0$ independently of the rate of motion, requiring only $N>0$, $\chi>0$ and $\rho\geq0$ between the marginal sphere and the wall at $t=t_0$.

Below, $\delta$ is as in Sect.~\ref{sec:bridge}. Take first $k=0$ with $\dot H\neq0$. The cavity wall
quantities $E_\rmB$ and $\chi_\rmB$ are unchanged, since for $k=0$ one still has
$\chi_\rmB=f(R_\rmB)$. The surface gravity $\kappa_A$, however, acquires the extra term $-\dot H/(2H)$ of
Eq.~\eqref{eq:charged-kappa-flat-horizon}. The term
$T_\rmB\,\delta S=\kappa_AR_A\,\delta R_A/\sqrt{\chi_\rmB}$ therefore changes by $-\dot HR_A\,\delta R_A/(2H\sqrt{\chi_\rmB})$, which gives Eq.~\eqref{eq:Hdot-residual}. The quantity $\kappa_\Lambda$ of Eq.~\eqref{eq:kappa-lambda-charged} has no such term, since $8\pi\rho=3H^2$ at $k=0$, in agreement with Eq.~\eqref{eq:shell-first-law}. Holding $H$ fixed in $\delta$ fixes this homogeneous density ($\delta\rho=0$), whereas varying $H$ adds the fluid energy term of Eq.~\eqref{eq:shell-first-law-dH}.

Take next $k\neq0$ at constant $H$, in the neutral case. We work to first order
in $k$ and at leading order in $\epsilon=MH$ and $M/R_\rmB$, with $\ell$ of
Eq.~\eqref{eq:eps-ell} evaluated at $t_0$ and $|\ell|\ll\epsilon$. The wall
term comes first. At fixed $R_\rmB$ the definition of $E_\rmB$ gives
$\delta E_\rmB=-R_\rmB\,(\partial_M\chi)_R\,\delta M/(2\sqrt{\chi_\rmB})$.
Equation~\eqref{eq:response}, with $R=ar/(1+kr^2)$ at this order, then yields
\begin{equation}
\delta E_\rmB\simeq\frac{(1-5kr_\rmB^2)\,\delta M}{(1+kr_\rmB^2)^{5/2}\sqrt{\chi_\rmB}}
\simeq\frac{\delta M}{\sqrt{\chi_\rmB}}\left(1-\frac{15}{2}kr_\rmB^2\right).
\end{equation}
The horizon term is
$T_\rmB\,\delta S=\kappa_AR_A\,\delta R_A/\sqrt{\chi_\rmB}$. Here $R_A\simeq2M$
and $\delta R_A\simeq2\,\delta M$ by Eq.~\eqref{eq:Rs-neutral}, and
$4M\kappa_A\simeq1-\ell/(4\epsilon)$ by Eq.~\eqref{eq:kappa-leading}. The
corrections of order $\ell$ to $R_A$ and to $\delta R_A$ are smaller than $\ell/\epsilon$
and are dropped. Hence
$T_\rmB\,\delta S\simeq[1-\ell/(4\epsilon)]\,\delta M/\sqrt{\chi_\rmB}$, and the
difference $\delta E_\rmB-T_\rmB\,\delta S$ is Eq.~\eqref{eq:k-residual}. When $\ell$ is comparable to
$\epsilon$ the term $\ell/(4\epsilon)$ of Eq.~\eqref{eq:k-residual}
becomes $\ell/[2(\ell+2\epsilon)]$. With charge the $\delta M$ term keeps the same
leading form, and a $\delta Q$ term of order $kr_\rmB^2Q/R_A$ appears.
A repository script evaluates the wall quantities from the exact metric functions and differentiates them numerically at fixed $R_\rmB$. It reproduces Eq.~\eqref{eq:Hdot-residual} to $10^{-18}$ and Eq.~\eqref{eq:k-residual} to within the omitted orders. Most of the remaining difference is the term of second order in $kr_\rmB^2$ of the wall factor $(1-5kr_\rmB^2)(1+kr_\rmB^2)^{-5/2}$, and the rest comes from corrections of order $\epsilon^2$ and $\ell$ to the horizon term. At the same order $4M\cdot2\pi R_A(\rho_A+p_A)\simeq-\ell/(4\epsilon)$, so $4M\kappa_\Lambda\simeq1$ and $\delta E_\rmB-T_\Lambda\,\delta S\simeq-(15/2)kr_\rmB^2\,\delta M/\sqrt{\chi_\rmB}$, the integral of Eq.~\eqref{eq:shell-first-law} at this order. A second script evaluates both sides of Eq.~\eqref{eq:shell-first-law} from the exact metric functions and finds agreement to the working precision for both signs of $k$, with and without charge and with $\dot H\neq0$.

\section{Reduced action of the cavity ensemble}
\label{app:action}
For completeness, this appendix derives the reduced action of Eq.~\eqref{eq:reduced-action} from the
Euclidean Einstein--Maxwell action, with the steps of
Refs.~\cite{York:1986it,Braden:1990hw}. It shows that the conditions imposed on the wall
select $\Omega_\rmB$ of Eq.~\eqref{eq:OmegaB} as the thermodynamic potential.

We consider static, spherically symmetric Euclidean geometries that extend from a horizon
at $R=R_A$ to the cavity wall at $R=R_\rmB$,
\begin{equation}
ds^2=n^2\,d\tau^2+\frac{dR^2}{\chi}+R^2d\Omega^2 .
\label{eq:euclid-metric}
\end{equation}
Here $\tau$ has period $2\pi$, and $n$ and $\chi$ are functions of $R$, with
$\chi=\nabla_\alpha R\,\nabla^\alpha R$ as in Eq.~\eqref{eq:chi}. The vector potential is
taken in the gauge $\mathcal A_R=0$, so it has the single component $\mathcal A_\tau(R)$, and its additive constant is fixed by the horizon condition $\mathcal A_\tau(R_A)=0$ below. The ensemble prescribes three quantities on the
wall. They are the radius $R_\rmB$, the proper length $1/T_\rmB$ of the $\tau$ circle, and
the potential,
\begin{equation}
2\pi n(R_\rmB)=\frac{1}{T_\rmB},
\qquad
\mathcal A_\tau(R_\rmB)=-\frac{i\,\Phi_\rmB}{2\pi T_\rmB}.
\label{eq:wall-data}
\end{equation}
The potential $\mathcal A_\tau$ is imaginary because it continues a real electric
potential. The second condition states that the potential difference between the horizon and the wall
measured by an observer on the wall is $\Phi_\rmB$, as in Sect.~\ref{sec:cavity-data}. On
the horizon both $n$ and $\chi$ vanish. The geometry and the potential are
regular there if $\sqrt{\chi}\,\dd n/\dd R\to1$ and $\mathcal A_\tau(R_A)=0$.

The action is
\begin{equation}
\begin{aligned}
I={}&-\frac{1}{16\pi}\int\dd^4x\,\sqrt{g}\,
\left(\mathcal R-2\Lambda-F_{\alpha\beta}F^{\alpha\beta}\right)\\
&-\frac{1}{8\pi}\int_{\rm wall}\Theta\,\dd\Sigma-I_{\rm dS}.
\end{aligned}
\label{eq:euclid-action}
\end{equation}
Here $g$ is the determinant of the metric and $\mathcal R$ is the Ricci scalar. The trace
of the extrinsic curvature of the wall is $\Theta$, for the normal that points out of the
cavity. The volume element of the wall is $\dd\Sigma$. The term $I_{\rm dS}$ is the sum of the
two integrals evaluated for empty de~Sitter space with the same $R_\rmB$, $T_\rmB$ and
$\Phi_\rmB$. Its potential is constant inside the wall and takes the value prescribed by
the second of Eqs.~\eqref{eq:wall-data}, so its field strength vanishes. The constant is
regular because the $\tau$ circle of empty de~Sitter space does not shrink anywhere inside
the wall. The term $I_{\rm dS}$
depends only on quantities that are held fixed, so it does not affect the variation, and it
sets the action of empty de~Sitter space to zero. The Maxwell part of the action has no
boundary term. The variational principle then holds $\mathcal A_\tau$ fixed on the wall,
which is the condition of fixed wall potential. The data held fixed in the variation are therefore the three wall data, $R_\rmB$ and Eqs.~\eqref{eq:wall-data}, while $n$, $\chi$ and $\mathcal A_\tau$ vary in the interior.

The reduction follows Refs.~\cite{York:1986it,Braden:1990hw} step by step. Its result brings together the grand canonical action with a cosmological constant of Ref.~\cite{Wang:2002nq} and the empty de~Sitter reference of Ref.~\cite{Simovic:2018tdy}, which replaces the flat one. The integrals over $\tau$ and the angles are immediate, and an integration by parts removes the derivatives of $n$. A term $-\pi R_A^2$ arises at the horizon from the regularity condition on $n$, and a term $-R_\rmB\sqrt{\chi(R_\rmB)}/T_\rmB$ remains on the wall. Varying $\mathcal A_\tau$ and $n$ gives the Gauss constraint and the Hamiltonian constraint,
\begin{equation}
\begin{gathered}
\frac{R^2\sqrt{\chi}}{n}\,\frac{\dd\mathcal A_\tau}{\dd R}=-iQ,\\
\frac{\dd(R\chi)}{\dd R}=1-\Lambda R^2-\frac{Q^2}{R^2},
\end{gathered}
\label{eq:constraints}
\end{equation}
where the constant $Q$ is the charge. With $\Lambda=3H^2$ the second constraint integrates to $\chi=f(R)$, the function of Sect.~\ref{sec:cavity-data}. Only these two equations are imposed. The remaining field equation, which determines $n$, is not used. The condition $\chi(R_A)=0$ fixes the constant of integration $M$ as in Eq.~\eqref{eq:dS-mass}, and on the wall $\chi$ takes the value $\chi_\rmB$. With the constraints imposed, the two remaining integrals are equal, and the condition $\mathcal A_\tau(R_A)=0$ with Eqs.~\eqref{eq:wall-data} gives each of them the value $-\Phi_\rmB Q/(2T_\rmB)$ for every function $n$. Empty de~Sitter space has no horizon and $\chi=1-H^2R^2$, so only its wall term remains and $I_{\rm dS}=-R_\rmB\sqrt{1-H^2R_\rmB^2}/T_\rmB$. Altogether
\begin{equation}
\begin{aligned}
I={}&\frac{1}{T_\rmB}\left[R_\rmB\left(\sqrt{1-H^2R_\rmB^2}-\sqrt{\chi_\rmB}\right)
-\Phi_\rmB Q\right]\\
&-\pi R_A^2 ,
\end{aligned}
\label{eq:action-result}
\end{equation}
which is Eq.~\eqref{eq:reduced-action} with $E_\rmB$ and $S$ of
Eqs.~\eqref{eq:RNdS-cavity-data}. The energy $E_\rmB$ thus comes from the wall term of the
action, and the mass parameter $M$ enters only through $\chi_\rmB$.

The reduced action is a function of $R_A$ and $Q$, which the constraints leave free, and of
the wall data. Section~\ref{sec:boundary-law} shows that it is stationary at the black
holes whose $T_\rmB$ and $\Phi_\rmB$, computed from Eqs.~\eqref{eq:RNdS-cavity-data}, equal
the prescribed values. At such a stationary point Eq.~\eqref{eq:action-result} gives
$I=\Omega_\rmB/T_\rmB$, and since the logarithm of the partition
function is $-I$ at a stationary point in the semiclassical approximation \cite{York:1986it}, $\Omega_\rmB$ is the thermodynamic potential of the ensemble. The same value follows when the
Reissner--Nordstr\"om--de~Sitter solution is inserted directly into
Eq.~\eqref{eq:euclid-action}, where $\mathcal R=4\Lambda$ and
$F_{\alpha\beta}F^{\alpha\beta}=-2Q^2/R^4$.

The term $-\Phi_\rmB Q$ of $\Omega_\rmB$ reflects the condition of fixed wall potential. If the
charge is fixed on the wall instead, a Maxwell boundary term must be added to
Eq.~\eqref{eq:euclid-action} \cite{Fernandes:2025vzb}. It cancels the term
$\Phi_\rmB Q/T_\rmB$ of Eq.~\eqref{eq:action-result}. The reduced action is then
$E_\rmB/T_\rmB-S$, and the thermodynamic potential is the Helmholtz free energy
$E_\rmB-T_\rmB S$.

\section{Algebra of the crossing condition}
\label{app:factor}
We derive here Eq.~\eqref{eq:Omega-factor}, the monotonicity of $\Phi_\rmB^2$ and of $T_\rmB$ in $X$, and the sign of the grand potential used in
Sect.~\ref{sec:exact-crossing}. We start with Eq.~\eqref{eq:Omega-factor}. Equation~\eqref{eq:dS-chi}
and the definition $C=\sqrt{\chi_\rmB}/(1-X)$ give
$1-(1-\Phi_\rmB^2)X=D/C^2$. Equation~\eqref{eq:dS-charge} then becomes
\begin{equation}
\frac{Q^2}{R_\rmB^2X}=D-(1-X)C^2 .
\label{eq:Q-of-C}
\end{equation}
With $\sqrt{\chi_\rmB}=(1-X)C$ and Eqs.~\eqref{eq:dS-TB}, the three parts of
$\Omega_\rmB/R_\rmB$ in Eq.~\eqref{eq:crossing-X} are
\begin{equation}
\begin{aligned}
\frac{E_\rmB}{R_\rmB}&=\sqrt{1-\eta}-(1-X)C,\\
\frac{T_\rmB S}{R_\rmB}&=\frac{X-3\eta X^3-Q^2/(R_\rmB^2X)}{4(1-X)C},\\
\frac{\Phi_\rmB Q}{R_\rmB}&=\frac{Q^2}{R_\rmB^2XC}.
\end{aligned}
\end{equation}
We insert Eq.~\eqref{eq:Q-of-C} and collect powers of $C$. The factor $1-X$
cancels because
$X-3\eta X^3+(3-4X)D=(1-X)[3-\eta(3+2X+X^2)]$, and the result is
\begin{equation}
\frac{4C\,\Omega_\rmB}{R_\rmB}=-C^2+4\sqrt{1-\eta}\,C-3+\eta(3+2X+X^2).
\end{equation}
The right-hand side is a quadratic in $C$ with the roots $C_\pm$ of
Eq.~\eqref{eq:exact-crossing}, which gives Eq.~\eqref{eq:Omega-factor}.

Next we show how $\Phi_\rmB^2$ varies along a root. Write
$C_\pm=\sqrt{1-\eta}\,(2\pm z)$ with $z^2=1+\eta X(X+2)/(1-\eta)$, so that
$z>1$ for $\eta>0$ and $z<2$ where $C_->0$. Differentiating
Eq.~\eqref{eq:exact-Phi} gives
\begin{equation}
\frac{\dd\Phi_\rmB^2}{\dd X}
=\pm\frac{2(z\pm1)^2\,\mathcal Z_\pm}{z\,(2\pm z)^3X^2(X+2)^2},
\label{eq:dPhi2dX}
\end{equation}
with $\mathcal Z_\pm=3(z\pm1)^2+(3z^2\pm4z+5)X+(z^2+2)X^2$, which is positive.
Hence $\Phi_\rmB^2$ increases with $X$ on the first root and, for $\eta>0$,
decreases with $X$ on the second root.

We turn to the thermal stability condition for $0<X<1$ and $0<\eta<1$.
Differentiating Eq.~\eqref{eq:dS-TB} at fixed $\Phi_\rmB$ and $\eta$, and only
then imposing the crossing condition, gives
\begin{equation}
\left.
\frac{\partial(T_\rmB R_\rmB)}{\partial X}
\right|_{\Phi_\rmB,\eta,\mathrm{cross}}
=
\frac{\mathcal F_\pm}{2\pi X^3D\,C_\pm},
\label{eq:dTdX-cross}
\end{equation}
where
\begin{equation}
\begin{aligned}
\mathcal F_\pm&=\mathcal G
\pm2\mathcal J\sqrt{(1-\eta)[1+\eta(X^2+2X-1)]},\\
\mathcal J&=3(1-\eta)+3\eta X+\eta X^2,\\
\mathcal G&=6(1-\eta)^2+\eta X\big[12(1-\eta)\\
&\qquad+(5-2\eta)X+3\eta X^2+\eta X^3\big].
\end{aligned}
\label{eq:F-def}
\end{equation}
The quantities $\mathcal J$ and $\mathcal G$ are positive, so $\mathcal F_+>0$. The
product of $\mathcal F_+$ and $\mathcal F_-$ is
\begin{equation}
\begin{aligned}
\mathcal F_+\mathcal F_-={}&\eta^2X^3\big[12(1-\eta)^2+9X
+(22-4\eta)\eta X^2\\
&+(6+9\eta)\eta X^3+6\eta^2X^4+\eta^2X^5\big],
\end{aligned}
\label{eq:F-product}
\end{equation}
which is positive as well, so $\mathcal F_->0$. Since $D>0$ and $C_\pm>0$ on a
crossing, $(\partial T_\rmB/\partial X)_{\Phi_\rmB,\eta}>0$ on the first root and on the second root. At $\eta=0$ the product $\mathcal F_+\mathcal F_-$ vanishes while $\mathcal F_+=12$, so $\mathcal F_-=0$, which is the marginal case of the extremal black holes noted in Sect.~\ref{sec:exact-crossing}.

Finally we fix the sign of $\Omega_\rmB$ away from a crossing, at given
$\Phi_\rmB$ and $\eta>0$. As $X$ varies at these wall data, Eq.~\eqref{eq:cavity-differential} gives $\delta\Omega_\rmB=-S\,\delta T_\rmB$. For
$|\Phi_\rmB|<1/\sqrt{1-\eta}$ both $D$ and $\kappa_A$ are positive on an
interval of $X$ that starts at $X\to0$, where Eq.~\eqref{eq:Omega-factor}
gives $\Omega_\rmB\simeq R_\rmB X[1-(1-\eta)\Phi_\rmB^2]/(4\sqrt{1-\eta})>0$.
At the crossing value $X_{\rm cross}$ the grand potential vanishes and decreases with $X$, because $T_\rmB$
increases with $X$ at the crossing. The grand potential has no other zero, since given $\Phi_\rmB$ and $\eta$ admit at most one crossing (Sect.~\ref{sec:exact-crossing}). Every black hole with $X<X_{\rm cross}$ therefore has $\Omega_\rmB>0$, and every
black hole with $X>X_{\rm cross}$ has $\Omega_\rmB<0$.

A black hole with $X>X_{\rm cross}$ cannot have the wall temperature $T_{\rm cross}$. Suppose that a black hole with $X>X_{\rm cross}$ had $T_\rmB=T_{\rm cross}$, and let $X_1$ be the smallest such value of $X$. Integrating $\delta\Omega_\rmB=-S\,\delta T_\rmB$ by parts in $X$, with
$S=\pi R_\rmB^2X^2$, from $X_{\rm cross}$ to $X_1$ would give
$\Omega_\rmB(X_1)=2\pi R_\rmB^2\int_{X_{\rm cross}}^{X_1}(T_\rmB-T_{\rm cross})\,X\,\dd X>0$, since
$T_\rmB>T_{\rm cross}$ between $X_{\rm cross}$ and $X_1$. The result contradicts $\Omega_\rmB<0$ for $X>X_{\rm cross}$. The black holes with $X>X_{\rm cross}$
therefore all have $T_\rmB>T_{\rm cross}$, and any other black hole
with the wall data of the crossing has $X<X_{\rm cross}$ and positive grand potential.

We now derive the regularity intervals, endpoint limits, and global monotonicity of $T_\rmB(X)$ used in Sect.~\ref{sec:exact-crossing}. Set $P\equiv\Phi_\rmB^2\geq0$ and $W(X)\equiv1-(1-P)X=(1-X)+PX$, which is positive on $(0,1)$. Substituting $Q^2/(R_\rmB^2X^2)=PD/W$ from Eq.~\eqref{eq:dS-charge} into Eq.~\eqref{eq:dS-TB} and factoring $1+X+X^2-3X^3=(1-X)(1+2X+3X^2)$ gives
\begin{equation}
\kappa_A R_\rmB=\frac{(1-X)\,K(X)}{2XW(X)},
\label{eq:kappa-factored}
\end{equation}
with $K(X)\equiv[1-(1-\eta)P]+2\eta PX+3\eta(P-1)X^2$. Dividing by $2\pi\sqrt{\chi_\rmB}=2\pi(1-X)\sqrt{D/W}$ cancels $(1-X)$ identically and yields Eq.~\eqref{eq:TB-exact}.

Regularity ($0<X<1$, $\chi_\rmB>0$, $\kappa_A>0$) is equivalent by Eq.~\eqref{eq:kappa-factored} to $D(X)>0$ and $K(X)>0$. The condition $D(X)>0$ fixes the upper endpoint $X_{\rm high}$ to $1$ for $0\leq\eta\leq1/3$ and to the root $X_{\max}(\eta)=(-1+\sqrt{4/\eta-3})/2$ of $D=0$ for $1/3<\eta<1$. Substituting $\eta=1/(1+X+X^2)$ into $K$ gives
\begin{equation}
K(X_{\max})=\frac{(1+2X_{\max})\,W(X_{\max})}{1+X_{\max}+X_{\max}^2}>0,
\label{eq:K-Xmax}
\end{equation}
while $K(1)=(1-3\eta)-(1-6\eta)P$ and $K(0)=1-(1-\eta)P$. Since $K(X)$ is quadratic in $X$, its sign on $(0,X_{\rm high})$ follows from these endpoint values together with the signs of $K'$ and $K''$. One finds $X_{\rm low}=0$ for $P\leq1/(1-\eta)$ (excluding $\eta=0$, $P=1$), no regular black hole for $P>1/(1-\eta)$ when $\eta=0$ or when $0<\eta<1/6$ and $P\geq(1-3\eta)/(1-6\eta)$, and $X_{\rm low}=X_{\rm ext}\in(0,X_{\rm high})$ with $K(X_{\rm ext})=0$ otherwise (Sect.~\ref{sec:exact-crossing} and Table~\ref{tab:cavity-branches}). At the critical potential $P=1/(1-\eta)$ ($\eta>0$), $K(0)=0$ cancels the $1/X$ factor in Eq.~\eqref{eq:TB-exact} and gives the finite lower limit $\lim_{X\to0^+}T_\rmB R_\rmB=\eta/[2\pi(1-\eta)^{3/2}]\equiv T_0(\eta)R_\rmB$.

To classify turning points of $T_\rmB(X)$, we differentiate $\ln(T_\rmB R_\rmB)$ twice with respect to $X$ at fixed $\eta$ and $P$ (denoted by primes), eliminate $K''$ using the quadratic identity $XK'-K=\tfrac12 K''X^2-[1-(1-\eta)P]$, and impose $T_\rmB'=0$. This yields
\begin{equation}
\left.(\ln T_\rmB)''\right|_{T_\rmB'=0}
=\frac{2\bigl[1-(1-\eta)P\bigr]}{KX^2}+\frac{\eta}{D}+\left(\frac{D'}{2D}-\frac{W'}{2W}\right)^2.
\label{eq:lnT-crit}
\end{equation}
For $P<1/(1-\eta)$, every term is nonnegative and the first is strictly positive, so every interior critical point is a strict local minimum and $T_\rmB(X)$ has at most one critical point on $(0,X_{\rm high})$. Since $T_\rmB\to+\infty$ as $X\to0^+$, $T_\rmB$ has a unique minimum $X_{\min}$ whenever $T_\rmB'>0$ near $X_{\rm high}$ (automatically when $T_\rmB\to+\infty$ at $X_{\rm high}$ or at any crossing by Eq.~\eqref{eq:dTdX-cross}), and decreases strictly otherwise.

Writing $\partial_X(T_\rmB R_\rmB)=N_{\rm dT}/[8\pi X^2(DW)^{3/2}]$ and evaluating its numerator at $X=1$ for $0\leq\eta<1/3$ gives the quadratic
\begin{equation}
N_{\rm dT}(1)=(3-14\eta+24\eta^2)P^2-2(1-3\eta)(2-3\eta)P+(1-3\eta)^2,
\label{eq:N1-quad}
\end{equation}
whose roots are the two turning thresholds
\begin{equation}
P_\mp^{\rm(turn)}(\eta)=\frac{(1-3\eta)\bigl[(2-3\eta)\mp\sqrt{(1-3\eta)(1+5\eta)}\bigr]}{3-14\eta+24\eta^2}.
\label{eq:Pturn}
\end{equation}
Direct substitution of $P=\Phi_\pm^2=(1-3\eta)/C_\pm(1)^2$ into Eq.~\eqref{eq:N1-quad} yields $N_{\rm dT}(1)=4(1-3\eta)^2\mathcal F_\pm(1)/C_\pm(1)^4>0$ for $0<\eta<1/3$ by Eq.~\eqref{eq:F-product}. Since $3-14\eta+24\eta^2>0$, the quadratic $N_{\rm dT}(1)$ is strictly negative at its midpoint $P_{\rm mid}=(P_-^{\rm(turn)}+P_+^{\rm(turn)})/2=(1-3\eta)/R_{\rm mid}$, with $R_{\rm mid}\equiv(3-14\eta+24\eta^2)/(2-3\eta)$. On $0<\eta<1/3$, we have $24\eta-14<0$ and $2-3\eta>1$, so $R_{\rm mid}<3$, while $C_+(1)^2=5-2\eta+4\sqrt{(1-\eta)(1+2\eta)}>9-2\eta>8$. Moreover $C_+(1)C_-(1)=3(1-2\eta)$ gives $C_-(1)^2<9(1-2\eta)^2/8<R_{\rm mid}$, since $8(3-14\eta+24\eta^2)-9(2-3\eta)(1-2\eta)^2=108\eta^3+12\eta^2-13\eta+6>0$ (the quadratic $12\eta^2-13\eta+6$ has discriminant $-119<0$). Thus $C_-(1)^2<R_{\rm mid}<C_+(1)^2$, or $\Phi_+^2<P_{\rm mid}<\Phi_-^2$. Combined with $N_{\rm dT}(1)>0$ at $\Phi_\pm^2$ and $\Phi_-^2<1/(1-\eta)$ from Eq.~\eqref{eq:dPhi2dX}, both roots lie strictly inside $(\Phi_+^2,\Phi_-^2)$, giving
\begin{equation}
0<\Phi_+^2<P_-^{\rm(turn)}(\eta)<P_+^{\rm(turn)}(\eta)<\Phi_-^2<\frac{1}{1-\eta}
\label{eq:Pturn-order}
\end{equation}
for $0<\eta<1/3$ (while at $\eta=0$, $P_-^{\rm(turn)}(0)=1/3$ and $P_+^{\rm(turn)}(0)=1$), placing both crossing intervals in the two branch region $N_{\rm dT}(1)>0$ and the single branch region $P_-^{\rm(turn)}\leq P\leq P_+^{\rm(turn)}$ inside the crossing gap. At either threshold $P=P_\mp^{\rm(turn)}(\eta)$ with $0<\eta<1/3$ (or $P=1/3$ at $\eta=0$), we have $D(1)=1-3\eta>0$, $W(1)=P>0$, and $K(1)=(1-3\eta)-(1-6\eta)P>0$ (automatic for $1/6\leq\eta<1/3$, and following from $P<1/(1-\eta)<(1-3\eta)/(1-6\eta)$ for $0<\eta<1/6$). Hence $\ln(T_\rmB R_\rmB)$ is smooth on $(0,1]$ with $T_\rmB'(1)=0$, so Eq.~\eqref{eq:lnT-crit} applies at $X=1$ as well and yields $(\ln T_\rmB)''|_{X=1}>0$, forcing $T_\rmB'(X)<0$ immediately below $X=1$. Any interior critical point in $(0,1)$ would be a strict local minimum by Eq.~\eqref{eq:lnT-crit} and would require an interior local maximum before returning to $T_\rmB'<0$ near $X=1$, which Eq.~\eqref{eq:lnT-crit} forbids. Therefore $T_\rmB'(X)<0$ on all of $(0,1)$ at $P=P_\mp^{\rm(turn)}(\eta)$, placing both thresholds in the single unstable branch regime $(T_1,\infty)$.

For $P\geq1/(1-\eta)$ with $\eta>0$, substituting $P=1/(1-\eta)+s$ ($s\geq0$) writes $(1-\eta)^2N_{\rm dT}$ as a quadratic in $s$,
\begin{equation}
(1-\eta)^2N_{\rm dT}=X(1-\eta)^2b_2\,s^2+2(1-\eta)b_1\,s+X^2\eta^2b_0>0,
\label{eq:N-supercrit}
\end{equation}
where substituting $1-\eta=D+\eta X(1+X)$ writes the three coefficients in the manifestly positive form
\begin{equation}
\begin{aligned}
b_0&=6(1-\eta)^2+4X+6\eta X^2+3\eta^2X^3,\\
b_2&=3D^2+\eta(4-3\eta)X^2,\\
b_1&=D^3+3\eta X(1+X)D^2+3\eta^2X^3(2+X)D\\
&\qquad+\eta^2X^3(3-\eta)+3\eta^2X^4(1+\eta)\\
&\qquad+6\eta^3X^5+\eta^3X^6.
\end{aligned}
\label{eq:b-coeffs}
\end{equation}
Every term in Eq.~\eqref{eq:b-coeffs} is strictly positive on $0<X<X_{\rm high}$ and $0<\eta<1$ (where $D>0$), so $\partial_X T_\rmB>0$ identically on $(X_{\rm low},X_{\rm high})$ for all $P\geq1/(1-\eta)$.

Finally, we verify $\Omega_\rmB<0$ throughout the critical and supercritical regimes $P\geq1/(1-\eta)$ ($\eta>0$). On the regularity domain $D(X)>0$ with $0<X<1$ and $0<\eta<1$, we have $4(1-\eta)-[1+\eta(X^2+2X-1)]=3D(X)+\eta X(1+2X)>0$, so $0<C_-(X,\eta)<C_+(X,\eta)$. By Eq.~\eqref{eq:dPhi2dX}, the second crossing root $\Phi_{\rm B,-}^2(X,\eta)$ decreases strictly with $X$ from $1/(1-\eta)$ as $X\to0^+$, so $\Phi_{\rm B,-}^2(X,\eta)<1/(1-\eta)\leq P$ for every $X\in(0,X_{\rm high})$. Since $C=\sqrt{D(X)/[1-X+PX]}$ decreases strictly with $P$ at fixed $(X,\eta)$ and equals $C_-(X,\eta)$ at $P=\Phi_{\rm B,-}^2(X,\eta)$, every regular black hole with $P\geq1/(1-\eta)$ satisfies $0<C<C_-<C_+$, and Eq.~\eqref{eq:Omega-factor} immediately gives $\Omega_\rmB<0$ across $(X_{\rm low},X_{\rm high})$.

A script in the repository verifies Eqs.~\eqref{eq:Omega-factor}, \eqref{eq:dPhi2dX}, \eqref{eq:dTdX-cross} and \eqref{eq:F-product} symbolically, and the positivity of $\mathcal J$, $\mathcal G$, $\mathcal F_\pm$ and $\mathcal Z_\pm$ on $0<X<1$, $0<\eta<1$, as well as Eqs.~\eqref{eq:TB-exact}, \eqref{eq:T1}, and \eqref{eq:kappa-factored}--\eqref{eq:b-coeffs}.

\section[Proposition 1 in a comoving chart]{Proposition~\ref{prop:merger} in a comoving chart}
\label{app:chart}
In this appendix we derive the first statement of Proposition~\ref{prop:merger} from two components of the Einstein equations in an explicit chart. Assumption~(i) lets us write the metric as
\begin{equation}
ds^2=-e^{2\nu}dt^2+e^{2\lambda}dr^2+R^2d\Omega^2,
\label{eq:chart}
\end{equation}
where $\nu$, $\lambda$ and the areal radius $R$ are functions of $t$ and $r$, an overdot denotes $\partial_t$ and a prime denotes $\partial_r$. This is the comoving chart of Ref.~\cite{Stephani:2003tm}, Sect.~16.2 (in this appendix only, $\lambda$ denotes the radial metric function of Ref.~\cite{Stephani:2003tm} rather than the charge variable of Sect.~\ref{sec:charged}). The curved McVittie metric has this form with $e^\nu=N$, $e^\lambda=B$ and $R=Br$. In this chart Eq.~\eqref{eq:chi} and the Misner--Sharp energy read
\begin{equation}
\chi=e^{-2\lambda}R'^2-e^{-2\nu}\dot R^2,
\qquad
2E_{\rm MS}=R(1-\chi).
\label{eq:chart-chi}
\end{equation}
We use two components of the Einstein tensor,
\begin{align}
G_{tr}&=-\frac{2}{R}\left(\dot R'-\nu'\dot R-\dot\lambda R'\right),
\label{eq:chart-Gtr}\\
-G^t{}_t&=\frac{1-\chi}{R^2}-\frac{2e^{-2\lambda}}{R}\left(R''-\lambda'R'\right)+\frac{2e^{-2\nu}}{R}\dot\lambda\dot R .
\label{eq:chart-Gtt}
\end{align}
Equations~\eqref{eq:chart-Gtr} and~\eqref{eq:chart-Gtt} correspond respectively to Eqs.~(15.6d) (through $G^t{}_r=-e^{-2\nu}G_{tr}$) and~(15.6a) of Ref.~\cite{Stephani:2003tm} for spherical orbits.

Differentiating Eq.~\eqref{eq:chart-chi} in $r$ gives
\begin{equation}
2E_{\rm MS}'=R'(1-\chi)+2R\left[e^{-2\nu}\dot R\left(\dot R'-\nu'\dot R\right)-e^{-2\lambda}R'\left(R''-\lambda'R'\right)\right].
\label{eq:chart-dEMS-raw}
\end{equation}
Comparing this with $R^2R'(-G^t{}_t)$ from Eq.~\eqref{eq:chart-Gtt}, the terms with $R''$ and $\lambda'$ agree, and the difference is $2Re^{-2\nu}\dot R(\dot R'-\nu'\dot R-\dot\lambda R')$, which by Eq.~\eqref{eq:chart-Gtr} equals $-R^2e^{-2\nu}\dot R\,G_{tr}$. With $G^t{}_r=-e^{-2\nu}G_{tr}$ this gives
\begin{equation}
2E_{\rm MS}'=R^2\left(-G^t{}_t\,R'+G^t{}_r\,\dot R\right),
\label{eq:chart-identity}
\end{equation}
which is Eq.~(15.7b) of Ref.~\cite{Stephani:2003tm} and holds as an identity for every metric of the form~\eqref{eq:chart}, with no field equation used.

We now apply the field equations: $G^t{}_t=-8\pi\rho_{\rm tot}$, where $\rho_{\rm tot}$ is the density measured by observers with four-velocity $e^{-\nu}\partial_t$, and $G^t{}_r=8\pi T^t{}_r=0$ by assumption~(ii), which reduces Eq.~\eqref{eq:chart-identity} to $E_{\rm MS}'=4\pi\rho_{\rm tot}R^2R'$ (without assumption~(ii), a flux term $4\pi R^2T^t{}_r\dot R$ would remain). On a marginal sphere $2E_{\rm MS}=R$, so
\begin{equation}
\partial_r\chi\big|_A=\frac{R'_A}{R_A}\left(1-8\pi\rho_{{\rm tot},A}R_A^2\right).
\label{eq:chart-dchi}
\end{equation}
By assumption~(iii) the prefactor is nonzero, so $\partial_r\chi=0$ holds if and only if $8\pi\rho_{{\rm tot},A}R_A^2=1$. The bracket equals $2R_A\kappa_\Lambda$, which gives Eq.~\eqref{eq:dchi-kappa}.

The pressures do not appear because we use only $T^t{}_t$ and $T^t{}_r$, so the result holds for an anisotropic source and for the charged solution with the total density in place of the fluid density. Equations~(15.6) and~(15.7) of Ref.~\cite{Stephani:2003tm} hold for any source, whereas Eqs.~(16.21) assume a perfect fluid at rest in the chart, so the charged case relies only on Sect.~15.1 of Ref.~\cite{Stephani:2003tm}. For the curved McVittie metric, Eqs.~\eqref{eq:chart-Gtr} and~\eqref{eq:chart-Gtt} yield $G_{tr}=0$ and $-G^t{}_t=8\pi\rho$, matching Eq.~\eqref{eq:rho-p}.

For the slice of constant $t$, with unit normal $u=e^{-\nu}\partial_t$, the components $-G^t{}_t=G_{ab}u^au^b$ and $G_{tr}$ are the Hamiltonian and momentum constraints, so the first statement of Proposition~\ref{prop:merger} depends only on the energy density and radial energy flux on that slice and not on the evolution equations carrying the pressures. In fact, the chart~\eqref{eq:chart} is not needed for this conclusion. Take any spherically symmetric slice (with or without a $dt\,dr$ metric term) with future unit normal $u$ and outward unit radial tangent $e_r$. Define the energy density $\rho_{\rm tot}=T_{ab}u^au^b$ and outward radial energy flux $F=-T_{ab}u^ae_r^b$ measured by normal observers, together with $U_R=u^a\nabla_aR$ and $\Gamma=e_r^a\nabla_aR\neq0$. Contracting with $e_r^a$ the identity $\nabla_aE_{\rm MS}=4\pi R^2(T_a{}^b-\delta_a{}^bT_c{}^c)\nabla_bR$ of Ref.~\cite{Hayward:1997jp}, where $T_c{}^c$ is the trace over the $(t,r)$ plane, gives
\begin{equation}
e_r^a\nabla_aE_{\rm MS}=4\pi R^2\left(\Gamma\rho_{\rm tot}+U_RF\right).
\label{eq:chart-flux-EMS}
\end{equation}
For $F=0$ in the chart~\eqref{eq:chart} this reproduces $E_{\rm MS}'=4\pi\rho_{\rm tot}R^2R'$. On a marginal sphere $2E_{\rm MS}=R$, and a double zero of $\chi$ along the slice satisfies
\begin{equation}
8\pi R_A^2\left(\rho_{\rm tot}+F\,\frac{U_R}{\Gamma}\right)_A=1 .
\label{eq:chart-flux}
\end{equation}
Under assumption~(i) the observers at fixed $r$ are normal to the slice, and under assumption~(ii) $F=0$. On any marginal sphere with $U_R=\Gamma$ (which reduces to the branch $Y=HR$ in the chart~\eqref{eq:chart}), Eq.~\eqref{eq:chart-flux} becomes $8\pi R_A^2T_{ab}u^al_{\rm in}^b=1$, with $l_{\rm in}=u-e_r$ the ingoing null direction whose expansion vanishes there (and on the opposite branch $U_R=-\Gamma$, $l_{\rm in}$ is replaced by $l_{\rm out}=u+e_r$).

\section{Charged double-root uniqueness and root counting}
\label{app:charged-uniqueness}
We outline here the analytic proof of charged merger uniqueness for $\Omega_k\leq1$ and the exact zero count of $Y-HR$ on the branch $Y=HR$ for $\Omega_k<1$, $H>0$, and mass variations at fixed charge-to-mass ratio $0\leq|Q|/M\leq1$. Set $c\equiv1-Q^2/M^2\in[0,1]$ and $\gamma\equiv\sqrt{c}$, so the regular chart region $1+kr^2>0$, $N>0$ has $0<\mu<1/\gamma$ for $c>0$ and $0<\mu<\infty$ for $c=0$.

Dropping the subscript $A$ on $\mu_A$, Eq.~\eqref{eq:turn-charged} reads $\Xi^2(1+kr_A^2)^2=S^2$ (in this appendix only, $S$ denotes this square root rather than the horizon entropy), where
\begin{equation}
S(\mu,c)\equiv\sqrt{2\mu\,[3c\mu^2+2(1+2c)\mu+3]}>0.
\label{eq:appK-S}
\end{equation}
Since $1+kr_A^2>0$, the unique branch is $1+kr_A^2=S/\Xi$. Using $N+1=2(1+\mu)/\Xi$, the factor $\Xi$ cancels from $Y_A=(N-kr_A^2)/(1+kr_A^2)=[2(1+\mu)-S]/S$. Reconstructing $aHr_A=[2(1+\mu)-S]/\Xi^2$ from $HR_A=Y_A$ rewrites Eq.~\eqref{eq:Mc-charged} directly in terms of $\mu$ and $S$,
\begin{equation}
\Omega_k=\frac{4\Xi^3(\Xi-S)}{[2(1+\mu)-S]^2},
\qquad
M_cH=\frac{2\mu\,[2(1+\mu)-S]}{\Xi^{3/2}S^{1/2}},
\label{eq:appK-param}
\end{equation}
where $M_cH$ denotes $MH$ along the curve and gives the physical critical mass on the merger segment. The condition $Y_A>0$ is $2(1+\mu)>S$, which is equivalent to the cubic of Eq.~\eqref{eq:merger-end-charged} being negative. For $c=0$ this holds on all of $(0,\infty)$ (setting $\mu_{\rm end}(0)=\infty$). For $c\in(0,1]$, Descartes' rule of signs (one sign change) together with opposite signs at $\mu=0$ and $\mu=1/\gamma$ yields a unique positive root $\mu_{\rm end}(c)\in[2/3,1/\gamma)$, so the admissible curve $Y_A>0$ is the single interval $0<\mu<\mu_{\rm end}(c)$.

To analyze the shape of this curve, we compute $\partial_r^2(Y-HR)|_A$ at fixed spacetime parameters along $Y=HR$ and Eq.~\eqref{eq:turn-charged}, and differentiate $\Omega_k$ and $M_cH$ of Eq.~\eqref{eq:appK-param} with respect to $\mu$, reducing powers of $S^2$ via Eq.~\eqref{eq:appK-S}. All three quantities factor through the single expression
\begin{equation}
\begin{aligned}
L(\mu,c)\equiv{}&15c^2\mu^4+(24c^2+30c)\mu^3+(56c+16)\mu^2\\
&+(8c+34)\mu+9-4\big[3c\mu^2+2(1+2c)\mu+3\big]S,
\end{aligned}
\label{eq:appK-L}
\end{equation}
according to the exact factorizations
\begin{equation}
\begin{aligned}
r_A^2\,\partial_r^2(Y-HR)\big|_A&=\frac{2\mu\,L}{S^3},\\
\frac{\dd\Omega_k}{\dd\mu}&=\frac{4\Xi^2\,[S-2\mu(1+c\mu)]\,L}{S\,[2(1+\mu)-S]^3},\\
\frac{\dd(M_cH)}{\dd\mu}&=\frac{\mu\,[2(1+\mu)+S]\,L}{\Xi^{5/2}S^{5/2}}.
\end{aligned}
\label{eq:appK-factors}
\end{equation}
Every prefactor on $(0,\mu_{\rm end}(c))$ is strictly positive, since $2(1+\mu)-S>0$ by $Y_A>0$ and $S-2\mu(1+c\mu)>0$ throughout the regular region $c\mu^2<1$ by $S^2-4\mu^2(1+c\mu)^2=2\mu[(3-c\mu^2)+2c\mu(2-c\mu^2)]>0$. Thus $\partial_r^2(Y-HR)|_A$, $\dd\Omega_k/\dd\mu$, and $\dd(M_cH)/\dd\mu$ share the exact sign of $L$ everywhere on $(0,\mu_{\rm end}(c))$, and dividing the two derivatives cancels $L$ to give $\dd(M_cH)/\dd\Omega_k>0$ along the merger segment.

Since both the polynomial and $S$ parts of $L$ are positive, multiplying $L$ by its conjugate eliminates $S$ without adding spurious roots and yields the polynomial $\mathcal H(\mu,c)$,
\begin{equation}
\begin{aligned}
\mathcal H(\mu,c)={}&225c^4\mu^8+36c^3(20c+1)\mu^7\\
&+12c^2(48c^2-28c-29)\mu^6\\
&-12c(140c^2+171c+16)\mu^5\\
&-2c(832c^2+2233c+580)\mu^4\\
&-4(820c^2+649c+16)\mu^3\\
&+4(16c^2-476c-71)\mu^2+36(4c-7)\mu+81.
\end{aligned}
\label{eq:appK-H}
\end{equation}
For $c=0$, $\mathcal H(\mu,0)=-64\mu^3-284\mu^2-252\mu+81$ has one sign change and hence a unique simple positive root $\mu_*(0)\simeq0.24815$. For every $c\in(0,1]$, the coefficients of $\mu^8$, $\mu^7$, and $\mu^0$ are positive while those of $\mu^6$ through $\mu^1$ are strictly negative, giving two sign changes and at most two positive roots counted with multiplicity. At $\mu=\mu_{\rm end}(c)$, substituting $S=2(1+\mu_{\rm end})$ and $c=(\mu_{\rm end}+2)/[\mu_{\rm end}^2(3\mu_{\rm end}+4)]$ gives $L(\mu_{\rm end},c)=-12(\mu_{\rm end}+1)^3(3\mu_{\rm end}+8)/[\mu_{\rm end}(3\mu_{\rm end}+4)^2]<0$, hence $\mathcal H(\mu_{\rm end},c)<0$. Together with $\mathcal H(0,c)=81>0$ and $\mathcal H(\infty,c)=+\infty$, the intermediate value theorem and Descartes' rule isolate a unique simple root $\mu_*(c)\in(0,\mu_{\rm end}(c))$. At $\mu_*$, the curve slope $\dd(kr_A^2)/\dd\mu$ matches the fixed-spacetime radial slope $-2kr_A^2(1+kr_A^2)/\mu$, so the third radial derivative is proportional to $-L'(\mu_*,c)>0$, confirming exact third-order multiplicity.

As $\mu\to0^+$, Eq.~\eqref{eq:appK-param} gives $\Omega_k\to1$. Since $\dd\Omega_k/\dd\mu$ has the sign of $L$, $\Omega_k$ rises strictly above $1$ across the nonmerger segment $(0,\mu_*]$ (where $\partial_r^2(Y-HR)\geq0$) and decreases strictly from above $1$ to $-\infty$ along the merger segment $(\mu_*,\mu_{\rm end})$ (where $\partial_r^2(Y-HR)<0$, with $\Omega_k\sim-64\mu^3$ and $M_cH\sim1/(4\mu)$ as $\mu\to\infty$ at $c=0$). Every background with $\Omega_k\leq1$ therefore meets the curve at a unique merger sphere fixing a unique critical mass $M_c>0$.

Finally, fix a background with $\Omega_k<1$ and $H>0$, and vary $M\in(0,\infty)$ at fixed $Q/M$. At the inner boundary of the regular region $N>0$, one has $Y-HR\to-MH<0$ as $r\to0^+$ for $c=0$, while at $N=0$ for $c>0$ one has $(1+kr^2)(Y-HR)=-kr^2-aHr\Xi<0$, manifestly for $k\geq0$ and via $\sqrt{|k|}\,r<1$, $aH>2\sqrt{|k|}$, and $\Xi\geq1$ for $k<0$. Using $N\leq1$ and $\Xi\geq1+2\mu$ throughout the regular region gives the uniform outer bound
\begin{equation}
(1+kr^2)(Y-HR)<(1-kr^2-aHr)-MH\sqrt{1+kr^2}.
\label{eq:appK-outer}
\end{equation}
For $\Omega_k<1$, $1-kr^2-aHr$ has a unique simple zero $r_{\rm H}$ in the chart, stays at most $1$ on $(0,r_{\rm H}]$, and is nonpositive beyond $r_{\rm H}$. Every zero therefore satisfies $r<r_{\rm H}$ independently of $M$, and no zeros survive at sufficiently large $M$ (for $k>0$ and $c>0$, the regular region itself becomes empty once $M\geq2a/(\gamma\sqrt{k})>M_c$). Continuity and boundary negativity keep zeros in a locally uniform compact interior subinterval, so the implicit function theorem keeps the zero count constant away from $M_c$ (hence $0$ for all $M>M_c$, which also excludes any extra simple zero at $M=M_c$), while Eq.~\eqref{eq:dGdmu-charged} and $\partial_r^2(Y-HR)|_c<0$ make $M=M_c$ a nondegenerate fold splitting the unique local maximum into exactly two simple zeros for every $0<M<M_c$. A repository script verifies the algebraic identities symbolically.

\bibliographystyle{elsarticle-num}
\bibliography{refs-new}

@article{Abdusattar:2022bpg,
    author = "Abdusattar, Haximjan and Kong, Shi-Bei and Yin, Yihao and Hu, Ya-Peng",
    title = "{The Hawking-Page-like phase transition from FRW spacetime to McVittie black hole}",
    eprint = "2203.10868",
    archivePrefix = "arXiv",
    primaryClass = "gr-qc",
    doi = "10.1088/1475-7516/2022/08/060",
    journal = "JCAP",
    volume = "2022",
    number = "08",
    pages = "060",
    year = "2022"
}

@article{Gurses:2019ilr,
    author = "G{\"u}rses, Metin and Heydarzade, Yaghoub",
    title = "{New Classes of Spherically Symmetric, Inhomogeneous Cosmological Models}",
    eprint = "1905.04133",
    archivePrefix = "arXiv",
    primaryClass = "gr-qc",
    doi = "10.1103/PhysRevD.100.064048",
    journal = "Phys. Rev. D",
    volume = "100",
    number = "6",
    pages = "064048",
    year = "2019"
}

@article{Hayward:1997jp,
    author = "Hayward, Sean A.",
    title = "{Unified first law of black hole dynamics and relativistic thermodynamics}",
    eprint = "gr-qc/9710089",
    archivePrefix = "arXiv",
    doi = "10.1088/0264-9381/15/10/017",
    journal = "Class. Quant. Grav.",
    volume = "15",
    pages = "3147--3162",
    year = "1998"
}

@article{Lake:2011ni,
    author = "Lake, Kayll and Abdelqader, Majd",
    title = "{More on McVittie's Legacy: A Schwarzschild - de Sitter black and white hole embedded in an asymptotically $\Lambda$CDM cosmology}",
    eprint = "1106.3666",
    archivePrefix = "arXiv",
    primaryClass = "gr-qc",
    doi = "10.1103/PhysRevD.84.044045",
    journal = "Phys. Rev. D",
    volume = "84",
    pages = "044045",
    year = "2011"
}

@article{Kong:2025wms,
    author = "Kong, Shi-Bei and Wang, Yu-Ke and Zhu, Zhen-Bin",
    title = "{Temperature of McVittie black holes in cavities}",
    eprint = "2509.00407",
    archivePrefix = "arXiv",
    primaryClass = "gr-qc",
    doi = "10.1016/j.physletb.2026.140850",
    journal = "Phys. Lett. B",
    volume = "880",
    pages = "140850",
    year = "2026"
}

@article{Simovic:2018tdy,
    author = "Simovic, Fil and Mann, Robert B.",
    title = "{Critical Phenomena of Charged de Sitter Black Holes in Cavities}",
    eprint = "1807.11875",
    archivePrefix = "arXiv",
    primaryClass = "gr-qc",
    doi = "10.1088/1361-6382/aaf445",
    journal = "Class. Quant. Grav.",
    volume = "36",
    number = "1",
    pages = "014002",
    year = "2019"
}

@book{Faraoni:2015ula,
  author    = {Faraoni, Valerio},
  title     = {Cosmological and Black Hole Apparent Horizons},
  series    = {Lecture Notes in Physics},
  volume    = {907},
  publisher = {Springer},
  address   = {Cham},
  year      = {2015},
  doi       = {10.1007/978-3-319-19240-6}
}

@article{Ashtekar:2025wnu,
    author = "Ashtekar, Abhay and Krishnan, Badri",
    title = "{Quasi-local black hole horizons: recent advances}",
    eprint = "2502.11825",
    archivePrefix = "arXiv",
    primaryClass = "gr-qc",
    doi = "10.1007/s41114-025-00061-4",
    journal = "Living Rev. Rel.",
    volume = "28",
    number = "1",
    pages = "8",
    year = "2025"
}

@article{Fernandes:2025vzb,
    author = "Fernandes, Tiago V. and Lemos, Jos{\'e} P. S.",
    title = {{Canonical ensemble of a d-dimensional Reissner-Nordstr{\"o}m black hole in a cavity}},
    eprint = "2504.15339",
    archivePrefix = "arXiv",
    primaryClass = "hep-th",
    doi = "10.1103/PhysRevD.111.104027",
    journal = "Phys. Rev. D",
    volume = "111",
    number = "10",
    pages = "104027",
    year = "2025"
}

@article{Kustaanheimo:1948qvist,
  author  = {Kustaanheimo, P. E. and Qvist, B.},
  title   = {A note on some general solutions of the {E}instein field equations in a spherically symmetric world},
  journal = {Soc. Sci. Fenn. Comment. Phys.-Math.},
  volume  = {13},
  pages   = {1},
  year    = {1948},
  note    = {No.~16, reprinted in Gen. Rel. Grav. \textbf{30}, 663 (1998)}
}

@article{ElMoumni:2022wjk,
    author = "El Moumni, Hasan and Khalloufi, Jamal",
    title = "{Nonlinear-Maxwell-Yukawa de-Sitter black hole thermodynamics in a cavity: II - Grand canonical ensemble}",
    doi = "10.1016/j.nuclphysb.2022.115731",
    journal = "Nucl. Phys. B",
    volume = "977",
    pages = "115731",
    year = "2022"
}

@article{Glass:1976mashhoon,
  author  = {Glass, E. N. and Mashhoon, B.},
  title   = {On a Spherical Star System with a Collapsed Core},
  journal = {Astrophys. J.},
  volume  = {205},
  pages   = {570--577},
  year    = {1976},
  doi     = {10.1086/154313}
}

@article{Nandra:2011ug,
    author = "Nandra, Roshina and Lasenby, Anthony N. and Hobson, Michael P.",
    title = "{The effect of a massive object on an expanding universe}",
    eprint = "1104.4447",
    archivePrefix = "arXiv",
    primaryClass = "gr-qc",
    doi = "10.1111/j.1365-2966.2012.20618.x",
    journal = "Mon. Not. Roy. Astron. Soc.",
    volume = "422",
    pages = "2931--2944",
    year = "2012"
}

@article{Hayward:1994bu,
    author = "Hayward, Sean A.",
    title = "{Gravitational energy in spherical symmetry}",
    eprint = "gr-qc/9408002",
    archivePrefix = "arXiv",
    doi = "10.1103/PhysRevD.53.1938",
    journal = "Phys. Rev. D",
    volume = "53",
    pages = "1938--1949",
    year = "1996"
}

@article{Hayward:1993wb,
    author = "Hayward, S. A.",
    title = "{General laws of black hole dynamics}",
    eprint = "gr-qc/9303006",
    archivePrefix = "arXiv",
    doi = "10.1103/PhysRevD.49.6467",
    journal = "Phys. Rev. D",
    volume = "49",
    pages = "6467--6474",
    year = "1994"
}

@article{Hayward:2008jq,
    author = "Hayward, S. A. and Di Criscienzo, R. and Vanzo, L. and Nadalini, M. and Zerbini, S.",
    title = "{Local Hawking temperature for dynamical black holes}",
    eprint = "0806.0014",
    archivePrefix = "arXiv",
    primaryClass = "gr-qc",
    doi = "10.1088/0264-9381/26/6/062001",
    journal = "Class. Quant. Grav.",
    volume = "26",
    pages = "062001",
    year = "2009"
}

@article{Cai:2006rs,
    author = "Cai, Rong-Gen and Cao, Li-Ming",
    title = "{Unified first law and thermodynamics of apparent horizon in FRW universe}",
    eprint = "gr-qc/0611071",
    archivePrefix = "arXiv",
    doi = "10.1103/PhysRevD.75.064008",
    journal = "Phys. Rev. D",
    volume = "75",
    pages = "064008",
    year = "2007"
}

@article{DiCriscienzo:2007pcr,
    author = "Di Criscienzo, R. and Nadalini, M. and Vanzo, L. and Zerbini, S. and Zoccatelli, G.",
    title = "{On the Hawking radiation as tunneling for a class of dynamical black holes}",
    eprint = "0707.4425",
    archivePrefix = "arXiv",
    primaryClass = "hep-th",
    doi = "10.1016/j.physletb.2007.10.005",
    journal = "Phys. Lett. B",
    volume = "657",
    pages = "107--111",
    year = "2007"
}

@article{Simovic:2019zgb,
    author = "Simovic, Fil and Mann, Robert B.",
    title = "{Critical Phenomena of Born-Infeld-de Sitter Black Holes in Cavities}",
    eprint = "1904.04871",
    archivePrefix = "arXiv",
    primaryClass = "gr-qc",
    doi = "10.1007/JHEP05(2019)136",
    journal = "JHEP",
    volume = "2019",
    number = "05",
    pages = "136",
    year = "2019"
}

@article{Tolman:1930zza,
    author = "Tolman, Richard C.",
    title = "{On the Weight of Heat and Thermal Equilibrium in General Relativity}",
    doi = "10.1103/PhysRev.35.904",
    journal = "Phys. Rev.",
    volume = "35",
    pages = "904--924",
    year = "1930"
}

@article{Tolman:1930ona,
    author = "Tolman, Richard and Ehrenfest, Paul",
    title = "{Temperature Equilibrium in a Static Gravitational Field}",
    doi = "10.1103/PhysRev.36.1791",
    journal = "Phys. Rev.",
    volume = "36",
    number = "12",
    pages = "1791--1798",
    year = "1930"
}

@article{Booth:1998eh,
    author = "Booth, I. S. and Mann, Robert B.",
    title = "{Moving observers, nonorthogonal boundaries, and quasilocal energy}",
    eprint = "gr-qc/9810009",
    archivePrefix = "arXiv",
    doi = "10.1103/PhysRevD.59.064021",
    journal = "Phys. Rev. D",
    volume = "59",
    pages = "064021",
    year = "1999"
}

@article{Booth:1999se,
    author = "Booth, I. S. and Mann, Robert B.",
    title = "{Static and infalling quasilocal energy of charged and naked black holes}",
    eprint = "gr-qc/9907072",
    archivePrefix = "arXiv",
    doi = "10.1103/PhysRevD.60.124009",
    journal = "Phys. Rev. D",
    volume = "60",
    pages = "124009",
    year = "1999"
}

@article{Ellis:1977pj,
    author = "Ellis, G. F. R. and Schmidt, B. G.",
    title = "{Singular space-times}",
    doi = "10.1007/BF00759240",
    journal = "Gen. Rel. Grav.",
    volume = "8",
    pages = "915--953",
    year = "1977"
}

@article{Lemos:2024sjs,
    author = "Lemos, Jos{\'e} P. S. and Zaslavskii, Oleg B.",
    title = "{Hot spaces with positive cosmological constant in the canonical ensemble: de Sitter solution, Schwarzschild{\textendash}de Sitter black hole, and Nariai universe}",
    eprint = "2402.05166",
    archivePrefix = "arXiv",
    primaryClass = "hep-th",
    doi = "10.1103/PhysRevD.109.084016",
    journal = "Phys. Rev. D",
    volume = "109",
    number = "8",
    pages = "084016",
    year = "2024"
}

@article{Faraoni:2007gq,
    author = "Faraoni, Valerio",
    title = "{The Hawking temperature of expanding cosmological black holes}",
    eprint = "0710.2122",
    archivePrefix = "arXiv",
    primaryClass = "gr-qc",
    doi = "10.1103/PhysRevD.76.104042",
    journal = "Phys. Rev. D",
    volume = "76",
    pages = "104042",
    year = "2007"
}

@article{Hernandez:1966zia,
    author = "Hernandez, Walter C. and Misner, Charles W.",
    title = "{Observer Time as a Coordinate in Relativistic Spherical Hydrodynamics}",
    doi = "10.1086/148525",
    journal = "Astrophys. J.",
    volume = "143",
    pages = "452",
    year = "1966"
}

@article{Misner:1964je,
    author = "Misner, Charles W. and Sharp, David H.",
    title = "{Relativistic equations for adiabatic, spherically symmetric gravitational collapse}",
    doi = "10.1103/PhysRev.136.B571",
    journal = "Phys. Rev.",
    volume = "136",
    pages = "B571--B576",
    year = "1964"
}

@book{Krasinski:1997yxj,
    author = "Krasi{\'n}ski, Andrzej",
    title = "{Inhomogeneous cosmological models}",
    isbn = "978-0-511-88754-3, 978-0-521-48180-9, 978-0-521-03017-5",
    publisher = "Cambridge Univ. Press",
    address = "Cambridge, UK",
    year = "1997",
    doi = "10.1017/CBO9780511721694"
}

@article{Wang:2002nq,
    author = "Wang, B. B. and Huang, C. G.",
    title = "{Thermodynamics of Reissner-Nordstr{\"o}m-de Sitter black hole in York's formalism}",
    doi = "10.1088/0264-9381/19/9/311",
    journal = "Class. Quant. Grav.",
    volume = "19",
    pages = "2491--2502",
    year = "2002"
}

@article{Fernandes:2023byx,
    author = "Fernandes, Tiago V. and Lemos, Jos{\'e} P. S.",
    title = {{Grand canonical ensemble of a d-dimensional Reissner-Nordstr{\"o}m black hole in a cavity}},
    eprint = "2309.12388",
    archivePrefix = "arXiv",
    primaryClass = "hep-th",
    doi = "10.1103/PhysRevD.108.084053",
    journal = "Phys. Rev. D",
    volume = "108",
    number = "8",
    pages = "084053",
    year = "2023"
}

@misc{Lepe:2026hng,
    author = "Lepe, Samuel and Saavedra, Joel",
    title = "{Does spatial curvature generate new thermodynamic criticality at the FLRW apparent horizon?}",
    eprint = "2609.04572",
    archivePrefix = "arXiv",
    primaryClass = "gr-qc",
    month = "9",
    year = "2026"
}

@article{Carlip:2003ne,
    author = "Carlip, Steven and Vaidya, S.",
    title = "{Phase transitions and critical behavior for charged black holes}",
    eprint = "gr-qc/0306054",
    archivePrefix = "arXiv",
    reportNumber = "UCD-2003-07",
    doi = "10.1088/0264-9381/20/16/319",
    journal = "Class. Quant. Grav.",
    volume = "20",
    pages = "3827--3838",
    year = "2003"
}

@article{Kodama:1979vn,
    author = "Kodama, Hideo",
    title = "{Conserved Energy Flux for the Spherically Symmetric System and the Back Reaction Problem in the Black Hole Evaporation}",
    reportNumber = "KUNS-506",
    doi = "10.1143/PTP.63.1217",
    journal = "Prog. Theor. Phys.",
    volume = "63",
    pages = "1217-1228",
    year = "1980"
}

@article{Booth:2006bn,
    author = "Booth, Ivan and Fairhurst, Stephen",
    title = "{Isolated, slowly evolving, and dynamical trapping horizons: Geometry and mechanics from surface deformations}",
    eprint = "gr-qc/0610032",
    archivePrefix = "arXiv",
    doi = "10.1103/PhysRevD.75.084019",
    journal = "Phys. Rev. D",
    volume = "75",
    pages = "084019",
    year = "2007"
}

@article{Booth:2003ji,
    author = "Booth, Ivan and Fairhurst, Stephen",
    title = "{The First law for slowly evolving horizons}",
    eprint = "gr-qc/0307087",
    archivePrefix = "arXiv",
    doi = "10.1103/PhysRevLett.92.011102",
    journal = "Phys. Rev. Lett.",
    volume = "92",
    pages = "011102",
    year = "2004"
}

@article{daSilva:2012nh,
    author = "da Silva, Alan M. and Fontanini, Michele and Guariento, Daniel C.",
    title = "{How the expansion of the universe determines the causal structure of McVittie spacetimes}",
    eprint = "1212.0155",
    archivePrefix = "arXiv",
    primaryClass = "gr-qc",
    doi = "10.1103/PhysRevD.87.064030",
    journal = "Phys. Rev. D",
    volume = "87",
    number = "6",
    pages = "064030",
    year = "2013"
}

@article{Kubiznak:2012wp,
    author = "Kubiz{\v{n}}{\'a}k, David and Mann, Robert B.",
    title = "{P-V criticality of charged AdS black holes}",
    eprint = "1205.0559",
    archivePrefix = "arXiv",
    primaryClass = "hep-th",
    doi = "10.1007/JHEP07(2012)033",
    journal = "JHEP",
    volume = "2012",
    number = "07",
    pages = "033",
    year = "2012"
}

@article{Braden:1990hw,
    author = "Braden, Harry W. and Brown, J. David and Whiting, Bernard F. and York, Jr., James W.",
    title = "{Charged black hole in a grand canonical ensemble}",
    reportNumber = "PRINT-90-0461 (NORTH-CAROLINA)",
    doi = "10.1103/PhysRevD.42.3376",
    journal = "Phys. Rev. D",
    volume = "42",
    pages = "3376--3385",
    year = "1990"
}

@article{Gurses:2020ndy,
    author = "G{\"u}rses, Metin and Heydarzade, Yaghoub and Tekin, Bayram",
    title = "{Superposition of FLRW Universes}",
    eprint = "2002.00398",
    archivePrefix = "arXiv",
    primaryClass = "gr-qc",
    doi = "10.1088/1475-7516/2020/06/060",
    journal = "JCAP",
    volume = "2020",
    number = "06",
    pages = "060",
    year = "2020"
}

@article{Faraoni:2012gz,
    author = "Faraoni, Valerio and Zambrano Moreno, Andres F. and Nandra, Roshina",
    title = "{Making sense of the bizarre behaviour of horizons in the McVittie spacetime}",
    eprint = "1202.0719",
    archivePrefix = "arXiv",
    primaryClass = "gr-qc",
    doi = "10.1103/PhysRevD.85.083526",
    journal = "Phys. Rev. D",
    volume = "85",
    pages = "083526",
    year = "2012"
}

@article{Faraoni:2014nba,
    author = "Faraoni, Valerio and Zambrano Moreno, Andres F. and Prain, Angus",
    title = "{The charged McVittie spacetime}",
    eprint = "1404.3929",
    archivePrefix = "arXiv",
    primaryClass = "gr-qc",
    doi = "10.1103/PhysRevD.89.103514",
    journal = "Phys. Rev. D",
    volume = "89",
    number = "10",
    pages = "103514",
    year = "2014"
}

@article{York:1986it,
    author = "York, Jr., James W.",
    title = "{Black hole thermodynamics and the Euclidean Einstein action}",
    doi = "10.1103/PhysRevD.33.2092",
    journal = "Phys. Rev. D",
    volume = "33",
    pages = "2092--2099",
    year = "1986"
}

@article{Brown:1992br,
    author = "Brown, J. David and York, Jr., James W.",
    title = "{Quasilocal energy and conserved charges derived from the gravitational action}",
    eprint = "gr-qc/9209012",
    archivePrefix = "arXiv",
    reportNumber = "IFP-423-UNC, TAR-009-UNC",
    doi = "10.1103/PhysRevD.47.1407",
    journal = "Phys. Rev. D",
    volume = "47",
    pages = "1407--1419",
    year = "1993"
}

@article{Gao:2004cr,
    author = "Gao, Chang Jun and Zhang, Shuang Nan",
    title = "{Reissner-Nordstr{\"o}m metric in the Friedman-Robertson-Walker universe}",
    eprint = "gr-qc/0407045",
    archivePrefix = "arXiv",
    doi = "10.1016/j.physletb.2004.05.076",
    journal = "Phys. Lett. B",
    volume = "595",
    pages = "28",
    year = "2004"
}

@article{Bardeen:1973gs,
    author = "Bardeen, James M. and Carter, B. and Hawking, S. W.",
    title = "{The four laws of black hole mechanics}",
    doi = "10.1007/BF01645742",
    journal = "Commun. Math. Phys.",
    volume = "31",
    pages = "161--170",
    year = "1973"
}

@article{Vaidya:1966zzc,
    author = "Vaidya, P. C. and Shah, Y. P.",
    title = "{The gravitational field of a charged particle embedded in an expanding universe}",
    journal = "Curr. Sci.",
    volume = "36",
    pages = "120",
    year = "1967"
}

@article{Vaidya:1968zza,
    author = "Shah, Y. P. and Vaidya, P. C.",
    title = "{Gravitational field of a charged particle embedded in homogeneous universe}",
    journal = "Tensor",
    volume = "19",
    pages = "191",
    year = "1968"
}

@article{Akbar:2006kj,
    author = "Akbar, M. and Cai, Rong-Gen",
    title = "{Thermodynamic Behavior of Friedmann Equations at Apparent Horizon of FRW Universe}",
    eprint = "hep-th/0609128",
    archivePrefix = "arXiv",
    doi = "10.1103/PhysRevD.75.084003",
    journal = "Phys. Rev. D",
    volume = "75",
    pages = "084003",
    year = "2007"
}

@article{Kubiznak:2016qmn,
    author = "Kubiz{\v{n}}{\'a}k, David and Mann, Robert B. and Teo, Mae",
    title = "{Black hole chemistry: thermodynamics with Lambda}",
    eprint = "1608.06147",
    archivePrefix = "arXiv",
    primaryClass = "hep-th",
    doi = "10.1088/1361-6382/aa5c69",
    journal = "Class. Quant. Grav.",
    volume = "34",
    number = "6",
    pages = "063001",
    year = "2017"
}

@article{Kastor:2009wy,
    author = "Kastor, David and Ray, Sourya and Traschen, Jennie",
    title = "{Enthalpy and the Mechanics of AdS Black Holes}",
    eprint = "0904.2765",
    archivePrefix = "arXiv",
    primaryClass = "hep-th",
    doi = "10.1088/0264-9381/26/19/195011",
    journal = "Class. Quant. Grav.",
    volume = "26",
    pages = "195011",
    year = "2009"
}

@article{Guariento:2016hqo,
    author = "Guariento, Daniel C. and Mercati, Flavio",
    title = "{Cosmological self-gravitating fluid solutions of shape dynamics}",
    eprint = "1606.01215",
    archivePrefix = "arXiv",
    primaryClass = "gr-qc",
    doi = "10.1103/PhysRevD.94.064023",
    journal = "Phys. Rev. D",
    volume = "94",
    number = "6",
    pages = "064023",
    year = "2016"
}

@article{Guariento:2019ock,
    author = "Guariento, Daniel C. and Maciel, Alan and Mello, Marina M. C. and Zanchin, Vilson T.",
    title = "{Charged cosmological black holes: a thorough study of a family of solutions}",
    eprint = "1908.04961",
    archivePrefix = "arXiv",
    primaryClass = "gr-qc",
    doi = "10.1103/PhysRevD.100.104050",
    journal = "Phys. Rev. D",
    volume = "100",
    number = "10",
    pages = "104050",
    year = "2019"
}

@article{Nolan:2017rtj,
    author = "Nolan, Brien C.",
    title = "{Local properties and global structure of McVittie spacetimes with non-flat Friedmann{\textendash}Lema{\^\i}tre{\textendash}Robertson{\textendash}Walker backgrounds}",
    eprint = "1707.07612",
    archivePrefix = "arXiv",
    primaryClass = "gr-qc",
    doi = "10.1088/1361-6382/aa903c",
    journal = "Class. Quant. Grav.",
    volume = "34",
    number = "22",
    pages = "225002",
    year = "2017"
}

@article{Stichel:2018faz,
    author = "Stichel, P. C.",
    title = "{Analytical solutions for two inhomogeneous cosmological models with energy flow and dynamical curvature}",
    eprint = "1805.08459",
    archivePrefix = "arXiv",
    primaryClass = "gr-qc",
    doi = "10.1103/PhysRevD.98.104022",
    journal = "Phys. Rev. D",
    volume = "98",
    number = "10",
    pages = "104022",
    year = "2018"
}

@article{Sanchez2022ACO,
    author = "S{\'a}nchez, Miguel",
    title = "{A class of cosmological models with spatially constant sign-changing curvature}",
    eprint = "2209.11184",
    archivePrefix = "arXiv",
    primaryClass = "gr-qc",
    doi = "10.4171/PM/2099",
    journal = "Port. Math.",
    volume = "80",
    number = "3/4",
    pages = "291--313",
    year = "2023"
}

@article{Carrera:2008pi,
    author = "Carrera, Matteo and Giulini, Domenico",
    title = "{Influence of global cosmological expansion on local dynamics and kinematics}",
    eprint = "0810.2712",
    archivePrefix = "arXiv",
    primaryClass = "gr-qc",
    doi = "10.1103/RevModPhys.82.169",
    journal = "Rev. Mod. Phys.",
    volume = "82",
    number = "1",
    pages = "169--208",
    year = "2010"
}

@article{Esfandiar:2025yip,
  author  = {Esfandiar, M. and Shojai, F. and Zamani Jamshidi, O. and Zoorasna, S.},
  title   = {Cosmological black hole candidates: a detailed analysis of {McVittie}, {Culetu}, {Sultana--Dyer}, and {Glass--Mashhoon} spacetimes},
  journal = {Eur. Phys. J. C},
  volume  = {86},
  pages   = {327},
  year    = {2026},
  doi     = {10.1140/epjc/s10052-026-15527-0},
  eprint  = {2510.18690},
  archivePrefix = {arXiv},
  primaryClass  = {gr-qc}
}

@article{Faraoni:2007es,
    author = "Faraoni, Valerio and Jacques, Audrey",
    title = "{Cosmological expansion and local physics}",
    eprint = "0707.1350",
    archivePrefix = "arXiv",
    primaryClass = "gr-qc",
    doi = "10.1103/PhysRevD.76.063510",
    journal = "Phys. Rev. D",
    volume = "76",
    pages = "063510",
    year = "2007"
}

@article{Kaloper:2010ec,
    author = "Kaloper, Nemanja and Kleban, Matthew and Martin, Damien",
    title = "{McVittie's Legacy: Black Holes in an Expanding Universe}",
    eprint = "1003.4777",
    archivePrefix = "arXiv",
    primaryClass = "hep-th",
    doi = "10.1103/PhysRevD.81.104044",
    journal = "Phys. Rev. D",
    volume = "81",
    pages = "104044",
    year = "2010"
}

@article{Planck:2018vyg,
    author = "Aghanim, N. and others",
    collaboration = "Planck",
    title = "{Planck 2018 results. VI. Cosmological parameters}",
    eprint = "1807.06209",
    archivePrefix = "arXiv",
    primaryClass = "astro-ph.CO",
    doi = "10.1051/0004-6361/201833910",
    journal = "Astron. Astrophys.",
    volume = "641",
    pages = "A6",
    year = "2020",
    note = "[Erratum: Astron.Astrophys. 652, C4 (2021)]"
}

@article{McVittie:1933zz,
    author = "McVittie, G. C.",
    title = "{The mass-particle in an expanding universe}",
    doi = "10.1093/mnras/93.5.325",
    journal = "Mon. Not. Roy. Astron. Soc.",
    volume = "93",
    pages = "325--339",
    year = "1933"
}

@article{Nolan:1998xs,
    author = "Nolan, Brien C.",
    title = "{A Point mass in an isotropic universe: Existence, uniqueness and basic properties}",
    eprint = "gr-qc/9805041",
    archivePrefix = "arXiv",
    doi = "10.1103/PhysRevD.58.064006",
    journal = "Phys. Rev. D",
    volume = "58",
    pages = "064006",
    year = "1998"
}

@article{DESI:2025zgx,
    author = "Abdul Karim, M. and others",
    collaboration = "DESI",
    title = "{DESI DR2 results. II. Measurements of baryon acoustic oscillations and cosmological constraints}",
    eprint = "2503.14738",
    archivePrefix = "arXiv",
    primaryClass = "astro-ph.CO",
    reportNumber = "FERMILAB-PUB-25-0169-PPD",
    doi = "10.1103/tr6y-kpc6",
    journal = "Phys. Rev. D",
    volume = "112",
    number = "8",
    pages = "083515",
    year = "2025"
}

@article{Romans:1991nq,
    author = "Romans, L. J.",
    title = "{Supersymmetric, cold and lukewarm black holes in cosmological Einstein-Maxwell theory}",
    eprint = "hep-th/9203018",
    doi = "10.1016/0550-3213(92)90684-4",
    archivePrefix = "arXiv",
    journal = "Nucl. Phys. B",
    volume = "383",
    pages = "395--415",
    year = "1992"
}

@article{eBOSS:2020yzd,
    author = "Alam, Shadab and others",
    collaboration = "eBOSS",
    title = "{Completed SDSS-IV extended Baryon Oscillation Spectroscopic Survey: Cosmological implications from two decades of spectroscopic surveys at the Apache Point Observatory}",
    eprint = "2007.08991",
    archivePrefix = "arXiv",
    primaryClass = "astro-ph.CO",
    doi = "10.1103/PhysRevD.103.083533",
    journal = "Phys. Rev. D",
    volume = "103",
    number = "8",
    pages = "083533",
    year = "2021"
}

@article{Peca:1998cs,
    author = "Pe{\c{c}}a, Claudia S. and Lemos, Jos{\'e} P. S.",
    title = "{Thermodynamics of Reissner-Nordstr{\"o}m-anti-de Sitter black holes in the grand canonical ensemble}",
    eprint = "gr-qc/9805004",
    archivePrefix = "arXiv",
    doi = "10.1103/PhysRevD.59.124007",
    journal = "Phys. Rev. D",
    volume = "59",
    pages = "124007",
    year = "1999"
}

@article{Cai:1997ih,
    author = "Cai, Rong-Gen and Ji, Jeong-Young and Soh, Kwang-Sup",
    editor = "Starkman, G. D.",
    title = "{Action and entropy of black holes in space-times with a cosmological constant}",
    eprint = "gr-qc/9708062",
    archivePrefix = "arXiv",
    reportNumber = "SNUTP-97-119",
    doi = "10.1088/0264-9381/15/9/023",
    journal = "Class. Quant. Grav.",
    volume = "15",
    pages = "2783--2793",
    year = "1998"
}

@article{Hawking:1994ii,
    author = "Hawking, S. W. and Horowitz, Gary T. and Ross, Simon F.",
    title = "{Entropy, Area, and black hole pairs}",
    eprint = "gr-qc/9409013",
    archivePrefix = "arXiv",
    reportNumber = "NI-94-012, DAMTP-R-94-26, UCSBTH-94-25",
    doi = "10.1103/PhysRevD.51.4302",
    journal = "Phys. Rev. D",
    volume = "51",
    pages = "4302--4314",
    year = "1995"
}

@book{Stephani:2003tm,
    author = "Stephani, Hans and Kramer, Dietrich and MacCallum, Malcolm and Hoenselaers, Cornelius and Herlt, Eduard",
    title = "{Exact solutions of Einstein's field equations}",
    edition = "2",
    doi = "10.1017/CBO9780511535185",
    publisher = "Cambridge University Press",
    address = "Cambridge",
    year = "2003"
}

@article{Morris:1988cz,
    author = "Morris, M. S. and Thorne, K. S.",
    title = "{Wormholes in space-time and their use for interstellar travel: A tool for teaching general relativity}",
    doi = "10.1119/1.15620",
    journal = "Am. J. Phys.",
    volume = "56",
    pages = "395--412",
    year = "1988"
}

@article{Gregoris:2026,
    author = "Gregoris, Daniele",
    title = "{Limits on the inferred Hubble constant bias from a local McVittie gravitational field}",
    eprint = "2609.16961",
    archivePrefix = "arXiv",
    primaryClass = "gr-qc",
    doi = "10.1016/j.physletb.2026.140877",
    journal = "Phys. Lett. B",
    volume = "881",
    pages = "140877",
    year = "2026"
}

@article{Nolan:2025,
    author = "Nolan, Brien C.",
    title = "{Can you fall into a McVittie black hole? Will you survive?}",
    eprint = "2509.18903",
    archivePrefix = "arXiv",
    primaryClass = "gr-qc",
    doi = "10.1088/1361-6382/ae22b6",
    journal = "Class. Quant. Grav.",
    volume = "42",
    number = "23",
    pages = "235019",
    year = "2025"
}

@article{Tipler:1977,
    author = "Tipler, Frank J.",
    title = "{Singularities in conformally flat spacetimes}",
    doi = "10.1016/0375-9601(77)90508-4",
    journal = "Phys. Lett. A",
    volume = "64",
    pages = "8--10",
    year = "1977"
}

@article{Clarke:1985,
    author = "Clarke, C. J. S. and Kr\'olak, A.",
    title = "{Conditions for the occurrence of strong curvature singularities}",
    doi = "10.1016/0393-0440(85)90012-9",
    journal = "J. Geom. Phys.",
    volume = "2",
    pages = "127--143",
    year = "1985"
}

@article{Gibbons:1977mu,
    author = "Gibbons, G. W. and Hawking, S. W.",
    title = "{Cosmological event horizons, thermodynamics, and particle creation}",
    doi = "10.1103/PhysRevD.15.2738",
    journal = "Phys. Rev. D",
    volume = "15",
    pages = "2738--2751",
    year = "1977"
}

@article{Gibbons:1976ue,
    author = "Gibbons, G. W. and Hawking, S. W.",
    title = "{Action integrals and partition functions in quantum gravity}",
    doi = "10.1103/PhysRevD.15.2752",
    journal = "Phys. Rev. D",
    volume = "15",
    pages = "2752--2756",
    year = "1977"
}

\end{document}